\documentclass[acmsmall,nonacm]{acmart}

\usepackage{amsmath}
\usepackage{mathtools}
\usepackage{booktabs}
\usepackage{makecell}
\usepackage{enumitem}
\usepackage{xspace}
\usepackage[normalem]{ulem}
\usepackage{tikz}
\usepackage{float}
\usetikzlibrary{automata, arrows.meta, fit, positioning,
  decorations.pathreplacing}
\tikzset{
  aut/.style={>=Stealth, thick, every state/.style={minimum size=6.5mm,
    inner sep=1pt, font=\footnotesize}, font=\scriptsize},
  old/.style={gray, dashed, thin},
  new/.style={very thick, red!65!black},
  comp/.style={draw, rounded corners, dashed, inner sep=4pt}}
\usepackage{xurl}
\usepackage{etoolbox}
\newcounter{displaycount}
\AtBeginEnvironment{equation}{\stepcounter{displaycount}}
\AtBeginDocument{%
  }

\newcommand{\gql}{\textsc{GQL}\xspace}

\newcommand{\sra}{\textsc{SRA}\xspace}

\AtEndPreamble{%
  \theoremstyle{acmdefinition}%
  }

\newcommand{\src}{\mathsf{src}}
\newcommand{\tgt}{\mathsf{tgt}}
\newcommand{\Paths}{\mathsf{Paths}}
\newcommand{\nodet}{\mathsf{node}}
\newcommand{\edget}{\mathsf{edge}}
\newcommand{\cz}{\mathbin{\cdot}}
\newcommand{\co}{\mathbin{\odot}}
\newcommand{\tst}{t_{\mathrm{start}}}
\newcommand{\tnd}{t_{\mathrm{end}}}

\newcommand{\seg}[3]{#1[#2..#3]}
\newcommand{\pth}[1]{\mathsf{path}(#1)}

\newcommand{\cN}{\mathcal{N}}
\newcommand{\cE}{\mathcal{E}}
\newcommand{\cC}{\mathcal{C}}

\newcommand{\sem}[1]{[\![#1]\!]_G}
\newcommand{\fv}{\mathsf{fv}}
\newcommand{\vars}{\mathsf{var}}
\newcommand{\Trace}{\mathrm{trace}}
\newcommand{\mue}{\mu_\emptyset}
\newcommand{\blank}{\_}
\newcommand{\NN}{\mathsf{NN}}
\newcommand{\NE}{\mathsf{NE}}
\newcommand{\EN}{\mathsf{EN}}
\newcommand{\EE}{\mathsf{EE}}

\newcommand{\semo}[2]{[\![#1]\!]_G^{#2}}
\newcommand{\dom}{\mathrm{dom}}

\newcommand{\ar}{\mathsf{ar}}

\newcommand{\cur}{\mathord{\sim}}
\newcommand{\pfun}{\rightharpoonup}
\newcommand{\tr}[2]{\xrightarrow{#1\,\mid\,#2}}

\newcommand{\shp}[1]{\mathsf{#1}}
\newcommand{\PN}[1]{P^{\mathsf{N}}_{#1}}
\newcommand{\PE}[1]{P^{\mathsf{E}}_{#1}}

\newcommand{\gqlpat}{\textsc{GQL}\ensuremath{_{\mathrm{pat}}}\xspace}   %
\newcommand{\gqld}{\textsc{GQL}\ensuremath{_{\mathrm{disj}}}\xspace}   %
\newcommand{\gqlsym}{\textsc{GQL}\ensuremath{_{\mathrm{sym}}}\xspace} %
\newcommand{\csm}{\mathbin{\circ}}         %
\newcommand{\cEt}{\cE^{\leftrightarrow}}   %
\newcommand{\fw}[1]{#1^{\rightarrow}}      %
\newcommand{\bw}[1]{#1^{\leftarrow}}       %
\newcommand{\obj}{\mathsf{obj}}
\newcommand{\efw}[1]{[#1]^{\rightarrow}}   %
\newcommand{\ebw}[1]{[#1]^{\leftarrow}}
\newcommand{\first}{\mathsf{first}}        %
\newcommand{\last}{\mathsf{last}}          %
\newcommand{\ty}{\mathsf{type}}            %
\newcommand{\eboth}[1]{[#1]^{\leftrightarrow}}
\newcommand{\semG}[2]{[\![#1]\!]_{#2}}     %
\newcommand{\Iso}{\mathrm{Iso}}            %
\newcommand{\Sh}{\mathrm{Sh}}              %
\newcounter{ovrow}                         %
\renewcommand{\theovrow}{(\arabic{ovrow})}
\newcommand{\ovrow}[1]{\refstepcounter{ovrow}\theovrow\label{#1}}

\setcopyright{none}
\renewcommand\footnotetextcopyrightpermission[1]{}

\begin{document}

\title{Expressiveness Limits of GQL Path Patterns}
\author{Itay Schechner}
\affiliation{%
  \institution{The Hebrew University of Jerusalem}
  \city{Jerusalem}
  \country{Israel}}
\author{Liat Peterfreund}
\affiliation{%
  \institution{The Hebrew University of Jerusalem}
  \city{Jerusalem}
  \country{Israel}}

\begin{abstract}
Path patterns are the basic building blocks of \gql, the new ISO
standard for querying property graphs. As the standard evolves, it is important
to understand which path properties its patterns can express and which
language-design choices dictate their limits. Earlier inexpressibility results use a pumping argument for one-way patterns that traverse edges only forward and share no variables across concatenation. We extend these results to 
all path patterns of Core \gql over graphs with one data value per node and edge, including
those with backward traversals and shared variables.

We translate patterns into symbolic register automata whose registers
are their variables. This yields a memory lower bound: the values that
every accepting run must retain lower-bound the registers of an
automaton, and hence the variables of a normal-form pattern. We also
analyze what iterations can communicate through a seam. We compare
concatenation that shares nothing, the boundary node as in \gql, or a
node, an edge, or nothing. Every sufficiently long match splits into
pieces whose shared information is limited to what their seams supply,
ruling out properties that require consecutive iterations to share more than their seam.

Hence, 
no Core \gql path
pattern matches exactly the paths whose node or edge values are pairwise
distinct, or whose edge values are all equal or increase. 
Allowing an edge at a seam expresses the latter two
properties and, with equality and order tests, makes the three semantics
strictly ordered; it still does not express alternating node or edge
values, despite their memory being only~$2$. The memory lower bound
applies to every extension of \gql whose patterns compile into such
automata.
\end{abstract}

\ccsdesc[500]{Theory of computation~Database query languages (principles)}
\ccsdesc[500]{Theory of computation~Formal languages and automata theory}
\ccsdesc[300]{Information systems~Graph-based database models}

\keywords{GQL, Path Patterns, %
Inexpressibility, 
Symbolic Register Automata %
}

\maketitle

\section{Introduction}
\label{sec:intro}

\gql is the new ISO standard query language for property
graphs~\cite{francis_gpc_2023,francis_researchers_2023,deutsch_graph_2022}. Its path patterns describe paths by
composing node and edge patterns with concatenation, repetition,
variables, and conditions on their values. As \gql evolves, and as new
query languages for property graphs are designed, it is important to
understand which path properties their patterns can express and which
language-design choices determine their limits.

A typical example comes from financial fraud detection. In a graph whose
nodes are accounts and whose edges are money transfers, one may wish to
find an unbounded chain whose timestamps increase at consecutive edge
positions. 
Core \gql path patterns can enforce analogous comparisons at consecutive
node positions, because concatenating two path pieces identifies their
boundary node. 
Can any Core GQL path pattern enforce increasing transfer timestamps? If none can, which change would make this possible?

We write \gqlpat for the 
path-pattern fragment of Core \gql~\cite{gheerbrant_gql_2024}. Core \gql also provides Relational Algebra over pattern matches.
In \gqlpat, group variables, also
called list variables, are omitted: these variables collect the bindings made across successive
iterations into a list, making an unbounded collection of bindings
available after a repetition. In \gqlpat, bindings local to an
iteration are instead forgotten before the next iteration begins.

Earlier inexpressibility results use a pumping argument for
\emph{one-way} \gqlpat patterns: patterns that traverse every edge forward and
concatenate subpatterns with disjoint variables~\cite{gheerbrant_gql_2024}.
Thus, a binding made in one subpattern cannot be joined with a binding
made in the next. No such pattern expresses increasing edge values or
pairwise distinct node or edge values. These results leave open whether
the same limits persist with backward traversals and joins through shared
variables. More importantly, they do not distinguish a property that
requires remembering many earlier values from one that requires passing
even a single value from one iteration to the next.

{We make this distinction precise in two ways.} 

\emph{Memory} measures how many prefix values a suffix can force a run to
retain. \emph{Local splits} capture what successive iterations must share.
To isolate the role of concatenation, we compare three pattern
languages. In \gqlpat, concatenation shares the boundary node.
In \gqld, concatenation shares
nothing. In \gqlsym, it shares nothing, a node, or a traversed edge,
as proposed for a symmetric treatment of nodes and
edges~\cite{libkin_querying_2025,arenas_compositional_2026}. In all
three languages, variables bound within an iteration of a repetition
are forgotten before the next iteration begins. Conditions use an
arbitrary finite collection of predicates on values, such as equality
and order.

\paragraph{Contributions.}
We translate patterns to automata and develop two measures of expressive
limits.
\begin{itemize}[leftmargin=*]
  \item \emph{Patterns, seams, and automata.}
  We formalize the three concatenation semantics above and translate
  every normal-form pattern into a symbolic register automaton
  (\sra) with one register for each variable and linearly many states
  (Theorem~\ref{thm:translation}). The automata read data words encoding
  paths, recording each visited node or traversed edge by its identifier
  and value. They treat nodes and edges uniformly and read a merged
  boundary object only once.

  \item \emph{Memory lower bounds and inexpressibility.}
  We define the \emph{memory} of a data-word language as the largest
  number of prefix values that its suffix can \emph{pin}: a value is
  pinned when the suffix can be reassigned, preserving every comparison
  except those with that value, so that acceptance changes. Every
  accepting run of an \sra, including a nondeterministic one, stores all
  pinned values after reading the prefix (Theorem~\ref{thm:memory}).
  Thus memory lower-bounds the registers of an \sra and variables of a pattern. Examples include pairwise distinct node values, pairwise
  distinct edge values, and mirrored node values. The register lower
  bound also applies to every extension whose patterns compile into such
  automata.

  \item \emph{{Seam bounds} and expressive separations.}
  We formalize, at the level of path properties, the information that
  consecutive iterations must share to check a property piece by piece.
  We prove corresponding seam bounds for the three concatenation
  semantics: nothing in \gqld, a node in \gqlpat, and nothing, a node, or an
  edge in \gqlsym (Theorem~\ref{thm:overlap}). Consequently, even with
  backward traversals and joins through shared variables, no \gqlpat pattern
  expresses equal or increasing edge values. This makes precise the
  earlier observation that sharing an edge in \gqlsym suffices for
both~\cite{libkin_querying_2025,arenas_compositional_2026}. With
  equality and order tests available,
  \[
    \gqld \subsetneq \gqlpat \subsetneq \gqlsym .
  \]
  Yet none of the three languages expresses alternating node or edge
  values. These properties have memory~$2$, but require a longer shared
  context between consecutive pieces than any of the three seam
  semantics provides.
\end{itemize}

\paragraph{Related work.}
Prior formal accounts of \gql pattern matching include
GPML~\cite{deutsch_graph_2022}, GPC~\cite{francis_gpc_2023,
francis_researchers_2023}, and Core \gql and Core
PGQ~\cite{gheerbrant_gql_2024}. The closest antecedent is Core \gql:
its one-way patterns cannot express increasing edge values or pairwise
distinct node or edge values. We extend these inexpressibility results
to all Core \gql patterns and explain them through memory and local splits.
Increasing edge values can alternatively be obtained by compiling
comparisons into the graph~\cite{rotschield_inexpressibility_2026} or
by list processing~\cite{gheerbrant_dangers_2025}. 

Libkin et al.\ identify the asymmetric treatment of nodes and edges as
the obstacle to comparing consecutive edge values, propose symmetric
concatenation, and express increasing edge values with a data variable
that persists across iterations~\cite{libkin_querying_2025}. Arenas et
al.\ use the same concatenation for forward paths and retain values
across iterations~\cite{arenas_compositional_2026}. We isolate what
sharing at a seam achieves without variables that persist across
iterations.

Regular expressions with memory~\cite{libkin_querying_2016}, over paths
with data on nodes and labels on edges, are equivalent to register
automata, but their bindings persist across concatenation and
repetition. Register automata also capture a forward fragment of
GPC~\cite{benedikt_revisiting_2025}. Our construction adapts this
approach to Core \gql's local binding discipline, backward traversals,
edge variables, arbitrary predicates, and the three concatenation
semantics, using symbolic register automata~\cite{dantoni_symbolic_2019,
alevizos_symbolic_2018,alevizos_complex_2024} that read nodes and edges
alike.

Memorable values characterize what deterministic register automata must
retain~\cite{benedikt_what_2010,benedikt_minimal_2010}; known lower
bounds for nondeterministic register automata concern particular
languages~\cite{kaminski_finite-memory_1994,neven_finite_2004,
klin_nondeterministic_2021}. Our memory bound is only necessary, but
applies to every accepting run of a nondeterministic automaton.

\paragraph{Organization.}
Section~\ref{sec:prelims} fixes the setup, and
Section~\ref{sec:languages} defines the three languages and their
inclusions. Section~\ref{sec:sra} translates patterns into symbolic register
automata. Section~\ref{sec:memory} develops memory.
Section~\ref{sec:overlap} shows that iterations share only their seams
and derives the separations.
Section~\ref{sec:conclusion} concludes; the appendix contains omitted proofs.

\section{Preliminaries}
\label{sec:prelims}
This section defines the graphs, paths, concatenations, and data-words
used throughout.

\subsection{Graphs and Paths}
\label{sec:graphs-paths}

We fix an infinite set $D$ of \emph{data values}, and infinite disjoint
sets $\cN$ of \emph{nodes} and $\cE$ of \emph{edges}.

\begin{definition}
  An \emph{edge/node-data graph} is a tuple
  $G = (N, E, \src, \tgt, \lambda)$, where $N \subseteq \cN$ and
  $E \subseteq \cE$ are finite, the functions $\src, \tgt \colon E \to N$
  give the source and target of every edge, and
  $\lambda \colon N \cup E \to D$ assigns a data value to every node and
  edge. We call the elements of $N \cup E$ the \emph{objects} of $G$.
\end{definition}
Edge/node-data graphs simplify Core \gql's labeled property
graphs~\cite{deutsch_graph_2022}; Section~\ref{sec:conclusion}
{lists open questions about} extending our results to them.

A path may traverse an edge in either direction and may start or end with
an edge, so we record the direction of each traversal.  For $e \in \cE$, the symbols $\fw{e}$ and
$\bw{e}$ denote, respectively, the forward and backward traversal of $e$.
They are called \emph{traversed edges}, and $\cEt$ denotes their set.  We
extend $\src$, $\tgt$ and $\lambda$ to traversed edges by setting
$
  \src(\fw{e}) = \src(e), \quad \tgt(\fw{e}) = \tgt(e), \qquad
  \src(\bw{e}) = \tgt(e), \quad \tgt(\bw{e}) = \src(e),
$
and
{$\lambda(\fw{e}) = \lambda(\bw{e}) = \lambda(e)$. The \emph{object}
of a node $n$ is $\obj(n) = n$, and the object of a traversed edge is its
underlying edge, $\obj(\fw{e}) = \obj(\bw{e}) = e$.}
Thus a traversed edge retains both its underlying graph edge and the
direction in which that edge is traversed.

\begin{definition}
  A \emph{path} in $G$ is a (possibly empty) finite sequence
  $p = \pth{o_1, \ldots, o_n}$ of nodes of $G$ and traversed edges of $G$,
  such that, for every
  $1 \leq i \leq n$:
  \begin{enumerate}[label=(\alph*)]
    \item if $i < n$, then exactly one of $o_i$ and $o_{i+1}$ is a node;
    \item if $o_i$ is a traversed edge, then $o_{i-1} = \src(o_i)$ if
          $i > 1$, and $o_{i+1} = \tgt(o_i)$ if $i < n$.
  \end{enumerate}
  We write $|p| = n$, $\pth{}$ for the empty path,
  $\seg{p}{i}{j} = \pth{o_i, \ldots, o_j}$ for $1\leq i\leq j\leq n$,
  and
  $\Paths(G)$ for the set of paths in $G$. The \emph{objects} of $p$ are
  $\obj(o_1), \ldots, \obj(o_n)$.
\end{definition}

This is a variant of the paths of~\cite{libkin_querying_2025,francis_researchers_2023}, in which every edge on a path also
carries the direction of its traversal. The paths of~\cite{libkin_querying_2025} may
start or end with an edge, but they traverse every edge forward; the paths of Core \gql
traverse edges in both directions, but start and end with a node. Our
paths combine both, and recording the directions is what makes this
possible. Nodes and traversed edges alternate along a path, and every
traversed edge connects its neighbours in its direction. Both
requirements only involve consecutive elements, so every segment of a
path is again a path.

\begin{definition}
  \label{def:path-concat}
  Let $p = \pth{o_1, \ldots, o_n}$ and $p' = \pth{o'_1, \ldots, o'_{n'}}$
  be paths.
  \begin{itemize}
    \item Their \emph{juxtaposition}, namely $p \cz p'$, is
          $\pth{o_1, \ldots, o_n, o'_1, \ldots, o'_{n'}}$ if
          this sequence is a path, and is undefined otherwise.
    \item Their \emph{merge}, namely $p \co p'$, is
          $\pth{o_1, \ldots, o_n, o'_2, \ldots, o'_{n'}}$ if
          $n, n' \geq 1$ and $o_n = o'_1$, and is undefined otherwise.
    \item Their \emph{seam concatenation}, namely $p \csm p'$, is
          $p \cz p'$ when the juxtaposition
          is defined, $p \co p'$ when the merge is defined, and
          is undefined otherwise.
  \end{itemize}
\end{definition}

Juxtaposition $\cz$ is the concatenation of \gqld, our simplified
variant of  \gqlpat\ in which consecutive subpatterns share no boundary
object. The merge $\co$ is the concatenation of Core \gql
in~\cite{gheerbrant_gql_2024} when paths are restricted to those that
start and end with a node, while seam concatenation $\csm$ is the one
defined in~\cite{libkin_querying_2025,arenas_compositional_2026}, here
for paths that traverse edges in both directions.

Each concatenation $\cz, \co, \csm$ is associative wherever it is defined. The empty path is
an identity for $\cz$ and $\csm$. For every node $n$, $\pth{n}$ is a
left identity for $\co$ on paths that start at $n$, and a right identity
on paths that end at $n$.

\begin{example}
  \label{ex:path-concat}
  Let $G$ have nodes $n_1, n_2, n_3$ and edges $e_1, e_2$ with
  $\src(e_1) = n_1$, $\tgt(e_1) = \src(e_2) = n_2$ and
  $\tgt(e_2) = n_3$. Then
  \begin{align*}
    \pth{n_1, \fw{e_1}} \cz \pth{n_2, \fw{e_2}, n_3}
      &= \pth{n_1, \fw{e_1}, n_2, \fw{e_2}, n_3},\\
    \pth{n_1, \fw{e_1}, n_2} \co \pth{n_2, \fw{e_2}, n_3}
      &= \pth{n_1, \fw{e_1}, n_2, \fw{e_2}, n_3},\\
    \pth{n_1, \fw{e_1}} \csm \pth{\fw{e_1}, n_2}
      &= \pth{n_1, \fw{e_1}, n_2}.
  \end{align*}
  On the other hand, $\pth{n_1, \fw{e_1}, n_2} \cz \pth{n_2, \fw{e_2}, n_3}$
  is undefined, since it would place two nodes next to each other, and
  $\pth{n_1, \fw{e_1}} \cz \pth{n_1}$ is undefined, since $\fw{e_1}$
  enters $n_2$ and not $n_1$. Notice that the path $\pth{n_2, \bw{e_1}, n_1}$ traverses
  $e_1$ backward. Thus the same edge identifier may occur with either traversal direction.
We record the direction in a data-word letter because an automaton must
distinguish forward and backward edge patterns while reading the word.
\end{example}

\subsection{Data-Words}
\label{sec:data-words}

{A pattern sees a path only through its objects, the directions in
which it traverses its edges, and their values; the automata of
Section~\ref{sec:sra} read exactly this information, one element at a
time. We therefore represent a path by a word whose letters record it.}
The data alphabet is $\Gamma = (\cN \cup \cEt) \times D$, whose elements
are called \emph{letters}. For a letter $a = (o, d)$ we write
$a.\mathsf{id} = \obj(o)$ and $a.\mathsf{value} = d$. A \emph{data-word} is a finite
sequence $w = a_1 \cdots a_n \in \Gamma^*$ in which equal ids have equal
values. Edge letters with the same id may nevertheless have different
directions, because the same edge may be traversed in both directions. The
empty word is $\epsilon$; $\mathsf{val}(w)$ denotes the set of values that
occur in $w$; $ww'$ denotes concatenation of sequences; and a
\emph{factor} of $w$ is a word $y$ such that $w = xyz$ for some words
$x$ and $z$.

{The automata of Section~\ref{sec:sra} read the data-word, not the
graph and its source and target maps. Thus $(\fw{e}, d)$ and
$(\bw{e}, d)$ must be different letters: otherwise an automaton could not
tell whether an occurrence of $e$ matches a forward or a backward edge
atom.}

\begin{definition}
  \label{def:path-word}
  Let $p = \pth{o_1, \ldots, o_n}$ be a path in $G$. The \emph{data-word}
  of $p$ is
  \[
    w_p = (o_1, \lambda(o_1)) \cdots (o_n, \lambda(o_n)).
  \]
\end{definition}

This definition generalizes the data paths of~\cite{libkin_querying_2016}.
There, nodes carry values from an infinite set but edges carry labels
from a finite alphabet, and a path starts and ends with a node and traverses
every edge forward.
Notice that the positions of $w_p$ are in one-to-one
correspondence with the elements of $p$, and
$w_{p \cz p'} = w_p w_{p'}$ whenever $p \cz p'$ is defined.

\begin{example}
  \label{ex:path-word}
  In the graph of Example~\ref{ex:path-concat}, let $n_1$, $n_2$ and $e_1$
  have the values $d_1$, $d_2$ and $c$. The path
  $p = \pth{n_1, \fw{e_1}, n_2, \bw{e_1}, n_1}$ goes along $e_1$ and back, and
  its data-word is
  \[
    w_p = (n_1, d_1)\,(\fw{e_1}, c)\,(n_2, d_2)\,(\bw{e_1}, c)\,(n_1, d_1).
  \]
  Its second and fourth letters have the same id $e_1$ and traverse $e_1$
  in opposite directions. If $d_1 \neq d_2$, then
  $(n_1, d_1)\,(\fw{e_1}, c)\,(n_2, d_2)\,(\bw{e_1}, c)\,(n_1, d_2)$ is not
  a data-word, since it gives the id $n_1$ two values.
\end{example}

\section{Core GQL Path-Patterns and Two Variants}
\label{sec:languages}

By \gqlpat we mean path-patterns of Core \gql~\cite{gheerbrant_gql_2024}.
{We also study two variants, \emph{disjoint} \gql, written
\gqld, and \emph{symmetric} \gql, written \gqlsym. Each of the three
languages concatenates paths by one of the operations of
Definition~\ref{def:path-concat}.
Section~\ref{sec:syntax} presents their syntax,
Section~\ref{sec:semantics} their semantics, and
Section~\ref{sec:comparison} compares them.}

\begin{figure}[t]
  \centering
  \small
  \fbox{\begin{minipage}{\dimexpr\linewidth-2\fboxsep-2\fboxrule\relax}
  \begin{gather*}
    \theta \;::=\; \top \;\mid\; R(x_1.\mathsf{value}, \ldots,
    x_k.\mathsf{value}) \;\mid\; \neg\theta \;\mid\; \theta \land \theta
    \;\mid\; \theta \lor \theta
  \end{gather*}
  \begin{align*}
    \gqlpat:\quad \pi &\;::=\; (x) \;\mid\; \xrightarrow{y} \;\mid\;
      \xleftarrow{y} \;\mid\; \pi \co \pi \;\mid\; \pi + \pi \;\mid\;
      \pi^{n..m} \;\mid\; \pi\langle\theta\rangle\\
    \gqld:\quad \pi &\;::=\; (x) \;\mid\; \efw{y} \;\mid\; \ebw{y}
      \;\mid\; \pi \cz \pi \;\mid\; \pi + \pi \;\mid\; \pi^{n..m}
      \;\mid\; \pi\langle\theta\rangle\\
    \gqlsym:\quad \pi &\;::=\; (x) \;\mid\; \efw{y} \;\mid\; \ebw{y}
      \;\mid\; \pi \csm \pi \;\mid\; \pi + \pi \;\mid\; \pi^{n..m}
      \;\mid\; \pi\langle\theta\rangle
  \end{align*}
  \begin{gather*}
    \fv(\alpha) = \{x\} \text{ for an atom } \alpha \text{ with a variable } x,
    \qquad
    \fv(\alpha) = \emptyset \text{ for an atom } \alpha \text{ without a variable},\\
    \fv(\pi_1 \otimes \pi_2) = \fv(\pi_1) \cup \fv(\pi_2), \qquad
    \fv(\pi_1 + \pi_2) = \fv(\pi_1), \qquad
    \fv(\pi^{n..m}) = \emptyset, \qquad
    \fv(\pi\langle\theta\rangle) = \fv(\pi)
  \end{gather*}
  \end{minipage}}
  \caption{The conditions $\theta$, the patterns $\pi$ of the three
    languages, and their free variables $\fv(\pi)$. Here $R \in \cC$ has
    arity $k$, $x_1, \ldots, x_k \in \mathsf{Var}$, the variables
    $x, y \in \mathsf{Var}$ of atoms are optional,
    $0 \leq n \leq m \leq \infty$ with $n < \infty$, and $\otimes$ is
    $\co$, $\cz$ or $\csm$.}
  \Description{The grammar of conditions, the grammars of the patterns of
    GQL, disjoint GQL and symmetric GQL, and the clauses for the free
    variables of a pattern.}
  \label{fig:syntax}
\end{figure}

\subsection{Syntax}
\label{sec:syntax}

Let $\mathsf{Var}$ be a countably infinite set of \emph{variables}.
Conditions compare data
values by a fixed finite set $\cC$ of \emph{comparison predicates}: every
$R \in \cC$ is a relation $R \subseteq D^{\ar(R)}$ of some arity
$\ar(R) \geq 1$. We assume throughout that $\cC$ contains equality
and a strict linear order $<$ on $D$.
As in Core \gql~\cite{gheerbrant_gql_2024}, 
our languages omit group variables. We also omit output projection, which only changes what a match returns.
{Figure~\ref{fig:syntax} defines the conditions, the patterns of the
three languages,\footnote{In Core \gql~\cite{gheerbrant_gql_2024}, patterns are
  concatenated by juxtaposition, $\pi_1 \pi_2$, and the concatenation of
  paths $p,p'$ is denoted by $p \cdot p'$.
  Since we compare three concatenations, we write the
  concatenation of each language explicitly, and use $\cz$ for
  juxtaposition, which places paths side by side as the concatenation of
  words does.}
and the free variables of a pattern.} Atomic patterns are called
\emph{atoms}: $(x)$ and $()$ are \emph{node-atoms}, and $\xrightarrow{}$,
$\xleftarrow{}$, $\efw{}$ and $\ebw{}$, possibly with a variable, are
\emph{edge-atoms}. We write $\vars(\theta)$ and $\vars(\pi)$ for the sets
of all variables occurring in a condition $\theta$ and a pattern $\pi$,
use infix notation for binary predicates, such as
$x.\mathsf{value} = y.\mathsf{value}$, and write $\bot$ for $\neg\top$.
As in Core \gql~\cite{gheerbrant_gql_2024}, we assume that every
pattern is \emph{well-formed}, that is, $\pi_1 + \pi_2$ is defined only if $\fv(\pi_1) = \fv(\pi_2)$.
Hence, the free variables of a union are those of either operand.

\subsection{Semantics}
\label{sec:semantics}

{As in Core \gql~\cite{gheerbrant_gql_2024}, evaluating a pattern
$\pi$ 
on a graph $G$
yields a set $\sem{\pi}$ of pairs $(p, \mu)$, where $p$ is a path in $G$
that \emph{matches} $\pi$, and $\mu$ is an \emph{assignment}, a finite
partial function $\mu \colon \mathsf{Var} \pfun N \cup E$ that maps the
free variables of $\pi$ to the nodes and edges of $p$ they match.
Figure~\ref{fig:semantics} describes, for the three languages, how these
pairs are determined. 
The clauses for concatenation
combine assignments that are \emph{compatible}, written
$\mu_1 \sim \mu_2$, that is, agree on their common domain
${\dom(\mu_1)\cap \dom(\mu_2)}$; in this case, their \emph{join}
$\mu = \mu_1 \bowtie \mu_2$ is such that
$\dom(\mu) = \dom(\mu_1) \cup \dom(\mu_2)$ and $\mu(x) = \mu_i(x)$ for
every $x \in \dom(\mu_i),i \in \{1, 2\}$.}
{As in Core \gql, a repetition exports no variables: we call the
variables of $\sigma$ the \emph{local variables} of $\sigma^{n..m}$; each
iteration binds them afresh, and the bindings are discarded before the
next iteration. By induction on $\pi$, using well-formedness for unions,
every match $(p,\mu)$ of a pattern $\pi$ satisfies $\dom(\mu)=\fv(\pi)$.}

\begin{figure}[t]
  \centering
  \small
  \fbox{\begin{minipage}{\dimexpr\linewidth-2\fboxsep-2\fboxrule\relax}
  \begin{align*}
    \sem{(x)} &= \{(\pth{n}, \{x \mapsto n\}) \mid n \in N\}, & & \\
    \sem{\xrightarrow{y}} &= \{(\pth{\src(e), \fw{e}, \tgt(e)},
      \{y \mapsto e\}) \mid e \in E\}, &
    \sem{\efw{y}} &= \{(\pth{\fw{e}}, \{y \mapsto e\}) \mid e \in E\},\\
    \sem{\xleftarrow{y}} &= \{(\pth{\tgt(e), \bw{e}, \src(e)},
      \{y \mapsto e\}) \mid e \in E\}, &
    \sem{\ebw{y}} &= \{(\pth{\bw{e}}, \{y \mapsto e\}) \mid e \in E\},
  \end{align*}
  \begin{gather*}
    \sem{\pi_1 \otimes \pi_2} = \{(p_1 \otimes p_2, \mu_1 \bowtie \mu_2)
      \mid (p_i, \mu_i) \in \sem{\pi_i},\ p_1 \otimes p_2 \text{ defined},\
      \mu_1 \sim \mu_2\},\\
    \sem{\pi_1 + \pi_2} = \sem{\pi_1} \cup \sem{\pi_2},\\
    \semo{\pi}{0} = \{(\pth{n}, \mue) \mid n \in N\} \text{ in } \gqlpat,
      \qquad
    \semo{\pi}{0} = \{(\pth{}, \mue)\} \text{ in } \gqld \text{ and }
      \gqlsym,\\
    \semo{\pi}{k+1} = \{(p \otimes p', \mue) \mid (p, \mu) \in
      \sem{\pi},\ (p', \mue) \in \semo{\pi}{k},\ p \otimes p'
      \text{ defined}\},\\
    \sem{\pi^{n..m}} = \textstyle\bigcup_{n \leq k \leq m} \semo{\pi}{k},
      \qquad
    \sem{\pi\langle\theta\rangle} = \{(p, \mu) \in \sem{\pi} \mid
      G, \mu \models \theta\},
  \end{gather*}
  \begin{gather*}
    G, \mu \models \top, \quad
    G, \mu \models R(x_1.\mathsf{value}, \ldots, x_k.\mathsf{value})
      \iff x_1, \ldots, x_k \in \dom(\mu) \text{ and }
      (\lambda(\mu(x_1)), \ldots, \lambda(\mu(x_k))) \in R,
  \end{gather*}
  \end{minipage}}
  \caption{The semantics of patterns on an edge/node-data graph
    $G = (N, E, \src, \tgt, \lambda)$. The clauses for
    $\xrightarrow{y}$ and $\xleftarrow{y}$ belong to \gqlpat, and those for
    $\efw{y}$ and $\ebw{y}$ to \gqld and \gqlsym; $\otimes$ stands
    for $\co$ in \gqlpat, $\cz$ in \gqld, and $\csm$ in \gqlsym. An atom
    without a variable yields the empty assignment $\mue$ instead, and
   the semantics of composite conditions is omitted, as Boolean connectives of conditions are interpreted as usual.}
  \Description{The semantic clauses of the patterns: the atoms in two
    columns, then concatenation, union, iterations, repetition and
    filtering, and finally the satisfaction of conditions.}
  \label{fig:semantics}
\end{figure}

{Table~\ref{tab:semantics-diff} emphasizes where the three semantics
differ: in their edge-atoms, their zero
iterations, and their concatenation.
}

\begin{example}
  \label{ex:languages}
  The same expression can mean different things in the three languages,
  which is why each language has its own symbol for concatenation. The
  pattern $() \co ()$ of \gqlpat and the pattern $() \csm ()$ of \gqlsym
  match the single-node paths, whereas $() \cz ()$ matches nothing in
  \gqld, since a path never contains two consecutive nodes. The edge-atoms
  of \gqlpat are expressible in the other two languages: $\xrightarrow{y}$
  matches the same paths, with the same assignments, as
  $() \cz \efw{y} \cz ()$ in \gqld and $() \csm \efw{y} \csm ()$ in
  \gqlsym.
  Repetition inherits this distinction: \gqlpat and \gqlsym can merge two
iterations at their common node and thereby match two-edge paths,
whereas the corresponding \gqld pattern juxtaposes the iterations and
matches nothing.
\end{example}

\begin{table}[t]
  \centering
  \footnotesize
  \setcellgapes{3pt}\makegapedcells
  \setlength{\tabcolsep}{3pt}
  \begin{tabular}{|l|l|c|c|c|}
    \hline
    & Mode of concatenation &\makecell{Sem.~of\\ edge-atoms}
    & \makecell{Sem.~of \\ zero iterations}
    & \makecell{Iterations\\ share}\\
    \hline
    \gqlpat
             & {$\pth{n_1, \ldots, n} \co \pth{n, \ldots, n_2} = \pth{n_1, \ldots, n, \ldots, n_2}$}
             & \makecell{edge and\\ endpoints}
             & \makecell{a single\\ node}
             & a node\\
    \hline
    \gqld
             & \makecell[l]{
                 $\pth{\ldots, n} \cz \pth{\fw{e}, \ldots} = \pth{\ldots, n, \fw{e}, \ldots}$\\
                 $\pth{\ldots, \fw{e}} \cz \pth{n, \ldots} = \pth{\ldots, \fw{e}, n, \ldots}$}
             & \makecell{single\\ edge}
             & \makecell{the empty\\ path}
             & nothing\\
    \hline
    \gqlsym
             & \makecell[l]{
                 both of the above, with $\csm$, and\\
                 $\pth{\ldots, \fw{e}} \csm \pth{\fw{e}, \ldots} = \pth{\ldots, \fw{e}, \ldots}$}
             & \makecell{single\\ edge}
             & \makecell{the empty\\ path}
             & \makecell{a node, an edge,\\ or nothing}\\
    \hline
  \end{tabular}
  \caption{The differences between the semantics of the three
    languages. Here $n$, $n_1$ and $n_2$ are nodes, $\fw{e}$ is a
    traversed edge, and each equality holds when its right-hand side is
    a path.}
  \label{tab:semantics-diff}
\end{table}

\subsection{Comparison of the Languages}
\label{sec:comparison}

As Core \gql patterns match only paths that start and end with a node,
we use the following endpoint padding. For every nonempty path $p$, its
\emph{padding} $\hat p$ is obtained by prepending $\src(o)$ when its
first element $o$ is a traversed edge, and appending $\tgt(o')$ when its
last element $o'$ is a traversed edge.

The following theorem compares the semantics of the three languages.

\begin{theorem}
  \label{thm:comparison}
  The following hold:
  \begin{enumerate}
    \item For every \gqlpat pattern $\pi$ there is a \gqlsym pattern $\pi'$
          with $\sem{\pi'} = \sem{\pi}$, and
    \item {for every \gqld pattern $\pi$ there is a \gqlpat pattern
          $\hat\pi$ with $\sem{\hat\pi} = \{(\hat p, \mu) \mid (p, \mu)
          \in \sem{\pi},\ p \neq \pth{}\}$}
  \end{enumerate}
for every edge/node-data graph $G$.
\end{theorem}

Thus, the second item completes every nonempty \gqld match with its
missing endpoint nodes to obtain a \gqlpat match.

{We prove Theorem~\ref{thm:comparison} by induction on patterns. The translation
from \gqlpat to \gqlsym replaces edge-atoms such as $\xrightarrow{y}$ by
$() \csm \efw{y} \csm ()$ (Example~\ref{ex:languages}), every $\co$ by
$\csm$, and every repetition $\sigma^{n..m}$ by $() \csm \sigma^{n..m}$,
whose node $()$ is the match of zero iterations. 
For \gqld, we construct four \gqlpat patterns, one for each combination
of endpoint types, whose matches are the corresponding padded matches,
and take their union. Tracking endpoint types is necessary because
padding does not preserve juxtaposition: $\efw{x}$ and
$() \cz \efw{x} \cz ()$ have the same padded matches, but
$\efw{x} \cz ()$ has matches whereas
$() \cz \efw{x} \cz () \cz ()$ has none.

 To
compare what the languages \emph{express}, we abstract from the graph: a
pattern sees a path only through its data-word
(Definition~\ref{def:path-word}), and compares values only through the
predicates of $\cC$. Two data-words are
\emph{$\cC$-equivalent} if they have the same node or traversed edge at
every position, and every predicate $R \in \cC$ holds of the values at some
positions of one word if and only if it holds 
at the same
positions of the other.

\begin{definition}
  \label{def:property}
  \label{def:expresses}
  A \emph{property} is a set $P$ of
  data-words that is closed under $\cC$-equivalence. The
  \emph{property $ P_\pi$ of a pattern} $\pi$ is
  $
    P_\pi = \{ w_p \mid p \text{ matches } \pi \text{ in some
    edge/node-data graph} \},
  $
  and $\pi$ \emph{expresses} a property $P$ if $P_\pi = P$. A language
  $\mathcal{L} \in \{\gqld, \gqlpat, \gqlsym\}$ expresses $P$ if at least one of its
  patterns does.
\end{definition}

Closure under $\cC$-equivalence is the usual invariance of
data-word languages under maps of the
data~\cite{bojanczyk_automata_2014,libkin_querying_2016}.
{The following corollary concerns \emph{properties of paths} that start
and end with a node.

\begin{corollary}
\label{cor:comparison}
  Every property of paths that start and end with a node that \gqld
  expresses is expressed by \gqlpat, and every property that \gqlpat expresses
  is expressed by \gqlsym.
\end{corollary}
\begin{example}
  \label{ex:running}
  The property that a path consists of two forward edges whose values are
  equal is expressed in \gqld by
  $
    \bigl(() \cz \efw{x} \cz () \cz \efw{y} \cz ()\bigr)
    \langle x.\mathsf{value} = y.\mathsf{value}\rangle,
  $
  and in \gqlpat by
  $
    \bigl(\xrightarrow{x} \co \xrightarrow{y}\bigr)
    \langle x.\mathsf{value} = y.\mathsf{value}\rangle,
  $
  {which} pads the edge matches with their endpoints and merges their
  common node.
  The property {$\PN{=}$} that a path has at least two nodes, all with the same
  value, is expressed in \gqlpat by
 $ 
    \bigl(((x) \co (\xrightarrow{} + \xleftarrow{}) \co (y))
    \langle x.\mathsf{value} = y.\mathsf{value}\rangle\bigr)^{1..\infty},
  $
  and in \gqlsym by
  $
    \bigl(((x) \csm (\efw{} + \ebw{}) \csm (y))
    \langle x.\mathsf{value} = y.\mathsf{value}\rangle\bigr)^{1..\infty}.
  $
\end{example}

In both patterns, consecutive iterations share and compare a node; in
\gqld, they share nothing. Corollary~\ref{cor:expressiveness} will show
that this difference makes both inclusions of
Corollary~\ref{cor:comparison} strict.

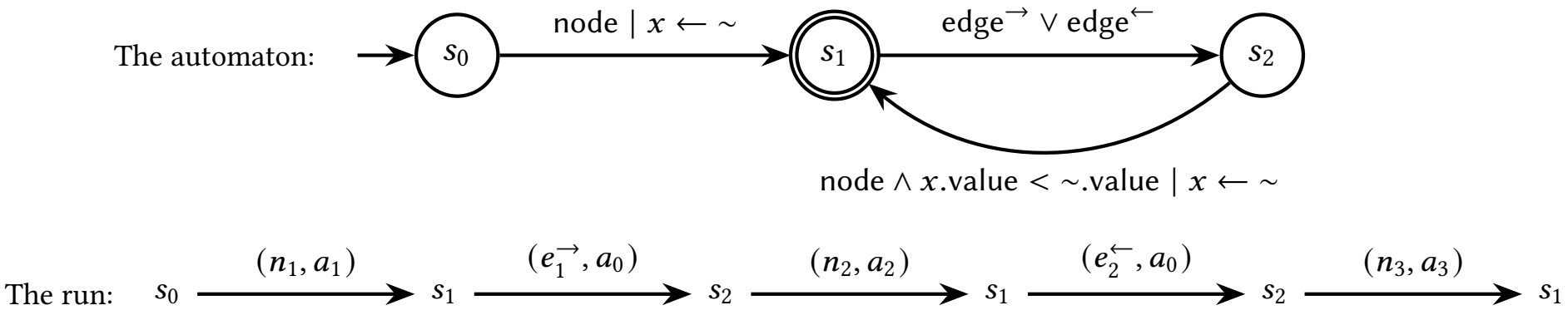
\begin{figure}[t]
  \centering
  \begin{tikzpicture}[aut]
    \node[state, initial, initial text=] (q0) at (0, 0) {$s_0$};
    \node[state, accepting] (q1) at (3.0, 0) {$s_1$};
    \node[state] (q2) at (6.4, 0) {$s_2$};
    \draw[->] (q0) -- node[above] {$\nodet \mid x \leftarrow \cur$} (q1);
    \draw[->] (q1) -- node[above] {$\fw{\edget} \lor \bw{\edget}$} (q2);
    \draw[->] (q2) to[bend left=40] node[below, align=center]
      {$\nodet \land x.\mathsf{value} < \cur.\mathsf{value}
        \mid x \leftarrow \cur$} (q1);
    \foreach \s/\x [count=\i] in {s_0/-2.3, s_1/-0.1, s_2/2.1, s_1/4.3, s_2/6.5, s_1/8.7}
      \node (r\i) at (\x, -1.9) {$\s$};
    \draw[->] (r1) -- node[above] {$(n_1, a_1)$} (r2);
    \draw[->] (r2) -- node[above] {$(\fw{e_1}, a_0)$} (r3);
    \draw[->] (r3) -- node[above] {$(n_2, a_2)$} (r4);
    \draw[->] (r4) -- node[above] {$(\bw{e_2}, a_0)$} (r5);
    \draw[->] (r5) -- node[above] {$(n_3, a_3)$} (r6);
    \node[anchor=east, black] at (-1.0, 0) {The automaton:};
    \node[anchor=east, black] at (-2.6, -1.9) {The run:};
  \end{tikzpicture}
  \caption{{An \sra with one register $x$. The letter being read is
    $\cur$, a} type $\tau$ used as a guard stands
    for $\cur.\mathsf{type} = \tau${,} the guard $\fw{\edget} \lor
    \bw{\edget}$ accepts an edge traversed in either direction, and
    $x \leftarrow \cur$ stores the letter read in $x$. \protect
    {The run is the automaton's} accepting run on the data-word of the path
    $\pth{n_1, \fw{e_1}, n_2, \bw{e_2}, n_3}$, with node values
    $a_1 < a_2 < a_3$; each node letter is stored in $x$ and compared
    with the next.}
  \Description{An automaton with states s0, s1, s2, where s1 is
    accepting. From s0, a node is stored in x and leads to s1; an edge
    leads from s1 to s2; a node with a larger value than x leads back to
    s1 and is stored in x.}
  \label{fig:sra-example}
\end{figure}
\section{From Patterns to Automata}
\label{sec:sra}

We capture the patterns of the three languages by symbolic register
automata (\sra{}s), which read the data-word of a path from left to right
and store ids and values in registers. {Our construction adapts the
standard translation of regular expressions with memory into register
automata~\cite{libkin_querying_2016} to \gqlpat. As
there, variables give rise to registers
(Theorem~\ref{thm:translation}); unlike there, registers store the
objects of a path together with their values, and the translation
accounts for node and edge occurrences, traversal directions, and the
three concatenation semantics. A new iteration clears the registers of
the variables that only the previous iteration binds.

We use this translation as a tool for proving inexpressibility, and do
not claim a converse translation.} Section~\ref{sec:memory} uses it to
turn register lower bounds into variable lower bounds.

\subsection{Symbolic Register Automata}
\label{sec:sra-def}

Symbolic register automata~\cite{dantoni_symbolic_2019,alevizos_symbolic_2018,alevizos_complex_2024}
combine the symbolic guards of symbolic
automata~{\cite{watson_implementing_1996,veanes_rex_2010,dantoni_power_2017}} with the registers of register
automata~{\cite{kaminski_finite-memory_1994,neven_finite_2004}}. They read
the data-words of Section~\ref{sec:data-words}.

Before the formal definition, consider the \sra of Figure~\ref{fig:sra-example},
which checks that the node values along a path strictly
increase. The automaton stores the first node in its \emph{register} $x$.
After each edge, it checks that the next node has a larger value than
the node in $x$, and stores the new node in $x$, since the node after it
is compared with it.

Let $X$ be a finite set of registers, and let $\cur \notin X$ denote the letter currently read. A \emph{valuation} {is
a partial function $\nu$ from $X$ to pairs of an id and a value,} and
$\mathsf{val}(\nu)$ is the set of values it stores.

\begin{definition}
  \label{def:guard-sat}
  The \emph{guards} over $X$ are given by the grammar
  \begin{align*}
    \varphi \;::=\;& \top \;\mid\; x.\mathsf{type} = \tau
    \;\mid\; x.\mathsf{id} = y.\mathsf{id}
    \;\mid\; R(x_1.\mathsf{value}, \ldots, x_k.\mathsf{value}) 
    \;\mid\; \neg\varphi \;\mid\; \varphi \land \varphi \;\mid\; \varphi
    \lor \varphi,
  \end{align*}
  where $x, x_1, \ldots, x_k, y \in X \cup \{\cur\}$,
  $\tau \in \{\nodet, \fw{\edget}, \bw{\edget}\}$, and $R \in \cC$ is a
  comparison predicate of arity $k$. We write $\bot$ for $\neg\top$. For a
  letter $a \in \Gamma$ and a valuation $\nu$, the symbol $\cur$ refers to
  $a$, and a register $x \in \dom(\nu)$ refers to the pair $\nu(x)$ of an
  id and a value. A guard $\varphi$ is \emph{satisfied} by $(a, \nu)$,
  written $(a, \nu) \models \varphi$, if it holds when every atom is
  evaluated as follows: an atom that mentions a register outside
  $\dom(\nu)$ is false; $x.\mathsf{type} = \nodet$ holds if the id that
  $x$ refers to is a node; $x.\mathsf{type} = \fw{\edget}$ and
  $x.\mathsf{type} = \bw{\edget}$ hold if $x$ is $\cur$ and the first
  component of $a$ is a forward or a backward traversed edge, respectively;
  $x.\mathsf{id} = y.\mathsf{id}$ holds if $x$ and $y$ refer to the same
  id; and $R(x_1.\mathsf{value}, \ldots, x_k.\mathsf{value})$ holds if the
  values that $x_1, \ldots, x_k$ refer to form a tuple of $R$. The Boolean
  connectives are interpreted as usual.
\end{definition}

Every condition $\theta$ with $\vars(\theta) \subseteq X$ is a guard over
$X$. Registers store ids and values but not directions, so
$x.\mathsf{type} = \fw{\edget}$ never holds for a register $x$: a path
that goes along an edge $e$ and back reads it as $(\fw{e}, \lambda(e))$
and then as $(\bw{e}, \lambda(e))$, and a run relates the two by their ids.

\begin{definition}
  \label{def:sra}
  A \emph{symbolic register automaton} (\sra) is a tuple
  $A = (Q, q_0, X, \Delta, F)$, where $Q$ is a finite set of states,
  $q_0 \in Q$ is the initial state, $X$ is a finite set of registers,
  $F \subseteq Q$ is the set of accepting states, and $\Delta$ is a finite
  set of \emph{transitions} $q \tr{\varphi}{W, C} q'$, where $q$ and $q'$
  are states, $\varphi$ is a guard over $X$, and $W, C \subseteq X$ are
  disjoint sets of registers. Reading a letter $a$ from a valuation $\nu$,
  the transition writes $(a.\mathsf{id}, a.\mathsf{value})$ into the
  registers of $W$ and clears the registers of $C$, which leads to
  \[
    \nu[W, C, a] \;=\; \nu|_{X \setminus (W \cup C)} \;\cup\; \{x \mapsto
    (a.\mathsf{id}, a.\mathsf{value}) \mid x \in W\},
  \]
  where $\nu|_Z$ denotes the restriction of $\nu$ to domain $Z$. A
  \emph{configuration} of $A$ is a pair $(q, \nu)$ of a state $q$ and a
  valuation $\nu$. A \emph{run} of $A$ on a data-word $w = a_1 \cdots a_n$
  is a sequence of configurations $(q_i, \nu_i)$, $0 \leq i \leq n$, where
  $q_0$ is the initial state and $\nu_0 = \emptyset$, such that for every
  $1 \leq i \leq n$, the set of transitions $\Delta$ contains a transition
  $q_{i-1} \tr{\varphi}{W, C} q_i$ with $(a_i, \nu_{i-1}) \models \varphi$
  and $\nu_i = \nu_{i-1}[W, C, a_i]$. The run is \emph{accepting} if
  $q_n \in F$, and its \emph{result} is $\nu_n$. A run \emph{from} a
  configuration $(q, \nu)$ is defined with $(q, \nu)$ in
  place of $(q_0, \emptyset)$. The automaton $A$ \emph{accepts} a
  data-word $w$ if it has an accepting run on $w$.
\end{definition}

We omit empty sets, and write $x \leftarrow \cur$ for $W = \{x\}$ and
$x \leftarrow \bot$ for $C = \{x\}$. In the examples, a type $\tau$ used
as a guard stands for $\cur.\mathsf{type} = \tau$.
\subsection{Capturing Patterns}
\label{sec:capture}
\label{sec:translation}

The automaton of a pattern accepts the data-words 
of its matching paths, and the result of an accepting 
run stores the ids and values of the objects bound to 
the variables.

\begin{definition}
  \label{def:capture}
  A valuation $\nu$ \emph{stores} an assignment $\mu$ if, for every
  $x \in \dom(\mu)$, the register $x$ stores the pair
  $\nu(x) = (\mu(x), \lambda(\mu(x)))$. An
  \sra $A$ \emph{captures} a pattern $\pi$ if for every edge/node-data
  graph $G$ and every path $p \in \Paths(G)$:
  \begin{itemize}
    \item (\emph{completeness}) for every assignment $\mu$ with
          $(p, \mu) \in \sem{\pi}$, $A$ has an accepting run on $w_p$
          whose result {$\nu$} stores $\mu$; and
    \item (\emph{soundness}) {for every accepting run of $A$ on
          $w_p$, its result $\nu$} stores some assignment $\mu$ with
          $(p, \mu) \in \sem{\pi}$.
  \end{itemize}
\end{definition}

So if $A$ captures $\pi$, a path $p$ matches $\pi$ if and only if
$A$ accepts $w_p$.

\begin{example}
  \label{ex:sra-capture}
  The automaton $A$ of {Figure~\ref{fig:sra-example}} captures the \gqlpat pattern
  \[
    \pi_< = \bigl(((x) \co (\xrightarrow{} + \xleftarrow{}) \co (y))
    \langle x.\mathsf{value} < y.\mathsf{value}\rangle\bigr)^{0..\infty},
  \]
  which differs from the pattern of Example~\ref{ex:running} in comparing
  by $<$ and in allowing zero iterations, which match a single node. A
  repetition exports no variables, so every match of $\pi_<$ has the
  empty assignment, which every valuation stores; capturing $\pi_<$
  thus means that $A$ accepts exactly the data-words of the paths that
  match $\pi_<$. Even though the pattern has two variables, $A$ has only one
  register, since consecutive iterations share a node: the node that ends
  one iteration, stored in $x$, starts the next, as $n_2$ does in the run
  of Figure~\ref{fig:sra-example}.
\end{example}

We work with patterns in the following \emph{normal form}. A pattern is
in normal form if it
satisfies
two conditions: (i) in every
subpattern $\sigma\langle\theta\rangle$, the condition $\theta$ tests
only free variables of $\sigma$; and (ii) the local variables of every
repetition $\sigma^{n..m}$, which are cleared at every iteration, occur
nowhere outside it.
The first condition lets every filter become a guard over the registers
of its subautomaton. The second ensures that one register per variable
suffices: a variable bound inside a repetition is not also needed
outside it.
Every pattern has an equivalent normal-form pattern in the same language,
with the same free variables. We henceforth assume patterns are in normal form.

\begin{theorem}
  \label{thm:translation}
  {For every $\mathcal{L} \in \{\gqld, \gqlpat, \gqlsym\}$ and every normal-form pattern
  $\pi$ of $\mathcal{L}$, there} is an \sra $A_\pi$ that captures $\pi$,
  with registers $\vars(\pi)$.
\end{theorem}

{The number of states of the constructed automaton $A_\pi$ is linear
in the size of $\pi$. For a finite repetition $\sigma^{n..m}$, this means
that the size counts $m$ copies of $\sigma$, since $A_\pi$ unfolds the
repetition into $m$ copies of $A_\sigma$; an unbounded repetition
$\sigma^{n..\infty}$ counts $n + 1$ copies.}  

\subsection{Proof Idea of Theorem~\ref{thm:translation}: Building the Automata}
\label{sec:constructions}
We construct $A_\pi$ by induction on $\pi$. Atoms give letter-reading
transitions that store bound objects in their variables' registers, and
filters become guards. In a concatenation, a variable bound on both
sides is checked rather than overwritten. For a repetition, the
construction synchronizes the initial and final transitions to read a
shared seam once, then clears the registers local to the completed
iteration. The standard constructions for choice and repetition
complete the automaton; induction proves that it captures $\pi$.

\begin{example}
  \label{ex:repetition}
Consider the \gqlpat pattern
$\sigma = ((x) \co \xrightarrow{} \co (y))
\langle x.\mathsf{value} = y.\mathsf{value}\rangle$ and its automaton
$A_\sigma$, in black in Figure~\ref{fig:repetition}. Consecutive iterations of
$\sigma^{1..\infty}$ share a node, so we
\emph{sync} the transition into the accepting state with the one
that leaves the initial state: the new transition from $s_2$ to $s_1$
reads the shared node once for both iterations, writes it into $x$
and clears $y$.
\end{example}

\begin{figure}[H]
  \centering
  \begin{tikzpicture}[aut]
    \node[state, initial, initial text=] (s0) at (0, 0) {$s_0$};
    \node[state] (s1) at (2.4, 0) {$s_1$};
    \node[state] (s2) at (4.2, 0) {$s_2$};
    \node[state, accepting] (s3) at (9.6, 0) {$s_3$};
    \draw[->] (s0) -- node[above] {$\nodet \mid x \leftarrow \cur$} (s1);
    \draw[->] (s1) -- node[above] {$\fw{\edget}$} (s2);
    \draw[->] (s2) -- node[above]
      {$\nodet \land \cur.\mathsf{value} = x.\mathsf{value}
        \mid y \leftarrow \cur$} (s3);
    \draw[->, new] (s2) to[bend left=45] node[below]
      {$\nodet \land \cur.\mathsf{value} = x.\mathsf{value}
        \mid x \leftarrow \cur,\ y \leftarrow \bot$} (s1);
  \end{tikzpicture}
  \caption{The automaton of the repetition $\sigma^{1..\infty}$ in \gqlpat,
    with the synced transition in red.}
  \Description{An automaton that stores a node in x, reads a forward
    edge, and stores in y a node with the value of x, with a new
    transition from s2 back to s1 that tests the value, stores the node
    in x and clears y.}
  \label{fig:repetition}
\end{figure}
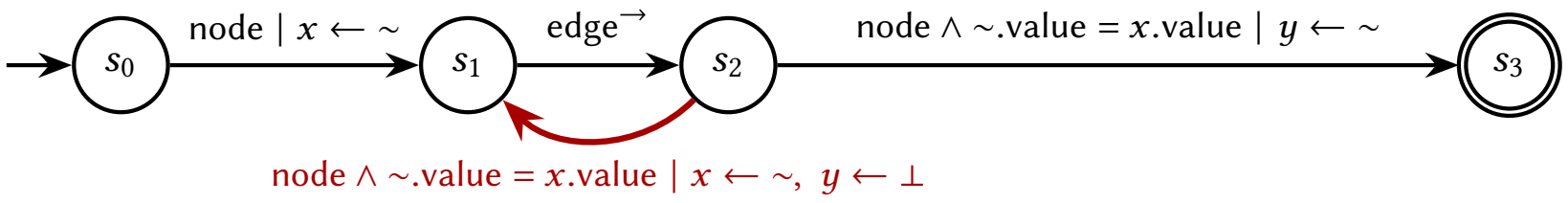

\section{Memory: What Every Accepting Run Must Remember}
\label{sec:memory}
Section~\ref{sec:sra} translates every pattern into an \sra whose
registers are its variables. We now ask how many prefix values an \sra
must retain to recognize a property. A value must be retained if changing
only its comparisons with the remaining suffix can change membership:
without it, a run cannot distinguish the resulting words. The maximum
number of values that must be retained simultaneously is the
\emph{memory} of the property. {Section~\ref{sec:memory-def}
formalizes when a value must be retained {and defines memory}, Section~\ref{sec:memory-thm}
proves the resulting register lower bound for
\sra{}s}, and Section~\ref{sec:memory-patterns} transfers it to
patterns.
\subsection{Pinned Values and Memory}
\label{sec:memory-def}

{Let $P$ be a property, and let $x\, y\, z \in P$ be a data-word.
To test whether the factor $y$ depends on a value $g$ of the rest of the
word, we change the values of $y$ while preserving all comparisons
except those with $g$, and ask whether the resulting word remains in
$P$.} The following definition formalizes these changes.

\begin{definition}
  \label{def:partial-iso}
  A \emph{partial isomorphism on} a finite set $S \subseteq D$ is an
  injective map $h \colon S \to D$ such that for every comparison
  predicate $R \in \cC$ of arity $k$ and all $d_1, \ldots, d_k \in S$,
  \[
    (d_1, \ldots, d_k) \in R \iff (h(d_1), \ldots, h(d_k)) \in R .
  \]
\end{definition}

A partial isomorphism $h$ acts on a data-word by applying $h$ to its
values keeping the ids fixed.

\begin{definition}
  \label{def:memory}
  \label{def:pin-factor}
  {For a property $P$ and data-words $x, y, z$ such that
  $x\, y\, z \in P$, a value \emph{pinned by $y$ in $(x, z)$ for $P$} is
  a value $g \in \mathsf{val}(x\, z)$ such that $x\, h(y)\, z \notin P$
  for some partial isomorphism $h$ on $F \cup \mathsf{val}(y)$ that fixes
  every value of $F = \mathsf{val}(x\, z) \setminus \{g\}$ and for which
  $x\, h(y)\, z$ is a data-word. We denote the set of these values by
  $\mathrm{Pin}_P(x, y, z)$, and write
  $\mathrm{Pin}_P(x, y) = \mathrm{Pin}_P(x, y, \epsilon)$.}
\end{definition}

{An \sra reads a data-word from left to right, so in this section
we study what a suffix $y$ pins in its prefix $x$, that is,
$z = \epsilon$. A factor in the middle of a word can also pin values
that come after it: Section~\ref{sec:overlap} uses this to find where
the values that a factor pins can lie (Example~\ref{ex:pin-factor}).}

{Intuitively, $y$ can use $g$ as a reference point: membership of
$x\, y\, z$ in $P$ depends on how the values of $y$ compare with $g$,
even though their comparisons with every other value of $x$ and $z$ are
unchanged. A value $g$ of an object that occurs both in $y$ and in $x\, z$
is never pinned: $g$ is also a value of $y$, and $h$ must map it to
itself for $x\, h(y)\, z$ to be a data-word. So $h$ fixes every value of
$x\, z$, and $x\, h(y)\, z = h(x\, y\, z)$ is $\cC$-equivalent to
$x\, y\, z$.}

For the following examples, choose a sufficiently long {increasing} sequence
$a_0,\ldots,a_M$ whose index-order-preserving partial maps are partial
isomorphisms.\footnote{Such
sequences exist for every $M$ by Ramsey's theorem~\cite{ramsey_problem_1930}, since $D$ is infinite
and $\cC$ is finite.}

\begin{example}
  \label{ex:pin-equal}
{Consider} the property {$\PN{=}$} of Example~\ref{ex:running}, that a path
  has at least two nodes, all with the same value. Let $n_1, n_2$ be
  distinct nodes and $e_1$ an edge, and let
  \[
    x = (n_1, a_2) \quad\text{and}\quad y = (\fw{e_1}, a_0)(n_2, a_2).
  \]
  Then $xy \in  {\PN{=}}$. The partial isomorphism $h$ that fixes $a_0$ and maps
  $a_2$ to $a_3$ gives
  \[
    x\, h(y) = (n_1, a_2)(\fw{e_1}, a_0)(n_2, a_3) \notin  {\PN{=}},
  \]
  so $y$ pins
  $a_2$, and $\mathrm{Pin}_{ {\PN{=}}}(x, y) = \{a_2\}$.
  If instead $e_1$ is a self-loop on $n_1$ and
  $y = (\fw{e_1}, a_0)(n_1, a_2)$, which revisits $n_1$, then $xy \in  {\PN{=}}$
  but $\mathrm{Pin}_{ {\PN{=}}}(x, y) = \emptyset$: the value $a_2$ of $n_1$ is
  never pinned.
\end{example}

\begin{example}
  \label{ex:pin-distinct-edges}
  Let $ {\PE{\neq}}$ consist of the data-words whose edge letters have
  pairwise distinct values. 
  {Let}
  $
    x = (n_1, a_0)(\fw{e_1}, a_2)(n_2, a_0)(\fw{e_2}, a_4)(n_3, a_0)
   $  and $
    y = (\fw{e_3}, a_3)(n_4, a_0),
  $
  {where all objects are distinct, so that $x\, y \in  {\PE{\neq}}$.}
  Then $\mathrm{Pin}_{ {\PE{\neq}}}(x, y) = \{a_2, a_4\}$: the single edge of
  $y$ is compared with both edges of $x$. To see that $a_2$ is pinned,
  let $F = \mathsf{val}(x) \setminus \{a_2\} = \{a_0, a_4\}$, and let $h$
  be the map on $F \cup \mathsf{val}(y) = \{a_0, a_3, a_4\}$ that maps
  $a_3$ to $a_2$ and fixes $a_0$ and $a_4$, 
  a partial isomorphism by the choice of the $a_i$. It changes only the
  value of $e_3$, so in the data-word $x\, h(y)$, $e_1$ and $e_3$ both have the value $a_2$. Hence
  $x\, h(y) \notin  {\PE{\neq}}$. {The value $a_4$ is pinned in the
  same way.} The node value $a_0$ is not pinned,
  since $ {\PE{\neq}}$ does not constrain node values.
\end{example}

 {To bound the number of registers, we count the values that a single
suffix pins.}

\begin{definition}
  \label{def:mem}
  The \emph{memory} of a property $P$ is
  \[
    \mathrm{mem}(P) = \sup\, \big(\{0\} \cup \{ |\mathrm{Pin}_P(x, y)|
    \mid xy \in P \}\big) \in \mathbb{N} \cup \{\infty\}.
  \]
\end{definition}

\begin{example}
  \label{ex:some-repeats}
  The property $ {\PN{\mathsf{repeat}}}$ of the data-words in which two node letters at different positions
  have the same value has memory~$1$; the table of
  Proposition~\ref{prop:ov} in Section~\ref{sec:overlap} gives the memory
  of more properties. A value $g$ of $x$ is pinned by $y$ only if $g$ is the only
  reason why $xy \in  {\PN{\mathsf{repeat}}}$, that is, no node value repeats
  within $x$ or within $y$, and $g$ is the only value of a node letter of
  $x$ that is also the value of a node letter of $y$. Hence
  $\mathrm{mem}( {\PN{\mathsf{repeat}}}) \leq 1$, and the words
  $x = (n_1, a_2)$ and $y = (\fw{e_1}, a_0)(n_2, a_2)$ of
  Example~\ref{ex:pin-equal} give equality. Indeed, an \sra with one
  register $r$ recognizes $ {\PN{\mathsf{repeat}}}$: it guesses a node,
  stores it in $r$, and accepts after a later node with the same value.
\end{example}

Memory can be infinite. {Example~\ref{ex:pin-distinct-edges}
extends to every $k \geq 1$: if the edges of $x$ have the values
$a_2, a_4, \ldots, a_{2k}$ and those of $y$ the values
$a_3, a_5, \ldots, a_{2k+1}$, then the edge of $y$ with the value
$a_{2i+1}$ pins $a_{2i}$, so $y$ pins $k$ values of $x$, and
$\mathrm{mem}( {\PE{\neq}}) = \infty$.}
Corollary~\ref{cor:memory-vars}, at the end of this section, gives more
properties with infinite memory.

\subsection{Memory Lower-Bounds the Number of Registers}
\label{sec:memory-thm}

We show that every accepting run of an \sra, 
even a nondeterministic one, stores after reading $x$ every value
that $y$ pins in $x$, so memory is a lower bound on the 
number of registers.

\begin{theorem}
  \label{thm:memory}
  For every property $P$, every \sra $A$ with registers $X$ that accepts
  exactly the data-words of $P$, all data-words $x, y$, and every
  accepting run of $A$ on $xy$, the configuration $(q, \nu)$ of the run
  after reading $x$ satisfies
  $\mathrm{Pin}_P(x, y) \subseteq \mathsf{val}(\nu)$.
  Consequently, $\mathrm{mem}(P) \leq |X|$.
\end{theorem}

The bound holds because an \sra cannot tell a word from its image under
a partial isomorphism that fixes the values it stores. The inclusion can
be strict: a suffix may pin nothing although every accepting run stores
a value.

\begin{example}
  \label{ex:pin-nothing}
  Let $A$ be the \sra with one register of
  Example~\ref{ex:some-repeats}, which recognizes $ {\PN{\mathsf{repeat}}}$.
  Let $n_1, \ldots, n_4$ be distinct nodes, $e_1, e_2, e_3$ distinct
  edges, and
  \[
    x = (n_1, a_2)(\fw{e_1}, a_0)(n_2, a_4) \quad\text{and}\quad
    y = (\fw{e_2}, a_0)(n_3, a_2)(\fw{e_3}, a_0)(n_4, a_4).
  \]
  Then $y$ pins nothing in $x$: changing $a_2$ in $y$ keeps the
  repetition of $a_4$, and conversely. Yet every accepting run of $A$ on
  $xy$ stores a value after reading $x$: it chooses nondeterministically
  whether to store $a_2$ or $a_4$, and either choice leads to acceptance.
  So no single value must be kept, although each run keeps
  one.
\end{example}

Memory adapts the Myhill--Nerode view of register automata to
nondeterminism. The \emph{residual} of a prefix $x$ is the set of
suffixes $y$ with $xy \in P$. After reading $x$, a deterministic register
automaton is in a single configuration, from which it accepts exactly
the residual of $x$, so it must store every value of $x$ on which the
residual depends. These are the \emph{memorable} values, whose
replacement by a fresh value changes the residual, and they yield a
Myhill--Nerode-style characterization of deterministic register
automata~\cite{benedikt_what_2010,benedikt_minimal_2010}. There, a
data-word is a sequence of values compared by equality. A
nondeterministic automaton may reach many configurations, none of which
accepts the whole residual. A pinned value therefore concerns a single
suffix $y$ with $xy \in P$, and every accepting run on $xy$ stores it
(Theorem~\ref{thm:memory}). For example, if the node values of $x$ are
pairwise distinct, then every node value of $x$ is memorable for
$\PN{\mathsf{repeat}}$, since appending an edge and a node with this
value gives a word in the residual of $x$, and a fresh value gives a
word outside it. So no deterministic register automaton recognizes
$\PN{\mathsf{repeat}}$, as $x$ can have arbitrarily many node values.
Yet a single suffix pins at most one value, and a nondeterministic \sra
with one register recognizes it (Example~\ref{ex:some-repeats}). A
similar argument is used in~\cite{bojanczyk_automata_2014} for
$\PN{\mathsf{repeat}}$ and $\PE{\neq}$, but not as a general bound.
\subsection{Memory Lower-Bounds the Number of Variables}
\label{sec:memory-patterns}

Theorem~\ref{thm:memory} bounds the memory of a {property} accepted by an
\sra by its number of registers. For a normal-form pattern $\pi$,
Theorem~\ref{thm:translation} gives an \sra $A_\pi$ with registers
$\vars(\pi)$, and thus yields the following variable lower bound.
Although $A_\pi$ may accept non-path data-words, every pinning witness
for a path property remains a path after {reassigning} its values, and is
therefore also a witness for $A_\pi$.

\begin{corollary}
  \label{cor:memory-vars}
  For every $\mathcal{L} \in \{\gqld, \gqlpat, \gqlsym\}$ and every normal-form
  pattern $\pi$ of $\mathcal{L}$,
  $\mathrm{mem}(P_\pi) \leq |\vars(\pi)|$. Moreover, each of the
  following properties $P$ of the paths that start and end with a node
  satisfies $\mathrm{mem}(P) = \infty$, so no pattern of $\mathcal{L}$
  expresses $P$:
  \begin{itemize}
    \item  {$\PN{\neq}$:} the node values of the path are pairwise distinct;
    \item  {$\PE{\neq}$:} the edge values of the path are pairwise distinct;
    \item  {$\PN{\mathsf{pal}}$:} the node values of the path read the same forward and backward.
  \end{itemize}
\end{corollary}

For the first two properties,~\cite{gheerbrant_gql_2024} proves
that no \emph{one-way} pattern, which traverses every edge forward and
concatenates only subpatterns with disjoint variables, expresses
them.
The three properties have infinite memory because the second half of 
a path pins every value of its first half.

\section{Iterations Share Only Their Seams}
\label{sec:overlap}

Section~\ref{sec:memory}, using the \sra translation of
Section~\ref{sec:sra}, ruled out properties of unbounded memory. This
section studies a different restriction: how a repetition can pass
information from one iteration to the next. Recall that, by the
semantics of iteration, {a local variable bound in one iteration} cannot
constrain the next, so iterations can relate their local objects only
{through their \emph{seam}, the element that two consecutive iterations
share}: nothing in \gqld, a node in \gqlpat, and nothing, a node, or an edge
in \gqlsym.

Section~\ref{sec:share} shows that in a long match of a pattern, the part
between two seams of a repetition pins only the values of these seams,
in the sense of Definition~\ref{def:pin-factor}.
Finally, Section~\ref{sec:separations} turns this into a test for
properties and applies it to six properties of paths, yielding the
strict separations.

\subsection{Local Splits of Pattern Matches}
\label{sec:share}

In a long match of a pattern, some repetition has many iterations.
Consecutive iterations meet at a \emph{seam}: the element that their
concatenation identifies, or nothing. We write $\epsilon$, $\shp{N}$
and $\shp{E}$ for the shapes of an empty seam, of a seam that is a node,
and of a seam that is a traversed edge, respectively. 
The \emph{seam shapes}
$\Sh_{\mathcal{L}}$ of {$\mathcal{L} \in \{\gqld, \gqlpat, \gqlsym\}$} are the shapes that its
concatenation allows:
\[
  \Sh_{\gqld} = \{\epsilon\}, \qquad \Sh_{\gqlpat} = \{\shp{N}\}, \qquad
  \Sh_{\gqlsym} = \{\epsilon, \shp{N}, \shp{E}\}.
\]

The local variables of a repetition are forgotten between its
iterations, and this restricts which values can be pinned: the factor
between two seams of a repetition pins only values of these two seams.
In general, a factor may pin values on both of its sides, and pinned
values show where.

{%
\begin{example}
  \label{ex:pin-factor}
  Let ${\PE{<}}$ be the property of the paths that start and
end with a node and whose edge values strictly increase, and let
  \begin{gather*}
    x = (n_1, a_0)(\fw{e_1}, a_2)(n_2, a_0)(\fw{e_2}, a_4), \qquad
    y = (n_3, a_0)(\fw{e_3}, a_6)(n_4, a_0),\\
    z = (\fw{e_4}, a_8)(n_5, a_0)(\fw{e_5}, a_{10})(n_6, a_0),
  \end{gather*}
  where all objects are distinct, so that $x\, y\, z \in  {\PE{<}}$. Then
  $\mathrm{Pin}_{ {\PE{<}}}(x, y, z) = \{a_4, a_8\}$. A partial isomorphism
  that maps $a_6$ to $a_3$ pins $a_4$, and a partial isomorphism that
  maps $a_6$ to $a_9$ pins $a_8$. The values $a_2$ and $a_{10}$ of the
  farther edges are not pinned, since a partial isomorphism that fixes
  $a_4$ and $a_8$ keeps $a_6$ between them, and neither is the node
  value $a_0$.
\end{example}}

{So $ {\PE{<}}$ restricts the values pinned by a factor to those of the
edges that surround it. To formalize this, we name the factorizations
that many seams of this kind give.}

\begin{definition}
  \label{def:local-split}
  Let {$P$ be a property}, let $w \in P$, let {$k \geq 1$}, and let
  $f$ be one of the shapes $\epsilon$, $\shp{N}$ and $\shp{E}$. A
  \emph{local split} of $w$ for $P$ with {$k$} parts and seams of shape $f$
  is a factorization
  \[
    w = x\, s_0\, y_1\, s_1\, y_2 \cdots {y_k\, s_k}\, z
  \]
  into nonempty factors {$y_1, \ldots, y_k$} and seams {$s_0, \ldots, s_k$}
  of shape $f$ such that, for all {$0 \leq i < j \leq k$}, the part
  $y = y_{i+1}\, s_{i+1} \cdots s_{j-1}\, y_j$ between $s_i$ and $s_j$
  pins only values of $s_i$ and $s_j$: if $w = x'\, y\, z'$, then
  $\mathrm{Pin}_P(x', y, z') \subseteq \mathsf{val}(s_i\, s_j)$.
\end{definition}

\begin{figure}[t]
  \centering
  \begin{tikzpicture}[
      seg/.style={draw, minimum height=0.6cm, inner sep=2pt, anchor=west},
      seam/.style={seg, fill=cyan!15, minimum width=0.55cm},
      dots/.style={seg, draw=none, minimum width=0.45cm},
      it/.style={decorate, decoration={brace, amplitude=4pt}, cyan!50!black}]
    \node[seg, minimum width=0.6cm] (x) at (0, 0) {$x$};
    \node[seam] (s0) at (x.east) {$s_0$};
    \node[seg] (y1) at (s0.east) {$y_1$};
    \node[seam] (s1) at (y1.east) {$s_1$};
    \node[seg] (y2) at (s1.east) {$y_2$};
    \node[seam] (s2) at (y2.east) {$s_2$};
    \node[dots] (d1) at (s2.east) {$\cdots$};
    \node[seam, fill=red!20] (si) at (d1.east) {$s_i$};
    \node[seg] (yi) at (si.east) {$y_{i+1}$};
    \node[seam] (sm) at (yi.east) {$s_{i+1}$};
    \node[dots] (d2) at (sm.east) {$\cdots$};
    \node[seam] (sjm) at (d2.east) {$s_{j-1}$};
    \node[seg] (yj) at (sjm.east) {$y_j$};
    \node[seam, fill=red!20] (sj) at (yj.east) {$s_j$};
    \node[dots] (d3) at (sj.east) {$\cdots$};
    \node[seam] (sk) at (d3.east) {$s_k$};
    \node[seg, minimum width=0.6cm] (z) at (sk.east) {$z$};
    \foreach \l/\r in {s0/s1, s1/s2, si/sm, sjm/sj}
      \draw[it] ([yshift=2pt]\l.north) -- ([yshift=2pt]\r.north)
        node[midway, above=3pt] {$\sigma$};
    \draw[decorate, decoration={brace, mirror, amplitude=5pt}]
      ([yshift=-2pt]yi.south west) -- ([yshift=-2pt]yj.south east)
      node[midway, below=6pt] (y) {$y$};
    \draw[->, red!70!black] (y) to[bend left=25] (si.south);
    \draw[->, red!70!black] (y) to[bend right=25] (sj.south);
  \end{tikzpicture}
  \caption{{A local split $w = x\, s_0\, y_1\, s_1 \cdots y_k\, s_k\, z$,
    with the seams $s_0, \ldots, s_k$ in blue. For every two seams
    $s_i$ and $s_j$ with $i < j$, here in red, the part $y$ between them may pin
    values of $s_i$ and $s_j$ (red arrows), but no value of the rest of
    $w$.} {When $w$ is the data-word of a match of a pattern with a
    repetition $\sigma^{n..m}$, the iterations of $\sigma$ 
    impose such a split, whose seams are the elements that consecutive
    iterations share under the concatenation.}}
  \Description{A word drawn as a row of boxes x, s0, y1, ..., si,
    y(i+1), s(i+1), ..., yj, sj, ..., sk, z. A brace groups the boxes
    from y(i+1) to yj as y, and arrows lead from y to si and sj.}
  \label{fig:local-split}
\end{figure}
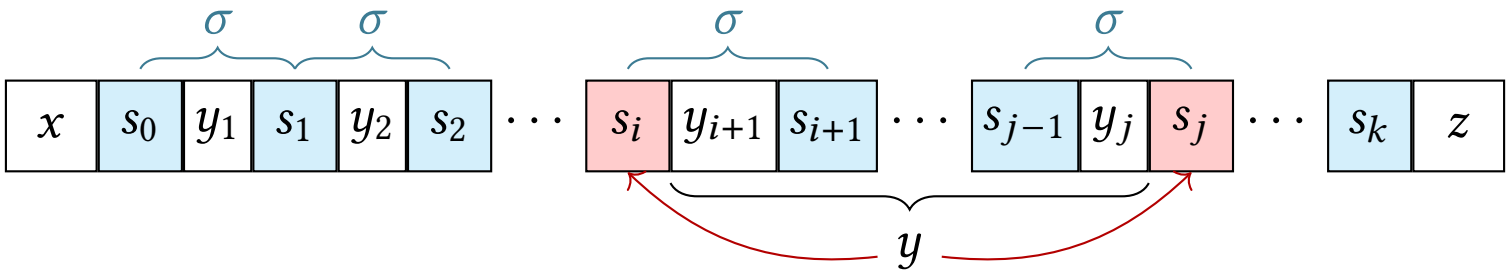

{Figure~\ref{fig:local-split} illustrates a local split.} The condition applies to every pair of seams $s_i,s_j$, not only
consecutive ones. Thus it also constrains the factor between $s_i$ and
$s_j$ when $j>i+1$.

\begin{theorem}
  \label{thm:overlap}
  For {every $\mathcal{L} \in \{\gqld, \gqlpat, \gqlsym\}$}, every pattern $\pi$ of
  $\mathcal{L}$ and every {$k \geq 1$}, there is an $n$ such that every
  $w \in P_\pi$ with {$|w| > n$} has a local split for $P_\pi$
  with {$k$} parts and seams of some shape in $\Sh_{\mathcal{L}}$.
\end{theorem}

\begin{proof}[Proof idea for Theorem~\ref{thm:overlap}]
Choose $n$ larger than every match that avoids an unbounded repetition;
if $\pi$ has none, the claim is vacuous. By induction on $\pi$, every
longer match has seams such that reassigning the part between any two of
them, while fixing the seam values, preserves the match. The key cases
are repetition and filtering.

\emph{Repetition.} Consecutive iterations meet at seams in
$\Sh_{\mathcal{L}}$. If they occur at sufficiently many positions,
choose $k+1$ seams of one shape. Between two chosen seams, every
iteration is either wholly reassigned, preserving its comparisons, or
unchanged. If they occur at few positions, one iteration is long, and
the induction hypothesis supplies its seams.

\emph{Filtering.} Reassigned objects are bound, if at all, only inside
the intervening iterations, whose variables are forgotten. Hence a
condition cannot inspect them, and its truth value is unchanged.
\end{proof}

\begin{example}
  \label{ex:local-seams}
  
  The \gqlsym pattern
  \[
    \pi = () \csm \big((\eboth{u} \csm () \csm \eboth{v})
      \langle u.\mathsf{value} < v.\mathsf{value} \rangle\big)^{1..\infty}
      \csm (),
  \]
  where $\eboth{u}$ stands for $\efw{u} + \ebw{u}$, matches the paths {$p$
  with at least two edges such that $w_p \in  {\PE{<}}$}. %
  Let
  $p = \pth{n_1, \fw{e_1}, n_2, \ldots, \fw{e_m}, n_{m+1}}$, with
  $m \geq 2$, have pairwise distinct objects and strictly increasing edge
  values. Over $w_p$, the iterations of $\pi$ are {$e_t\, n_{t+1}\, e_{t+1}$
  for $1 \leq t < m$}, so the seams are the shared edges
  $e_2, \ldots, e_{m-1}$. For seams $e_i$ and $e_j$ with $i < j$, the part
  between them is $n_{i+1}\, e_{i+1} \cdots e_{j-1}\, n_j${, which, as
  the factor $y$ of Example~\ref{ex:pin-factor}, pins only $\lambda(e_i)$
  and $\lambda(e_j)$}. Hence any {$k + 1$} of these seams give a
  local split of $w_p$ with {$k$} parts.
\end{example}

{In~\cite{gheerbrant_gql_2024}, it is shown} that no one-way pattern
expresses that the edge values of a path increase, by pumping a segment
of a long match, which keeps the match only because concatenated
subpatterns share no variable. Theorem~\ref{thm:overlap} reassigns
values instead, so it also applies to shared variables, backward edges
and values on nodes.

\subsection{Separating the Three Pattern Languages}
\label{sec:separations}

Theorem~\ref{thm:overlap} gives a test for properties of paths, as
Corollary~\ref{cor:memory-vars} does for memory.

\begin{corollary}
  \label{cor:seam-test}
  For every {$\mathcal{L} \in \{\gqld, \gqlpat, \gqlsym\}$}, every property $P$
  that {a pattern of $\mathcal{L}$} expresses and every {$k \geq 1$}, there is an
  $n$ such that {every $w \in P$ with $|w| > n$ has a local split for $P$}
  with {$k$} parts and seams of some shape in $\Sh_{\mathcal{L}}$.
\end{corollary}

We apply this test to six properties.

\begin{proposition}
  \label{prop:ov}
  For each property $P$ below, $\mathrm{mem}(P)$ is as listed. For each
  seam shape $f$, the entry ``yes'' means that for every {$k \geq 1$},
  every long enough word of $P$ has a local split for $P$ with {$k$}
  parts and seams of shape $f$; the entry ``no'' means that arbitrarily
  long words of $P$, the same for all entries ``no'' of the row, have
  no local split for $P$ with four parts and seams of shape $f$.
  \begin{center}
    \begin{tabular}{@{}llcccc@{}}
      \toprule
      & Property of paths & Memory & $\epsilon$ & $\shp{N}$ & $\shp{E}$ \\
      \midrule
      \ovrow{row:repeat} &  {$\PN{\mathsf{repeat}}$:} {some node value repeats} & $1$ & yes & yes & yes \\
      \ovrow{row:eq-nodes} &  {$\PN{=}$:} the nodes all have the same value & $1$ & no & yes & no \\
      \ovrow{row:eq-edges} &  {$\PE{=}$:} the edges all have the same value & $1$ & no & no & yes \\
      \ovrow{row:eq-both} &  {$P_{=}$:} the nodes and the edges all have the same value & $1$ & no & yes & yes \\
      \ovrow{row:alt-nodes} &  {$\PN{\mathsf{alt}}$:} the values of the nodes alternate & $2$ & no & no & no \\
      \ovrow{row:alt-edges} &  {$\PE{\mathsf{alt}}$:} the values of the edges alternate & $2$ & no & no & no \\
      \bottomrule
    \end{tabular}
  \end{center}
  {The same holds, with the same entries, for the variants {~$\PN{<}$
  and~$\PE{<}$} of
  rows~\ref{row:eq-nodes} and~\ref{row:eq-edges} with strictly increasing
  values.}
\end{proposition}

Node values \emph{alternate} if each equals the one two node positions earlier,
whenever it exists. Edge values alternate analogously.
Every property
of the table has finite memory, but their seam requirements differ.
Example~\ref{ex:local-seams} gives the pattern
of~\cite{arenas_compositional_2026} for increasing edge values.

\begin{corollary}
  \label{cor:expressiveness}
  \begin{enumerate}
    \item {$\PN{=}$ and $\PN{<}$ are} expressed
          by \gqlpat and not by \gqld.
    \item {$\PE{=}$ and $\PE{<}$ are} expressed
          by \gqlsym and not by \gqlpat.
    \item Hence, both inclusions of Corollary~\ref{cor:comparison} are
          strict.
    \item {$\PN{\mathsf{alt}}$ and $\PE{\mathsf{alt}}$ are} expressed by no
          pattern of \gqld, \gqlpat or \gqlsym.
  \end{enumerate}
\end{corollary}

{Theorem~\ref{thm:overlap} rests on forgetting: every iteration binds
its variables anew. The dl-RPQs of~\cite{libkin_querying_2025} do not
forget: a test compares the current element with the element last stored
in a variable, however many iterations ago. {Their fragment
without list variables is called \emph{d-RPQs} there, and we adapt it
to our setting.} {As regular expressions with memory
do for register
automata~\cite{libkin_regular_2015,libkin_querying_2016,barcelo_expressive_2015},
d-RPQs correspond to \sra{}s, variable for register.}}

\begin{theorem}
  \label{thm:drpq}
  For every $k \geq 0$, a property of paths is expressed by a d-RPQ with
  at most $k$ variables if and only if it is recognized by an \sra with
  at most $k$ registers. In particular, d-RPQs express {$\PN{\mathsf{alt}}$ and $\PE{\mathsf{alt}}$}, which no
  pattern of \gqld, \gqlpat or \gqlsym expresses.
\end{theorem}

\section{Conclusion}
\label{sec:conclusion}

{We translated every pattern of  \gqlpat and of two variants into
a symbolic register automaton} whose registers are the variables of the
pattern, and derived two necessary conditions for a pattern to express a
property: finite memory, which bounds the number of variables, and local
splits at the seams that its language allows, which bound what
consecutive iterations can share. {We conjecture that together they
are not sufficient; which further measure characterizes the properties
that patterns express is open.}

Our results are stated for edge/node-data graphs, in which every
object carries a single value. Extending them to labeled property
graphs, whose objects carry labels and a value for each of several keys,
raises open questions: what the data-word of a path is, how guards
compare the values of an object at different keys and test its labels,
and how memory counts values when a register holds a whole record. We leave this as an open direction.

\begin{acks}
The authors thank Leonid Libkin, Victor Marsault, Wim Martens, and
Domagoj Vrgoč for helpful discussions.

This work was supported by Israel Science Foundation under Grant No.~2355/24.
\end{acks}

\newpage
\bibliographystyle{ACM-Reference-Format}

\appendix

\section{Proofs for Section~\ref{sec:prelims}}
\label{app:prelims}

This appendix proves the claim of Section~\ref{sec:prelims} that the
three concatenations of paths are associative (Lemma~\ref{lem:assoc}).
Appendices~\ref{app:languages} and~\ref{app:overlap} use it.

\subsection{Associativity}
\label{app:assoc}

Throughout, $G$ is an edge/node-data graph, and all paths are paths in
$G$. For a nonempty path $p$, we write $\first(p)$ and $\last(p)$ for its
first and its last element. A range $o_i, \ldots, o_j$ with $i > j$ is
empty.

A \emph{step} is a pair $(o, o')$ of a node and a traversed edge, in
either order, such that $o' = \tgt(o)$ if $o$ is the traversed edge, and
$o = \src(o')$ if $o'$ is the traversed edge. Every requirement of
conditions~(a) and~(b) of the definition of paths involves a single pair
$(o_i, o_{i+1})$ of consecutive elements, and the requirements on this
pair are exactly that it is a step. Hence a sequence of nodes and
traversed edges is a path if and only if each of its pairs of consecutive
elements is a step. In particular, every contiguous subsequence of a path
is a path, and, since the pairs of consecutive elements of $p$ followed
by $p'$ are those of $p$, those of $p'$, and $(\last(p), \first(p'))$,
for all nonempty paths $p$ and $p'$,
\begin{equation}
  \label{eq:step}\tag{Step}
  p \cz p' \text{ is defined} \iff (\last(p), \first(p')) \text{ is a step}.
\end{equation}

The empty path is a unit for $\cz$ and $\csm$, and a single node is a
unit for $\co$ wherever the merge is defined. Indeed,
for every path $p$, the sequence of $\pth{}$ followed by $p$, and that of
$p$ followed by $\pth{}$, are both $p$, which is a path; so
$\pth{} \cz p = p \cz \pth{} = p$, and, since a merge with $\pth{}$ is
undefined, $\pth{} \csm p = p \csm \pth{} = p$. For a node $n$ and a path
$p = \pth{o_1, \ldots, o_k}$: if $o_1 = n$, then
$\pth{n} \co p = \pth{n, o_2, \ldots, o_k} = p$; and if $o_k = n$, then
$p \co \pth{n} = \pth{o_1, \ldots, o_k} = p$.

The seam concatenation of nonempty paths merges or juxtaposes them,
depending only on the elements at the seam: by the definition of $\csm$
and by~\eqref{eq:step}, for all nonempty paths $p$ and $p'$,
\begin{equation}
  \label{eq:seam}\tag{Seam}
  p \csm p' =
  \begin{cases}
    p \co p' & \text{if } \last(p) = \first(p'),\\
    p \cz p' & \text{if } (\last(p), \first(p')) \text{ is a step},
  \end{cases}
\end{equation}
and $p \csm p'$ is undefined otherwise. The two cases exclude each other,
since exactly one element of a step is a node. In the first case,
$p \co p'$ is $p$ followed by $p'$ without its first element; in the
second, $p \cz p'$ is $p$ followed by $p'$.

\begin{lemma}
  \label{lem:assoc}
  Let $p_1$, $p_2$ and $p_3$ be paths and ${\otimes} \in \{\cz, \co, \csm\}$.
  Then $(p_1 \otimes p_2) \otimes p_3$ is defined if and only if
  $p_1 \otimes (p_2 \otimes p_3)$ is, and then the two are equal.
\end{lemma}

\begin{proof}
  If one of the paths is empty, both sides are undefined for $\co$, and
  equal the concatenation of the other two for $\cz$ and $\csm$, by the
  units. Let the three paths be nonempty. Each of $p_1 \otimes p_2$ and
  $p_2 \otimes p_3$, when defined, is the first path followed by the
  second, without its first element if the operation merges; by
  \eqref{eq:step} and~\eqref{eq:seam}, whether it is defined and whether
  it merges depend only on the last element of the first path and the
  first element of the second. Moreover, $p_1 \otimes p_2$ ends with
  $\last(p_2)$, and $p_2 \otimes p_3$ starts with $\first(p_2)$; if
  $p_2 = \pth{o}$ and the first seam merges, then $\last(p_1) = o$. So
  both sides are defined if and only if both seams, between $p_1$ and
  $p_2$ and between $p_2$ and $p_3$, are defined, and then both are $p_1$
  followed by $p_2$ and by $p_3$, each without its first element if its
  seam merges.
\end{proof}

\section{Proofs for Section~\ref{sec:languages}}
\label{app:languages}

This appendix proves Theorem~\ref{thm:comparison} and
Corollary~\ref{cor:comparison}. After facts on matches, concatenation and
types (Appendix~\ref{app:comparison-basics}), Appendix~\ref{app:gql-sym}
translates \gqlpat into \gqlsym, and Appendix~\ref{app:disj-sym} translates
\gqld into \gqlpat.
Appendix~\ref{app:comparison-proof} assembles the proofs.

\subsection{Matches, Concatenation and Types}
\label{app:comparison-basics}

\begin{lemma}
  \label{lem:bound}
  Let $\mathcal{L} \in \{\gqld, \gqlpat, \gqlsym\}$, let $\pi$ be a pattern
  of $\mathcal{L}$, let $G$ be an edge/node-data graph, and let
  $(p, \mu) \in \sem{\pi}$. Then:
  \begin{enumerate}[label=(\arabic*)]
    \item \label{it:bound-dom} $\dom(\mu) = \fv(\pi)$;
    \item \label{it:bound-obj} $\mu(x)$ is an object of $p$ for every
          $x \in \dom(\mu)$;
    \item \label{it:bound-gql} if $\mathcal{L}$ is \gqlpat, then $p$ is
          nonempty and starts and ends with a node.
  \end{enumerate}
\end{lemma}

\begin{proof}
  By induction on $\pi$, for all matches at once.
  \begin{itemize}
    \item \emph{Node-atoms.} The matches of $(x)$ are the pairs
          $(\pth{n}, \{x \mapsto n\})$ for $n \in N$: the domain is
          $\{x\} = \fv((x))$, $n$ is the object of $\pth{n}$, and
          $\pth{n}$ is nonempty and starts and ends with the node $n$.
          The atom $()$ has the same paths, with $\mue$ and
          $\fv(()) = \emptyset$.
    \item \emph{Edge-atoms.} The matches of an edge-atom with the
          variable $y$ are pairs $(p, \{y \mapsto e\})$, where $p$
          contains $\fw{e}$ or $\bw{e}$, whose object is $e$
          (Figure~\ref{fig:semantics}). In \gqlpat, $p$ is
          $\pth{\src(e), \fw{e}, \tgt(e)}$ or
          $\pth{\tgt(e), \bw{e}, \src(e)}$, which starts and ends with a
          node. An edge-atom without a variable has the same paths, with
          $\mue$ and no free variables.
    \item \emph{Concatenation.} Let $\pi = \pi_1 \otimes \pi_2$, and let
          $(p, \mu) = (p_1 \otimes p_2, \mu_1 \bowtie \mu_2)$ with
          $(p_i, \mu_i) \in \sem{\pi_i}$. By the induction hypothesis,
          $\dom(\mu_1 \bowtie \mu_2) = \fv(\pi_1) \cup \fv(\pi_2) =
          \fv(\pi)$. The path $p_1 \otimes p_2$ is $p_1$ followed by
          $p_2$, possibly without the first element of $p_2$, which is
          then the last element of $p_1$; so every object of $p_i$ is an
          object of $p$, and~\ref{it:bound-obj} follows from the
          induction hypothesis, since $\mu(x) = \mu_i(x)$ for
          $x \in \dom(\mu_i)$. In \gqlpat, ${\otimes} = {\co}$, $p_1$ and
          $p_2$ are nonempty by the induction hypothesis, and
          $p_1 \co p_2$ starts with $\first(p_1)$ and ends with
          $\last(p_2)$ (if $p_2 = \pth{\first(p_2)}$, then
          $\last(p_2) = \first(p_2) = \last(p_1)$), which are nodes.
    \item \emph{Union.} A match of $\pi_1 + \pi_2$ is a match of some
          $\pi_i$, and $\fv(\pi_i) = \fv(\pi_1 + \pi_2)$ by
          well-formedness.
    \item \emph{Repetition.} Let $\pi = \sigma^{n..m}$. By the
          definition of $\semo{\sigma}{k}$, every match of $\pi$ has the
          assignment $\mue$, and $\fv(\pi) = \emptyset$, which
          gives~\ref{it:bound-dom} and~\ref{it:bound-obj}. In \gqlpat, every
          path of $\semo{\sigma}{k}$ is nonempty and starts and ends with
          a node, by induction on $k$: for $k = 0$ it is a single node,
          and for $k + 1$ it is $p \co p'$ for a match $(p, \mu)$ of
          $\sigma$, to which the induction hypothesis on $\sigma$
          applies, and a path $p'$ of $\semo{\sigma}{k}$, as in the case
          of concatenation.
    \item \emph{Filtering.} The matches of $\sigma\langle\theta\rangle$
          are matches of $\sigma$, and
          $\fv(\sigma\langle\theta\rangle) = \fv(\sigma)$.
    \qedhere
  \end{itemize}
\end{proof}

In particular, if $(\pth{}, \mu)$ is a match of $\pi$, then
$\dom(\mu) = \emptyset$ by~\ref{it:bound-obj}, so $\mu = \mue$, and
$\fv(\pi) = \emptyset$ by~\ref{it:bound-dom}.

\begin{lemma}
  \label{lem:assoc-patterns}
  Let $\mathcal{L} \in \{\gqld, \gqlpat, \gqlsym\}$ with concatenation
  $\otimes$, and let $\pi_1, \pi_2, \pi_3$ be patterns of $\mathcal{L}$.
  Then $(\pi_1 \otimes \pi_2) \otimes \pi_3$ and
  $\pi_1 \otimes (\pi_2 \otimes \pi_3)$ have the same free variables, and
  the same semantics on every edge/node-data graph.
\end{lemma}

\begin{proof}
  Both have the free variables $\fv(\pi_1) \cup \fv(\pi_2) \cup \fv(\pi_3)$.
  Unfolding the clause for concatenation twice, $(p, \mu)$ matches either
  side if and only if there are matches $(p_i, \mu_i)$ of $\pi_i$ that satisfy
  conditions on the paths and on the assignments. Since
  $\mu_1 \bowtie \mu_2 = \mu_1 \cup \mu_2$, the latter say on both sides that
  $\mu_1, \mu_2, \mu_3$ are pairwise compatible and
  $\mu = \mu_1 \cup \mu_2 \cup \mu_3$; the former agree by Lemma~\ref{lem:assoc}.
\end{proof}

Hence we omit parentheses in concatenations of patterns.

Unlike \gqlpat, \gqld has matches with the empty path, which the
translation into \gqlpat treats apart. A \gqld pattern $\pi$
\emph{matches the empty path} if
$(\pth{}, \mue) \in \sem{\pi}$. This does not depend on $G$, by
induction on $\pi$: no atom matches the empty path; $\pi_1 \cz \pi_2$
matches it if and only if $\pi_1$ and $\pi_2$ do, since a juxtaposition
is empty if and only if both paths are, and the assignments are then
$\mue$ (Lemma~\ref{lem:bound}); $\pi_1 + \pi_2$ matches it if and only
if $\pi_1$ or $\pi_2$ does; $\sigma^{n..m}$ matches it if and only if
$n = 0$ or $\sigma$ does; and $\sigma\langle\theta\rangle$ matches it if
and only if $\sigma$ does and $G, \mue \models \theta$, which does not
depend on $G$, since every predicate atom of $\theta$ mentions a
variable, and is therefore false under $\mue$.

The translations also need patterns with given free variables and no
match. For a finite set $X = \{x_1, \ldots, x_j\}$ of variables, let
$\bot_X = ((x_1) \otimes \cdots \otimes (x_j))\langle\bot\rangle$, where
$\otimes$ is the concatenation of the language, and
$\bot_\emptyset = ()\langle\bot\rangle$. Then $\fv(\bot_X) = X$, and
$\bot_X$ has no match, since no assignment satisfies $\bot$.

The translation from \gqld into \gqlpat pads a match with nodes only at
the ends that are traversed edges, so it keeps track of the ends of the
matches. The \emph{type} $\ty(p)$ of a nonempty path $p$ is the word of
two symbols $\shp{N}$ or $\shp{E}$, the first saying whether $\first(p)$
is a node or a traversed edge and the second saying the same of
$\last(p)$: $\NN$, $\NE$, $\EN$ or $\EE$. Two types are
\emph{compatible} if the second symbol of the first differs from the
first symbol of the second. For example, $\NE$ and $\NN$ are compatible,
whereas $\NE$ and $\EN$ are not.

If $p \cz p'$ is defined for nonempty paths $p$ and $p'$, then $\ty(p)$
and $\ty(p')$ are compatible, since $(\last(p), \first(p'))$ is a step,
by~\eqref{eq:step}, and exactly one element of a step is a node. If
$p_1, \ldots, p_k$,
$k \geq 1$, are nonempty paths and $p_1 \cz \cdots \cz p_k$ is defined,
then this path starts with $\first(p_1)$ and ends with $\last(p_k)$, so
its type consists of the first symbol of $\ty(p_1)$ and the second symbol
of $\ty(p_k)$.

\subsection{From \gqlpat to \gqlsym}
\label{app:gql-sym}

For a \gqlpat pattern $\pi$, define the \gqlsym pattern $\pi'$ by induction
on $\pi$:
\begin{gather*}
  (x)' = (x), \qquad (\xrightarrow{y})' = () \csm \efw{y} \csm (),
  \qquad (\xleftarrow{y})' = () \csm \ebw{y} \csm (), \\
  (\pi_1 \co \pi_2)' = \pi'_1 \csm \pi'_2, \qquad
  (\pi_1 + \pi_2)' = \pi'_1 + \pi'_2, \qquad
  (\sigma^{n..m})' = () \csm \sigma'^{\,n..m}, \qquad
  (\sigma\langle\theta\rangle)' = \sigma'\langle\theta\rangle,
\end{gather*}
and likewise for the atoms without a variable.

\begin{lemma}
  \label{lem:gql-sym}
  For every \gqlpat pattern $\pi$, $\fv(\pi') = \fv(\pi)$, and for every
  edge/node-data graph $G$, $\sem{\pi'} = \sem{\pi}$, where the left side
  is the semantics of \gqlsym and the right side that of \gqlpat.
\end{lemma}

\begin{proof}
  The atom $()$ has no variable, so every clause of the definition keeps
  the free variables, and $\fv(\pi') = \fv(\pi)$; in particular,
  $\pi'_1 + \pi'_2$ is well-formed. We show $\sem{\pi'} = \sem{\pi}$ by
  induction on $\pi$. By Lemma~\ref{lem:bound}\ref{it:bound-gql}, every
  match of a \gqlpat pattern is nonempty and starts and ends with a node.
  For nonempty paths $p$ and $p'$ such that $p$ ends with a node and $p'$
  starts with a node, $p \cz p'$ is undefined, since two nodes would be
  consecutive, so by the definition of $\csm$,
  \begin{equation}
    \label{eq:node-seam}\tag{Node}
    p \csm p' = p \co p' \quad \text{(both sides defined or both undefined)}.
  \end{equation}

  \emph{Atoms.} The clause for $(x)$ is the same in both languages. By
  Lemma~\ref{lem:assoc-patterns}, the matches of
  $() \csm \efw{y} \csm ()$ are the pairs
  $(\pth{u} \csm \pth{\fw{e}} \csm \pth{u'}, \{y \mapsto e\})$ for nodes
  $u, u'$ and edges $e$ such that the path is defined. The merge
  $\pth{u} \co \pth{\fw{e}}$ is undefined, since $u \neq \fw{e}$, so
  $\pth{u} \csm \pth{\fw{e}}$ is the juxtaposition, which is defined if
  and only if $(u, \fw{e})$ is a step, that is, $u = \src(e)$. Likewise,
  $\pth{u, \fw{e}} \csm \pth{u'}$ is defined if and only if
  $u' = \tgt(e)$. So the matches are the pairs
  $(\pth{\src(e), \fw{e}, \tgt(e)}, \{y \mapsto e\})$, which are the
  matches of $\xrightarrow{y}$. For $\xleftarrow{y}$, the same argument
  with $\bw{e}$, $\src(\bw{e}) = \tgt(e)$ and $\tgt(\bw{e}) = \src(e)$
  gives the matches $(\pth{\tgt(e), \bw{e}, \src(e)}, \{y \mapsto e\})$
  of $\xleftarrow{y}$. Without a variable, the assignment is $\mue$
  instead.

  \emph{Concatenation.} Let $\pi = \pi_1 \co \pi_2$. By definition,
  $\sem{\pi'}$ is the set of pairs $(p_1 \csm p_2, \mu_1 \bowtie \mu_2)$
  with $(p_i, \mu_i) \in \sem{\pi'_i}$, $p_1 \csm p_2$ defined and
  $\mu_1 \sim \mu_2$. By the induction hypothesis,
  $\sem{\pi'_i} = \sem{\pi_i}$, so $p_1$ and $p_2$ are paths of matches
  of \gqlpat patterns, and $p_1 \csm p_2 = p_1 \co p_2$, with the same
  definedness, by~\eqref{eq:node-seam}. These are the pairs that make up
  $\sem{\pi}$.

  \emph{Union and filtering.} By the induction hypothesis,
  $\sem{\pi'_1 + \pi'_2} = \sem{\pi'_1} \cup \sem{\pi'_2} =
  \sem{\pi_1} \cup \sem{\pi_2} = \sem{\pi_1 + \pi_2}$, and
  $\sem{\sigma'\langle\theta\rangle}$ and
  $\sem{\sigma\langle\theta\rangle}$ are the matches of
  $\sem{\sigma'} = \sem{\sigma}$ whose assignments satisfy $\theta$.

  \emph{Repetition.} Let $\pi = \sigma^{n..m}$, and let $S_k$ and $T_k$
  be the set $\semo{\sigma'}{k}$ of \gqlsym and the set
  $\semo{\sigma}{k}$ of \gqlpat. We first show $S_k = T_k$ for $k \geq 1$,
  by induction on $k$. For $k = 1$,
  $S_1 = \{(p \csm \pth{}, \mue) \mid (p, \mu) \in \sem{\sigma'}\} =
  \{(p, \mue) \mid (p, \mu) \in \sem{\sigma}\}$, by the units of
  Appendix~\ref{app:assoc} and the induction hypothesis on $\sigma$; and
  $T_1$ is the set of pairs $(p \co \pth{u}, \mue)$ with
  $(p, \mu) \in \sem{\sigma}$ and $p \co \pth{u}$ defined, that is,
  $u = \last(p)$, and then $p \co \pth{u} = p$. For $k + 1$, $S_{k+1}$
  is the set of pairs $(p \csm p', \mue)$ with
  $(p, \mu) \in \sem{\sigma'} = \sem{\sigma}$ and $(p', \mue) \in S_k =
  T_k$, and $T_{k+1}$ is defined in the same way with $\co$. The paths
  $p$ and $p'$ are paths of matches of the \gqlpat patterns $\sigma$ and
  $\sigma^{k..k}$, so $p \csm p' = p \co p'$ by~\eqref{eq:node-seam}, and
  $S_{k+1} = T_{k+1}$. For $k = 0$, $S_0 = \{(\pth{}, \mue)\}$ and
  $T_0 = \{(\pth{u}, \mue) \mid u \in N\}$.

  The matches of $() \csm \sigma'^{\,n..m}$ are the pairs
  $(\pth{u} \csm p, \mue)$ with $u \in N$ and $(p, \mue) \in S_k$ for
  some $n \leq k \leq m$, whenever $\pth{u} \csm p$ is defined. If
  $k \geq 1$, then $p$ is the path of an element of $T_k$, which is
  nonempty and starts with a node; so $\pth{u} \cz p$ is undefined, and
  $\pth{u} \csm p = \pth{u} \co p$ is defined if and only if
  $u = \first(p)$, and is then $p$. This gives exactly the elements of
  $T_k$. If $k = 0$, which requires $n = 0$, then
  $\pth{u} \csm \pth{} = \pth{u}$, which gives exactly the elements of
  $T_0$. Hence the matches of $\pi'$ are those of
  $\bigcup_{n \leq k \leq m} T_k = \sem{\sigma^{n..m}}$.
\end{proof}

\subsection{From \gqld to \gqlpat}
\label{app:disj-sym}

The translation, Lemma~\ref{lem:typed}, reduces a repetition to
repetitions with the bounds $1..1$, $0..0$ and $0..\infty$, and describes the matches of
$\sigma^{0..\infty}$ by the sequence of types of their iterations.

\begin{lemma}
  \label{lem:iterations}
  Let $\sigma$ be a \gqld pattern and $G$ an edge/node-data graph.
  \begin{enumerate}[label=(\arabic*)]
    \item \label{it:iter-k} For every $k \geq 0$, $\semo{\sigma}{k}$ is
          the set of pairs $(p_1 \cz \cdots \cz p_k, \mue)$ for matches
          $(p_i, \mu_i)$ of $\sigma$ such that the juxtaposition is
          defined, where the juxtaposition of no paths is $\pth{}$.
    \item \label{it:iter-bounds} For $0 \leq n \leq m \leq \infty$ with
          $n < \infty$, let $\rho_{n,m}$ be the concatenation of $n$
          copies of $\sigma^{1..1}$, followed by $m - n$ copies of
          $\sigma^{1..1} + \sigma^{0..0}$ if $m < \infty$, and by
          $\sigma^{0..\infty}$ if $m = \infty$, and let
          $\rho_{0,0} = \sigma^{0..0}$. Then $\fv(\rho_{n,m}) = \emptyset$
          and $\sem{\rho_{n,m}} = \sem{\sigma^{n..m}}$.
  \end{enumerate}
\end{lemma}

\begin{proof}
  \ref{it:iter-k} By induction on $k$. For $k = 0$, this is the
  definition. For $k + 1$, $\semo{\sigma}{k+1}$ is the set of pairs
  $(p \cz p', \mue)$ with $(p, \mu) \in \sem{\sigma}$ and
  $(p', \mue) \in \semo{\sigma}{k}$, where
  $p' = p_2 \cz \cdots \cz p_{k+1}$ by the induction hypothesis; by
  Lemma~\ref{lem:assoc} and the units, $p \cz p'$ is
  $p \cz p_2 \cz \cdots \cz p_{k+1}$, with the same definedness.

  \ref{it:iter-bounds} Every operand of $\rho_{n,m}$ is a repetition or
  a union of repetitions, so $\fv(\rho_{n,m}) = \emptyset$, and all
  assignments of matches of operands are $\mue$
  (Lemma~\ref{lem:bound}). By~\ref{it:iter-k}, the matches of
  $\sigma^{1..1}$ are the pairs $(p, \mue)$ for the matches $(p, \mu)$
  of $\sigma$; those of $\sigma^{1..1} + \sigma^{0..0}$ are these and
  $(\pth{}, \mue)$; and those of $\sigma^{0..\infty}$ are the pairs
  $(p_1 \cz \cdots \cz p_k, \mue)$, $k \geq 0$. By
  Lemma~\ref{lem:assoc-patterns} and Lemma~\ref{lem:assoc}, a match of
  $\rho_{n,m}$ is a pair $(p, \mue)$ where $p$ is the juxtaposition of the
  paths of matches of its operands, and, since $\pth{}$ is a unit for
  $\cz$, $p$ is the juxtaposition of the paths of $k$ matches of
  $\sigma$, where $k$ is $n$ plus the number of operands
  $\sigma^{1..1} + \sigma^{0..0}$ that match one iteration, so
  $n \leq k \leq m$, or $n$ plus any number if $m = \infty$.
  Conversely, every such juxtaposition with $n \leq k \leq m$ is
  obtained in this way. By~\ref{it:iter-k}, the matches of $\rho_{n,m}$
  are therefore those of $\bigcup_{n \leq k \leq m} \semo{\sigma}{k} =
  \sem{\sigma^{n..m}}$. For $n = m = 0$, this is the definition.
\end{proof}

The repetitions of \gqlpat concatenate iterations by $\co$ instead of $\cz$.
When the types of consecutive iterations are compatible, that is, when
every seam joins a node and a traversed edge, $\co$ applied to the
paddings (Section~\ref{sec:comparison}) of the iterations agrees with
$\cz$ (Lemma~\ref{lem:padding} below). Otherwise they may differ: for forward edges $e_1$ from $n_1$ to
$n_2$ and $e_2$ from $n_2$ to $n_3$, $\co$ merges the paddings
$\pth{n_1, \fw{e_1}, n_2}$ and $\pth{n_2, \fw{e_2}, n_3}$ of
$\pth{n_1, \fw{e_1}}$ and $\pth{\fw{e_2}, n_3}$, whereas
$\pth{n_1, \fw{e_1}} \cz \pth{\fw{e_2}, n_3}$ is undefined. So the
translation keeps track of the types of the iterations, and lets two
iterations meet only if their types are compatible.

The padding $\hat p$ of a nonempty path $p$ is a path that starts and
ends with a node, since the added pairs are steps, and a path of type
$\NN$ is its own padding. On juxtapositions of paths of compatible types,
padding turns $\cz$ into $\co$.

\begin{lemma}
  \label{lem:padding}
  Let $p_1, \ldots, p_k$, $k \geq 1$, be nonempty paths such that
  $\ty(p_i)$ and $\ty(p_{i+1})$ are compatible for every $i < k$. Then
  $p = p_1 \cz \cdots \cz p_k$ is defined if and only if
  $\hat p_1 \co \cdots \co \hat p_k$ is defined, and then
  $\hat p_1 \co \cdots \co \hat p_k = \hat p$.
\end{lemma}

\begin{proof}
  For $k = 1$ there is nothing to prove. For $k = 2$, exactly one of
  $\last(p_1)$ and $\first(p_2)$ is a node, since the types are
  compatible and the paths nonempty. There are two cases.
  \begin{itemize}
    \item $p_1$ ends with a node $u$, and $p_2$ starts with a traversed
          edge $o$. Then $\hat p_1$ ends with $u$, and $\hat p_2$ is
          $\src(o)$ followed by $p_2$ and, if $p_2$ ends with a traversed
          edge, its padding at the end. So $\hat p_1 \co \hat p_2$ is
          defined if and only if $u = \src(o)$, that is, if and only if
          $(u, o)$ is a step, that is, by~\eqref{eq:step}, if and only if
          $p_1 \cz p_2$ is defined.
    \item $p_1$ ends with a traversed edge $o$, and $p_2$ starts with a
          node $u$. Then $\hat p_1$ ends with $\tgt(o)$, and $\hat p_2$
          starts with $u$. So $\hat p_1 \co \hat p_2$ is defined if and
          only if $\tgt(o) = u$, that is, if and only if $(o, u)$ is a
          step, that is, if and only if $p_1 \cz p_2$ is defined.
  \end{itemize}
  In both cases, $\hat p_1 \co \hat p_2$ is then the padding of $p_1$ at
  its start, followed by $p_1$, $p_2$, and the padding of $p_2$ at its
  end. Since $p_1 \cz p_2$ starts with $\first(p_1)$ and ends with
  $\last(p_2)$, this is the padding of $p_1 \cz p_2$.

  For $k > 2$, let $p' = p_1 \cz \cdots \cz p_{k-1}$. By induction on
  $k$, $p'$ is defined if and only if
  $\hat p_1 \co \cdots \co \hat p_{k-1}$ is, and the latter is then
  $\hat p'$. If $p'$ is undefined, then neither side is defined.
  Otherwise, $\ty(p')$ ends with the second symbol of $\ty(p_{k-1})$, so
  it is compatible with $\ty(p_k)$, and, by Lemma~\ref{lem:assoc} and the
  case $k = 2$, $p' \cz p_k$ is defined if and only if
  $\hat p' \co \hat p_k$ is, and the latter is then the padding of
  $p' \cz p_k$.
\end{proof}

The translation builds, for every type, a \gqlpat pattern for the matches
of this type.

\begin{lemma}
  \label{lem:typed}
  For every \gqld pattern $\pi$ and every type $t$ there is
  a \gqlpat pattern $\pi^t$ with $\fv(\pi^t) = \fv(\pi)$ such that, for
  every edge/node-data graph $G$,
  $\sem{\pi^t} = \{(\hat p, \mu) \mid (p, \mu) \in \sem{\pi},\
  \ty(p) = t\}$, where the left side is the semantics of \gqlpat and the
  right side that of \gqld.
\end{lemma}

\begin{proof}
  By induction on $\pi$, defining $\pi^t$ for all types $t$ at
  once. \gqld and \gqlpat differ only in the edge-atoms, in the
  concatenation, and in the zero iterations of a repetition.

  \emph{Atoms.} Let $(x)^{\NN} = (x)$, $(\efw{y})^{\EE} = \xrightarrow{y}$
  and $(\ebw{y})^{\EE} = \xleftarrow{y}$. Define the atoms without a
  variable likewise, and let $\alpha^t = \bot_{\fv(\alpha)}$ for every
  other type $t$ and atom $\alpha$. Every match of $(x)$ or $()$ has type
  $\NN$, and its path is a single node, which is its own padding; every
  match of an edge-atom has type $\EE$. The clause of $(x)$ is the same in
  both languages. The paddings of $\pth{\fw{e}}$ and $\pth{\bw{e}}$
  are $\pth{\src(e), \fw{e}, \tgt(e)}$ and
  $\pth{\tgt(e), \bw{e}, \src(e)}$, so the pairs $(\hat p, \mu)$ for the
  matches $(p, \mu)$ of $\efw{y}$ and $\ebw{y}$ are the matches of
  $\xrightarrow{y}$ and $\xleftarrow{y}$.

  \emph{Concatenation.} Let $\pi = \pi_1 \cz \pi_2$, and let
  $t = ab$ with $a, b \in \{\shp{N}, \shp{E}\}$. A match of $\pi$ of
  type $t$ whose two parts are nonempty has a first part of type
  $a\shp{N}$ and a second part of type $\shp{E}b$, or a first part of type
  $a\shp{E}$ and a second part of type $\shp{N}b$, since the two types
  are compatible. Let $\pi^{ab}$ be the union of
  \[
    \pi_1^{a\shp{N}} \co \pi_2^{\shp{E}b} \quad\text{and}\quad
    \pi_1^{a\shp{E}} \co \pi_2^{\shp{N}b},
  \]
  together with $\pi_2^{ab}$ if $\pi_1$ matches the empty path, and with
  $\pi_1^{ab}$ if $\pi_2$ does. Every operand has the free variables
  $\fv(\pi)$: the merges by the induction hypothesis, and $\pi_2^{ab}$
  since, if $\pi_1$ matches the empty path, then
  $\fv(\pi_1) = \emptyset$ (Lemma~\ref{lem:bound}), so
  $\fv(\pi) = \fv(\pi_2)$; likewise for $\pi_1^{ab}$.

  Let $(t_1, t_2)$ be one of the pairs $(a\shp{N}, \shp{E}b)$ and
  $(a\shp{E}, \shp{N}b)$. By the induction hypothesis, the matches of
  $\pi_1^{t_1} \co \pi_2^{t_2}$ are the pairs
  $(\hat p_1 \co \hat p_2, \mu_1 \bowtie \mu_2)$ for matches
  $(p_i, \mu_i)$ of $\pi_i$ with $\ty(p_i) = t_i$ and $\mu_1 \sim \mu_2$
  such that the merge is defined. Since $t_1$ and $t_2$ are compatible,
  by Lemma~\ref{lem:padding}, $\hat p_1 \co \hat p_2$ is defined if and
  only if $p = p_1 \cz p_2$ is, and it is then $\hat p$, where $p$ has
  the type $ab$. So these are the pairs $(\hat p, \mu)$ for the matches
  $(p, \mu)$ of $\pi$ of type $ab$ whose parts are nonempty, of the types
  $t_1$ and $t_2$. By the observation above, the two pairs $(t_1, t_2)$
  cover all such matches. The remaining matches $(p, \mu)$ of $\pi$ of
  type $ab$ have an empty part. If $p = \pth{} \cz p_2$, then the
  assignment of the empty part is $\mue$ (Lemma~\ref{lem:bound}), so
  $\pi_1$ matches the empty path and $(p, \mu)$ is a match of $\pi_2$;
  conversely, if $\pi_1$ matches the empty path, then every match of
  $\pi_2$ is one of $\pi$. By the induction hypothesis, the pairs
  $(\hat p, \mu)$ for these matches are the matches of $\pi_2^{ab}$; and
  likewise for an empty second part and $\pi_1^{ab}$.

  \emph{Union and filtering.} Let $(\pi_1 + \pi_2)^t = \pi_1^t + \pi_2^t$,
  which is well-formed since $\fv(\pi_1^t) = \fv(\pi_1) = \fv(\pi_2) =
  \fv(\pi_2^t)$, and $(\sigma\langle\theta\rangle)^t =
  \sigma^t\langle\theta\rangle$. The claim follows from the induction
  hypothesis, since $\hat p$ depends only on $p$, and whether
  $G, \mu \models \theta$ depends only on $G$ and $\mu$.

  \emph{Repetition.} Let $\pi = \sigma^{n..m}$. By
  Lemma~\ref{lem:iterations}\ref{it:iter-bounds},
  $\sem{\pi} = \sem{\rho_{n,m}}$ and
  $\fv(\pi) = \fv(\rho_{n,m}) = \emptyset$. The operands of $\rho_{n,m}$
  are $\sigma^{1..1}$, $\sigma^{0..0}$, $\sigma^{0..\infty}$, and unions
  of the first two. The cases of concatenation and union build the
  pattern for each type from the patterns of the operands, and their
  proofs use only the claim for the operands and which operands match
  the empty path: $\sigma^{0..0}$ and $\sigma^{0..\infty}$ do,
  $\sigma^{1..1}$ does if and only if $\sigma$ does, and a union does if
  and only if one of its operands does. So it suffices to define the
  patterns $(\sigma^{1..1})^t$, $(\sigma^{0..0})^t$ and
  $(\sigma^{0..\infty})^t$ from the patterns $\sigma^{t'}$ of the
  induction hypothesis, without free variables, and to prove the claim
  for them; then $\pi^t = \rho_{n,m}^t$, built by these cases, satisfies
  the claim.

  In \gqlpat, the zero iterations of a repetition disappear when they are
  concatenated with the path $p'$ of a match: they match
  $(\pth{u}, \mue)$ for the nodes $u$, and, since $p'$ starts and ends
  with a node (Lemma~\ref{lem:bound}), $p' \co \pth{u}$ and
  $\pth{u} \co p'$ are defined if and only if $u$ is the last and the
  first element of $p'$, respectively, and are then $p'$, by the units of
  Appendix~\ref{app:assoc}.
  \begin{itemize}
    \item \emph{The bound $1..1$.} Let $(\sigma^{1..1})^t =
          (\sigma^t)^{1..1}$. Since a zero iteration disappears, its
          matches are, by the induction hypothesis, the pairs
          $(\hat p, \mue)$ for the matches $(p, \mu)$ of $\sigma$ of type
          $t$, that is, by Lemma~\ref{lem:iterations}\ref{it:iter-k}, for
          the matches $(p, \mue)$ of $\sigma^{1..1}$ of type $t$.
    \item \emph{The bound $0..0$.} The only match of $\sigma^{0..0}$ has
          the empty path, which has no type; let
          $(\sigma^{0..0})^t = \bot_\emptyset$.
    \item \emph{The bound $0..\infty$.} Let
          \begin{gather*}
            \sigma_{\shp{N}} = (\sigma^{\NE})^{1..1} +
              \bigl((\sigma^{\NN})^{1..1} \co (\sigma^{\EN})^{0..\infty}
              \co (\sigma^{\EE})^{1..1}\bigr), \\
            \sigma_{\shp{E}} = (\sigma^{\EN})^{1..1} +
              \bigl((\sigma^{\EE})^{1..1} \co (\sigma^{\NE})^{0..\infty}
              \co (\sigma^{\NN})^{1..1}\bigr), \\
            (\sigma^{0..\infty})^{\NE} = \sigma_{\shp{N}}^{1..\infty},
            \qquad
            (\sigma^{0..\infty})^{\NN} = \sigma_{\shp{N}}^{0..\infty}
              \co (\sigma^{\NN})^{1..1} \co
              (\sigma^{\EN})^{0..\infty}, \\
            (\sigma^{0..\infty})^{\EN} = \sigma_{\shp{E}}^{1..\infty},
            \qquad
            (\sigma^{0..\infty})^{\EE} = \sigma_{\shp{E}}^{0..\infty}
              \co (\sigma^{\EE})^{1..1} \co
              (\sigma^{\NE})^{0..\infty}.
          \end{gather*}
          Every operand is a repetition, so these patterns have no free
          variables, and their unions are well-formed. We prove the claim
          for $t \in \{\NE, \NN\}$; for $\EN$ and $\EE$, exchange
          $\shp{N}$ and $\shp{E}$ throughout.

          By Lemma~\ref{lem:iterations}\ref{it:iter-k}, and since
          $\pth{}$ is a unit for $\cz$, the matches of
          $\sigma^{0..\infty}$ of type $t$ are the pairs
          $(p_1 \cz \cdots \cz p_k, \mue)$, $k \geq 1$, for matches
          $(p_i, \mu_i)$ of $\sigma$ with nonempty paths such that the
          juxtaposition is defined and has type $t$. Let $t_i = \ty(p_i)$.
          Consecutive types $t_i$ and $t_{i+1}$ are compatible
          (Appendix~\ref{app:comparison-basics}), $t_1$ starts with
          $\shp{N}$, and $t_k$ ends with the second symbol of $t$. Cut
          the sequence $t_1 \cdots t_k$ after every type that ends with
          $\shp{E}$. Every part starts with a type that starts with
          $\shp{N}$: the first part since $t_1$ does, and the others by
          compatibility with the type before them. In a part
          $t_a \cdots t_b$ such that $t_b$ ends with $\shp{E}$, the types
          $t_a, \ldots, t_{b-1}$ end with $\shp{N}$, so
          $t_{a+1}, \ldots, t_b$ start with $\shp{E}$; hence the part is
          $\NE$, or $\NN$ followed by $\EN$s and by $\EE$. These are the
          types of the iterations of $\sigma_{\shp{N}}$. If $t = \NE$,
          every part is of this form. If $t = \NN$, the last part is
          $\NN$ followed by $\EN$s, as in the last two operands of
          $(\sigma^{0..\infty})^{\NN}$. Conversely, in every sequence of
          such parts, consecutive types are compatible, the first type
          starts with $\shp{N}$, and the last ends with $\shp{E}$ for the
          parts of $(\sigma^{0..\infty})^{\NE}$, and with $\shp{N}$ for
          those of $(\sigma^{0..\infty})^{\NN}$.

          Every repetition with zero iterations in a match of
          $(\sigma^{0..\infty})^t$ is merged with the path of a match of
          some $(\sigma^{t'})^{1..1}$, and disappears. So, by the clauses
          of the semantics, Lemmas~\ref{lem:assoc}
          and~\ref{lem:assoc-patterns}, the induction hypothesis and the
          previous paragraph, the matches of $(\sigma^{0..\infty})^t$ are
          the pairs $(\hat p_1 \co \cdots \co \hat p_k, \mue)$ for the
          matches $(p_i, \mu_i)$ of $\sigma$ whose types $t_1 \cdots t_k$
          are as above, such that the merge is defined. Consecutive types
          are compatible, so, by Lemma~\ref{lem:padding},
          $\hat p_1 \co \cdots \co \hat p_k$ is defined if and only if
          $p = p_1 \cz \cdots \cz p_k$ is, and it is then $\hat p$. These
          are the pairs $(\hat p, \mue)$ for the matches $(p, \mue)$ of
          $\sigma^{0..\infty}$ of type $t$.
          \qedhere
  \end{itemize}
\end{proof}

\subsection{Proof of Theorem~\ref{thm:comparison} and Corollary~\ref{cor:comparison}}
\label{app:comparison-proof}

\begin{proof}[Proof of Theorem~\ref{thm:comparison}]
  In each item, the pattern is built from $\pi$ alone, by a lemma that
  holds for every edge/node-data graph $G$. Fix such a $G$.

  \emph{Item~(1).} Let $\pi$ be a \gqlpat pattern. The \gqlsym pattern
  $\pi'$ of Lemma~\ref{lem:gql-sym} satisfies $\sem{\pi'} = \sem{\pi}$.

  \emph{Item~(2).} Let $\pi$ be a \gqld pattern, and let
  \[
    \hat\pi = \pi^{\NN} + \pi^{\NE} + \pi^{\EN} + \pi^{\EE},
  \]
  with the \gqlpat patterns of Lemma~\ref{lem:typed}. The union is
  well-formed, since every operand has the free variables $\fv(\pi)$.
  Every nonempty path has exactly one type, so, by
  Lemma~\ref{lem:typed}, $\sem{\hat\pi}$ is the set of pairs
  $(\hat p, \mu)$ for the matches $(p, \mu)$ of $\pi$ with $p$
  nonempty.
\end{proof}

\begin{proof}[Proof of Corollary~\ref{cor:comparison}]
  Let $P$ be a property of paths that start and end with a node, that
  is, every word of $P$ is the data-word of such a path, and let a \gqld
  pattern $\pi$ express $P$, that is, $P_\pi = P$. Let $\hat\pi$ be the
  \gqlpat pattern of Theorem~\ref{thm:comparison}(2). Every path $p$ that
  matches $\pi$ satisfies $w_p \in P$, so it starts and ends with a node,
  since a data-word records the types of its positions; hence $p$ is
  nonempty and $\hat p = p$. By the theorem, in every graph, the paths
  that match $\hat\pi$ are therefore those that match $\pi$, and
  $P_{\hat\pi} = P_\pi = P$. So $\hat\pi$ expresses $P$.

  Let a \gqlpat pattern $\pi$ express a property $P$, and let $\pi'$ be the
  \gqlsym pattern of Theorem~\ref{thm:comparison}(1). Then
  $\sem{\pi'} = \sem{\pi}$ in every graph, so the same paths match $\pi'$
  and $\pi$, and $P_{\pi'} = P_\pi = P$.
\end{proof}

\section{Proofs for Section~\ref{sec:sra}}
\label{app:translation}

This appendix proves Theorem~\ref{thm:translation}. After the conventions
below, Appendix~\ref{app:translation-prelims} relates the data-words of
paths to the concatenations, defines the size of a pattern and the trace
of an automaton, and brings every pattern into the normal form of
Section~\ref{sec:capture} without changing its matches or its size.
Appendix~\ref{app:helpers} introduces the operations on transitions that
the constructions use, and describes the runs along them.
Appendix~\ref{app:constructions} gives the automata, built by induction
on the pattern, Appendix~\ref{app:shape} describes their states,
registers and traces, Appendix~\ref{app:closure} their accepting runs,
and Appendix~\ref{app:proof-translation} proves the theorem.

We use the following conventions throughout this appendix. Whenever we
combine two automata $A_i = (Q_i, q_0^i, X_i, \Delta_i, F_i)$,
$i = 1, 2$, we assume that $Q_1 \cap Q_2 = \emptyset$; the register sets may
overlap. Only the loops of a repetition (Definition~\ref{def:repetition-aut})
take $A_1 = A_2$; Definitions~\ref{def:restart} and~\ref{def:fusion} and
Lemmas~\ref{lem:sync-step} and~\ref{lem:crossing} do not use this
assumption. We write $X$ for the register set of the combined automaton; a
transition of $A_i$ keeps every register of $X \setminus X_i$. For
$Y \subseteq X$, we write $\nu|_Y$ for the restriction of a valuation $\nu$
to $Y$, and say that $\nu$ is a valuation \emph{over} $Y$ if
$\dom(\nu) \subseteq Y$. A transition $q \tr{\varphi}{W, C} q'$ is
\emph{enabled} at $(a, \nu)$ if $(a, \nu) \models \varphi$, and it then
\emph{leads} from $(q, \nu)$ to $(q', \nu[W, C, a])$. For a run
$r = (q_0, \nu_0), \ldots, (q_n, \nu_n)$ on a data-word
$w = a_1 \cdots a_n$ and $0 \leq i \leq j \leq n$, we write $r[i..j]$ for
the \emph{subrun} $(q_i, \nu_i), \ldots, (q_j, \nu_j)$, which starts at
$(q_i, \nu_i)$, ends at $(q_j, \nu_j)$, and reads the factor
$w[i+1..j] = a_{i+1} \cdots a_j$ of $w$. In each proof, we fix for every
step of a run a transition that it uses. When the transition set of an
automaton is defined as a union of named sets, a \emph{reading} of a
transition is one of these sets that contains it, and we also fix a
reading for every step. Every factor of a data-word is a
data-word.

A guard $\theta$ that does not mention $\cur$, such as a condition, or
$x.\mathsf{id} = y.\mathsf{id}$ for registers $x, y$, is evaluated without
a current letter: whether $(a, \nu) \models \theta$ does not depend on the
letter $a$. For a valuation $\nu$ and such a guard $\theta$, we write
$\nu \models \theta$ if $(a, \nu) \models \theta$ for some, equivalently
every, letter $a$.

For a transition $q \tr{\varphi}{W, C} q'$ of $A_i$, the guard $\varphi$
only refers to $\cur$ and to registers of $X_i$, and $W, C \subseteq X_i$;
hence, for every letter $a$ and valuation $\nu$ over $X$,
\begin{equation}
  \label{eq:local}\tag{Locality}
  (a, \nu) \models \varphi \iff (a, \nu|_{X_i}) \models \varphi
  \quad\text{and}\quad
  \nu[W, C, a] = \nu|_{X \setminus X_i} \cup \nu|_{X_i}[W, C, a].
\end{equation}

As for assignments, two valuations are \emph{compatible},
$\nu_1 \sim \nu_2$, if $\nu_1(x) = \nu_2(x)$ for every
$x \in \dom(\nu_1) \cap \dom(\nu_2)$, and then their \emph{join}
$\nu_1 \bowtie \nu_2$ is $\nu_1 \cup \nu_2$. Two valuations \emph{agree} on
a set of registers if they are both defined on it and coincide on it.

An \sra is \emph{entry-free} if no transition enters its initial state.
A run of an entry-free automaton visits its initial state only in its
first configuration. All the automata that we build are entry-free, and
the constructions use this to omit the initial states of their operands:
once the transitions that leave such a state are copied to the state
from which the run of the operand starts, no run can reach it.

For an entry-free \sra $A_i = (Q_i, q_0^i, X_i, \Delta_i, F_i)$, we
let $Q'_i = Q_i \setminus \{q_0^i\}$, and let $\Delta'_i$ be the set of
transitions of $A_i$ that do not leave $q_0^i$. A transition of $A_i$ is
\emph{starting} if it leaves $q_0^i$, and \emph{ending} if it enters a
state of $F_i$; we write $\tst$ for starting transitions and $\tnd$ for
ending ones. Since $A_i$ is entry-free, a run of $A_i$ on a nonempty word
begins with a starting transition and then uses transitions of
$\Delta'_i$, and an accepting one ends with an ending transition. We use
the same notation without the index $i$ for an automaton $A = (Q, q_0, X,
\Delta, F)$.

\subsection{Data-Words, Size, Traces and Normal Form}
\label{app:translation-prelims}

\subsubsection{Data-Words of Paths}
\label{app:words}

For a nonempty data-word $w$, let $\first(w)$ and $\last(w)$ be its first
and last letters, and let $\mathsf{tail}(w)$ be $w$ without its first
letter. Besides the concatenation $ww'$ of sequences, which places two
words side by side, we use a concatenation that shares a letter.

\begin{definition}
  \label{def:word-merge}
  The \emph{merge concatenation} of data-words $w$ and $w'$ is
  $w \co w' = w\, \mathsf{tail}(w')$ if $w$ and $w'$ are nonempty,
  $\last(w) = \first(w')$, and $w\, \mathsf{tail}(w')$ is a data-word; it
  is undefined otherwise.
\end{definition}

\begin{lemma}
  \label{lem:path-words}
  Let $p = \pth{o_1, \ldots, o_n}$ and $p'$ be paths in an edge/node-data
  graph.
  \begin{enumerate}
    \item If $p \cz p'$ is defined, then $w_{p \cz p'} = w_p w_{p'}$; if
          $p \co p'$ is defined, then $w_{p \co p'} = w_p \co w_{p'}$.
    \item If $w_p = w_1 w_2$ and $i = |w_1|$, then
          $p_1 = \pth{o_1, \ldots, o_i}$ and
          $p_2 = \pth{o_{i+1}, \ldots, o_n}$ satisfy
          $p = p_1 \cz p_2 = p_1 \csm p_2$ and $w_{p_j} = w_j$.
    \item If $w_p = w_1 \co w_2$ and $i = |w_1|$, then
          $p_1 = \pth{o_1, \ldots, o_i}$ and
          $p_2 = \pth{o_i, \ldots, o_n}$ satisfy
          $p = p_1 \co p_2 = p_1 \csm p_2$ and $w_{p_j} = w_j$.
  \end{enumerate}
\end{lemma}

\begin{proof}
  The data-word of a segment of $p$ consists of the letters of $w_p$ at
  its positions. In~(2), $\csm$ is $\cz$, since two consecutive elements
  are never equal (if $w_1$ or $w_2$ is empty, by the units of
  Appendix~\ref{app:assoc}); in~(3), $\csm$ is $\co$, since an element is never
  consecutive to itself.
\end{proof}

\subsubsection{Size}
\label{app:size}

The construction bounds the number of states of $A_\pi$ by the size of
$\pi$.

\begin{definition}
  \label{def:size}
  The \emph{size} $|\pi|$ of a pattern $\pi$ of a language
  $\mathcal{L} \in \{\gqld, \gqlpat, \gqlsym\}$ is defined by $|{\xrightarrow{}}| = |{\xleftarrow{}}| =
  |{\xrightarrow{y}}| = |{\xleftarrow{y}}| = 3$, and $|\alpha| = 1$ for
  every other atom $\alpha$, and
  \begin{gather*}
    |\pi_1 \otimes \pi_2| = |\pi_1 + \pi_2| = |\pi_1| + |\pi_2| + 1
    \text{ for } {\otimes} \in \{\co, \cz, \csm\}, \qquad
    |\pi\langle\theta\rangle| = |\pi| + 1, \\
    |\pi^{n..m}| = m(|\pi| + 1) + 1 \text{ if } m < \infty, \qquad
    |\pi^{n..\infty}| = (n + 1)|\pi| + 1.
  \end{gather*}
\end{definition}

Up to a constant factor, the size of a repetition is that of its
unfolding; it ignores conditions and the names of variables.

\subsubsection{Traces}
\label{app:traces}

A concatenation joins on the common free variables: the second automaton
compares the current letter with their registers instead of writing
them. This requires each automaton to write such a register at most once
along a run, with the current letter, and to read it only afterwards;
the trace collects these registers.

\begin{definition}
  \label{def:trace}
  Let $A = (Q, q_0, X, \Delta, F)$ be an \sra and $T \subseteq X$. A
  \emph{tracing} of $T$ in $A$ is a map $D \colon Q \to 2^T$, giving the
  registers of $T$ \emph{defined at} each state, such that
  $D(q_0) = \emptyset$, $D(f) = T$ for every $f \in F$, and every
  transition $q \tr{\varphi}{W, C} q'$ satisfies, for every $y \in T$:
  \begin{itemize}
    \item if $y \in D(q)$, then $y \notin W \cup C$ and $y \in D(q')$;
    \item if $y \notin D(q)$, then $\varphi$ does not mention $y$, and
          either $y \in W$ and $y \in D(q')$, or $y \notin W$ and
          $y \notin D(q')$.
  \end{itemize}
  The \emph{trace} $\Trace(A)$ of $A$ is the largest set of registers that
  has a tracing in $A$.
\end{definition}

The trace of $A_\pi$ may contain more than $\fv(\pi)$, which is why we
only show $\Trace(A_\pi) \supseteq \fv(\pi)$. For instance, the automaton
of the \gqlsym pattern $((x))^{1..1}$, whose set of free variables is
empty, is $A_{(x)}$ itself, which never clears $x$: an automaton clears
registers only while reading a letter, and no letter is read after the
last iteration.

The trace is well defined: $\emptyset$ has a tracing, and the conditions
are separate for each register, so if $D_1$ and $D_2$ are tracings of
$T_1$ and $T_2$, then $q \mapsto D_1(q) \cup D_2(q)$ is a tracing of
$T_1 \cup T_2$. Every $T \subseteq \Trace(A)$ has a tracing,
$q \mapsto D(q) \cap T$. The conditions are on transitions, not on runs,
and by induction on the length of a run, if $D$ is a tracing of $T$ in
$A$, then
\begin{equation}
  \label{eq:defined}\tag{Defined}
  \text{every run of $A$ from $(q_0, \emptyset)$ that reaches $(q, \nu)$
  satisfies } \dom(\nu) \cap T = D(q).
\end{equation}
In particular, the result of every accepting run is defined on
$\Trace(A)$.

\subsubsection{Normal Form}
\label{app:normalization}

\begin{definition}
  \label{def:normal-form}
  A pattern is in \emph{normal form} if each of its subpatterns satisfies:
  \begin{enumerate}[label=(\roman*)]
    \item $\vars(\theta) \subseteq \fv(\sigma)$ for every subpattern
          $\sigma\langle\theta\rangle$;
    \item no variable that occurs in $\sigma$ occurs outside
          $\sigma^{n..m}$, for every subpattern $\sigma^{n..m}$.
  \end{enumerate}
\end{definition}

\begin{proposition}
  \label{prop:normalization}
  For every $\mathcal{L} \in \{\gqld, \gqlpat, \gqlsym\}$ and every pattern
  $\pi$ of $\mathcal{L}$, there is a pattern $\pi'$ of $\mathcal{L}$ in
  normal form with $\fv(\pi') = \fv(\pi)$,
  $|\pi'| = |\pi|$, and $\sem{\pi'} = \sem{\pi}$ for every
  edge/node-data graph $G$.
\end{proposition}

We prove Proposition~\ref{prop:normalization}. Two facts are used: every
match $(p, \mu)$ of a pattern $\pi$ satisfies $\dom(\mu) = \fv(\pi)$
(Section~\ref{sec:semantics}), and the semantics of a pattern is
determined by the semantics of its immediate subpatterns, so replacing a
subpattern by one with the same semantics and the same free variables
keeps the semantics and the free variables of the whole pattern.

For a pattern $\sigma$ and an injective map $\rho$ from variables to
variables, let $\sigma[\rho]$ be $\sigma$ with every variable $x$ replaced
by $\rho(x)$, and similarly $\theta[\rho]$ for a condition $\theta$. For an
assignment $\mu$, let $\mu^\rho = \mu \circ \rho^{-1}$, the assignment
with domain $\rho(\dom(\mu))$ that maps $\rho(x)$ to $\mu(x)$.

\begin{lemma}
  \label{lem:renaming}
  For every pattern $\sigma$, every injective map $\rho$ from variables to
  variables and every edge/node-data graph $G$, $\sigma[\rho]$ is a
  pattern with $\fv(\sigma[\rho]) = \rho(\fv(\sigma))$, and
  \[
    \sem{\sigma[\rho]} = \{(p, \mu^\rho) \mid (p, \mu) \in \sem{\sigma}\}.
  \]
\end{lemma}

\begin{proof}
  By induction on $\sigma$. Renaming changes only the names of variables,
  so the free variables of $\sigma[\rho]$ are the renamed free variables
  of $\sigma$, and the operands of a union, which have the same free
  variables, still do; so $\sigma[\rho]$ is well formed.
  \begin{itemize}
    \item \emph{Atoms.} An atom with the variable $x$ matches
          $(p, \{x \mapsto o\})$ if and only if the atom with $\rho(x)$
          matches $(p, \{\rho(x) \mapsto o\}) = (p, \{x \mapsto o\}^\rho)$.
          An atom without a variable is unchanged, and
          $\mue^\rho = \mue$.
    \item \emph{Concatenation.} $(p, \mu') \in
          \sem{\sigma_1[\rho] \otimes \sigma_2[\rho]}$ if and only if
          $p = p_1 \otimes p_2$ and $\mu' = \mu'_1 \bowtie \mu'_2$ for
          compatible $\mu'_1, \mu'_2$ with
          $(p_i, \mu'_i) \in \sem{\sigma_i[\rho]}$. By the induction
          hypothesis, $\mu'_i = \mu_i^\rho$ for some $\mu_i$ with
          $(p_i, \mu_i) \in \sem{\sigma_i}$. Since $\rho$ is injective,
          $\mu_1^\rho \sim \mu_2^\rho$ if and only if $\mu_1 \sim \mu_2$,
          and then $\mu_1^\rho \bowtie \mu_2^\rho =
          (\mu_1 \bowtie \mu_2)^\rho$.
    \item \emph{Union.} $\sem{\sigma_1[\rho] + \sigma_2[\rho]} =
          \sem{\sigma_1[\rho]} \cup \sem{\sigma_2[\rho]}$, and the
          induction hypothesis applies to both.
    \item \emph{Filtering.} $(p, \mu') \in
          \sem{\sigma[\rho]\langle\theta[\rho]\rangle}$ if and only if
          $(p, \mu') \in \sem{\sigma[\rho]}$ and
          $G, \mu' \models \theta[\rho]$. By the induction hypothesis,
          $\mu' = \mu^\rho$ for some $\mu$ with $(p, \mu) \in \sem{\sigma}$.
          An atom of $\theta[\rho]$ holds under $\mu^\rho$ if and only if
          the atom of $\theta$ that it renames holds under $\mu$:
          \[
            R(\rho(x_1).\mathsf{value}, \ldots, \rho(x_k).\mathsf{value})
            \text{ under } \mu^\rho \iff
            R(x_1.\mathsf{value}, \ldots, x_k.\mathsf{value})
            \text{ under } \mu,
          \]
          since $\rho(x_i) \in \dom(\mu^\rho)$ if and only if
          $x_i \in \dom(\mu)$, and then $\mu^\rho(\rho(x_i)) = \mu(x_i)$.
          By induction on $\theta$, $G, \mu^\rho \models \theta[\rho]$ if
          and only if $G, \mu \models \theta$.
    \item \emph{Repetition.} By the induction hypothesis, $\sigma[\rho]$
          and $\sigma$ have the same matching paths, so by induction on
          $k$, $\semo{\sigma[\rho]}{k} = \semo{\sigma}{k}$; both
          repetitions have the assignment $\mue = \mue^\rho$. \qedhere
  \end{itemize}
\end{proof}

\begin{proof}[Proof of Proposition~\ref{prop:normalization}]
  Let $\pi$ be a pattern of a language
  $\mathcal{L} \in \{\gqld, \gqlpat, \gqlsym\}$. We transform it in two
  steps, which use only the constructs of $\mathcal{L}$ and the
  condition $\bot$.

  \emph{Step~1: conditions.} In every subpattern $\sigma\langle\theta
  \rangle$, replace every atom $R(x_1.\mathsf{value}, \ldots,
  x_k.\mathsf{value})$ of $\theta$ with some $x_i \notin \fv(\sigma)$ by
  $\bot$, and call the result $\theta'$. Free variables do not depend on
  conditions, so the free variables of every subpattern are unchanged. An
  assignment $\mu$ with $\dom(\mu) = \fv(\sigma)$ satisfies no replaced
  atom, since that atom requires $x_i \in \dom(\mu)$; so $\mu$ satisfies
  $\theta$ if and only if it satisfies $\theta'$, by induction on
  $\theta$, since each replaced atom and $\bot$ are both false under
  $\mu$. Since every match of
  $\sigma$ has such an assignment, $\sem{\sigma\langle\theta'\rangle} =
  \sem{\sigma\langle\theta\rangle}$, and by induction on subpatterns, the
  result $\pi_1$ has the semantics of $\pi$. Now
  $\vars(\theta') \subseteq \fv(\sigma)$ for every subpattern
  $\sigma\langle\theta'\rangle$, which is condition~(i).

  \emph{Step~2: repetitions.} Process the occurrences of repetitions in
  $\pi_1$ in an order in which every repetition comes after the
  repetitions that it contains. To process $\sigma^{n..m}$, replace it by
  $\sigma[\rho]^{n..m}$, where $\rho$ maps the variables of $\sigma$
  injectively to variables that occur nowhere in the current pattern, and
  is the identity elsewhere. By Lemma~\ref{lem:renaming}, $\sigma[\rho]$ has the
  same matching paths as $\sigma$, and a repetition keeps only the paths
  of its iterations, with the assignment $\mue$; so
  $\sem{\sigma[\rho]^{n..m}} = \sem{\sigma^{n..m}}$, both have no free
  variables, and the semantics of the whole pattern is unchanged.
  Condition~(i) is kept, since $\rho$ renames a condition and the free
  variables of its subpattern alike, and so is well-formedness, since the
  operands of a union are renamed alike.

  Let $\pi'$ be the final pattern. It satisfies condition~(ii): when a
  repetition $\sigma^{n..m}$ is processed, the variables of $\sigma$
  become variables that occur only in $\sigma$. A later step processes a
  repetition that is disjoint from $\sigma^{n..m}$, and does not rename
  the variables of $\sigma$, or one that contains it, and renames
  injectively into fresh variables; in both cases the variables of
  $\sigma$ still occur only in $\sigma$. Finally, $\fv(\pi') = \fv(\pi)$,
  since neither step changes the free variables of the whole pattern, and
  $|\pi'| = |\pi|$, since the steps change only conditions and the names
  of variables.
\end{proof}

In a pattern in normal form, concatenated subpatterns share only their
common free variables.

\begin{lemma}
  \label{lem:shared}
  Let $\pi$ be a pattern in normal form of a language
  $\mathcal{L} \in \{\gqld, \gqlpat, \gqlsym\}$.
  \begin{enumerate}
    \setcounter{enumi}{-1}
    \item Every subpattern of $\pi$ is in normal form.
    \item Every variable that has an occurrence in $\pi$ outside all the
          repetitions of $\pi$ is in $\fv(\pi)$.
    \item For every subpattern $\pi_1 \otimes \pi_2$ of $\pi$, where
          $\otimes$ is the concatenation of $\mathcal{L}$,
          $\vars(\pi_1) \cap \vars(\pi_2) \subseteq \fv(\pi_1) \cap
          \fv(\pi_2)$.
  \end{enumerate}
\end{lemma}

\begin{proof}
  (0) Well-formedness and the conditions of the normal form are required
  of every subpattern, and condition~(ii) only forbids occurrences, so
  they hold in every subpattern of $\pi$.

  (1) By induction on $\pi$. For an atom, the occurrence is that of its
  variable, which is free. For $\pi_1 \otimes \pi_2$, the occurrence is in
  some $\pi_i$, outside the repetitions of $\pi_i$, so the variable is in
  $\fv(\pi_i) \subseteq \fv(\pi)$. For $\pi_1 + \pi_2$, it is likewise in
  $\fv(\pi_i)$, which is $\fv(\pi)$ by well-formedness. For
  $\sigma\langle\theta\rangle$, it is in $\sigma$, and then in
  $\fv(\sigma) = \fv(\pi)$ by the induction hypothesis, or in $\theta$,
  and then in $\vars(\theta) \subseteq \fv(\sigma)$ by condition~(i).
  A repetition has no occurrence outside its repetitions.

  (2) Let $x \in \vars(\pi_1) \cap \vars(\pi_2)$. No occurrence of $x$ in
  $\pi_1$ is inside a repetition of $\pi_1$: if one were inside a
  repetition $\sigma^{n..m}$ of $\pi_1$, then $x$ would occur in $\sigma$
  and, in $\pi_2$, outside $\sigma^{n..m}$, contradicting condition~(ii).
  Since $x$ occurs in $\pi_1$, it has an occurrence in $\pi_1$ outside all
  the repetitions of $\pi_1$, and $x \in \fv(\pi_1)$ by~(1), applied to
  the subpattern $\pi_1$, which is in normal form by~(0). Symmetrically, $x \in \fv(\pi_2)$.
\end{proof}

\subsection{Operations on Transitions}
\label{app:helpers}

This subsection defines the operations on transitions by which the
constructions pass from a run of one automaton to a run of another, and
describes the runs along them.

\subsubsection{Remembering and Forgetting}
\label{app:restart}

The constructions of this appendix continue a run of an automaton $A_1$ as
a run of an automaton $A_2$, or as a new iteration of the same automaton.
At that point, the registers of $X_1 \cup X_2$ fall into three groups,
given by a set $T \subseteq X_1 \cap X_2$:
\begin{itemize}
  \item the registers of $X_1 \setminus X_2$, which $A_2$ does not use, are
        \emph{remembered}: $A_2$ never touches them;
  \item the registers of $T$ are \emph{remembered and checked}: they hold
        letters stored by the run of $A_1$, and where $A_2$ would write
        such a register, it instead checks that the current letter has the
        id of the letter stored there;
  \item the registers of $X_2 \setminus T$ are \emph{forgotten}: they are
        cleared when the run of $A_2$ starts, so that it starts as at the
        beginning of a run of $A_2$.
\end{itemize}
We write
\[
  R = (X_1 \setminus X_2) \cup T
\]
for the set of all remembered registers. The sets $R$ and $X_2 \setminus T$
partition $X_1 \cup X_2$. The set $T$ is a parameter of each construction.
The concatenation of patterns uses the registers in the traces of both
automata, which hold the joined variables, and the repetitions use
$T = \emptyset$, so that every iteration forgets the bindings of the
previous ones. Two operations on the transitions of $A_2$ implement this:
the \emph{restart} of a transition leaving the initial state copies it to
the state where the run of $A_2$ starts, and the \emph{check} of a
transition replaces it in the later steps of $A_2$.

\begin{definition}
  \label{def:restart}
  Let $A_i = (Q_i, q_0^i, X_i, \Delta_i, F_i)$ be an \sra and
  $T \subseteq X_i$. For a guard $\varphi$, let $\varphi^\bot$ be obtained
  from $\varphi$ by replacing every atom that mentions a register by
  $\bot$, and for $W \subseteq X_i$ let
  \[
    \chi_W = \textstyle\bigwedge_{y \in T \cap W}
    \cur.\mathsf{id} = y.\mathsf{id} .
  \]
  For a transition $t = q \tr{\varphi}{W, C} q'$ of $A_i$, the
  \emph{check} of $t$ relative to $T$ is the transition
  \[
    \mathsf{check}_T(t) =
    q \tr{\varphi \land \chi_W}{W \setminus T,\ C \setminus T} q'.
  \]
  For a transition $t = q_0^i \tr{\varphi}{W, C} q'$ of $A_i$ and a state
  $q$, the \emph{restart} of $t$ from $q$, relative to $T$, is the
  transition
  \[
    \mathsf{restart}_T(t, q) =
    q \tr{\varphi^\bot \land \chi_W}{W \setminus T,\ X_i \setminus (W \cup T)}
    q'.
  \]
\end{definition}

Both operations keep the registers of $T$: instead of writing a register
$y \in T \cap W$, they test with $\chi_W$ that the current letter has the
id of the letter stored in $y$. On the registers of $X_i \setminus T$, the
check acts as $t$, while the restart forgets: it writes the registers that
$t$ writes and clears all other registers of $A_i$, and its guard
$\varphi^\bot$ treats every register as undefined, as at the beginning of
a run of $A_i$. Registers outside $X_i$ are kept by both. If
$T = \emptyset$, then $\chi_W = \top$, $\mathsf{check}_\emptyset(t) = t$,
and $\mathsf{restart}_\emptyset(t, q) =
q \tr{\varphi^\bot}{W,\ X_i \setminus W} q'$.

After a restart relative to $T$, a run of a concatenation carries out a run
of $A_2$, while it remembers the result $\nu_1$ of the run of $A_1$ on the
registers of $R$. A valuation $\nu$ \emph{stores letters of} a data-word
$w$ if every pair $\nu(y)$ is $(a.\mathsf{id}, a.\mathsf{value})$ for a
letter $a$ of $w$. Since equal ids have equal values in $w$, if $\nu$
stores letters of $w$ and $b$ is a letter of $w$, then a pair $\nu(y)$ has
the id of $b$ if and only if $\nu(y) = (b.\mathsf{id}, b.\mathsf{value})$.
Hence, if $\nu_1$ stores letters of $w$ and is defined on $T$, then a
letter $b$ of $w$ and a valuation $\nu$ that agrees with $\nu_1$ on $T$
satisfy $(b, \nu) \models \chi_W$ if and only if
\begin{equation}
  \label{eq:match-T}\tag{Check}
  (b.\mathsf{id}, b.\mathsf{value}) = \nu_1(y) \text{ for every }
  y \in T \cap W.
\end{equation}

\begin{definition}
  \label{def:represent}
  Let $T \subseteq X_1 \cap X_2$ and let $w$ be a data-word. Let $\nu_1$
  be a valuation over $X_1$ that is defined on $T$ and stores letters of
  $w$, and let $\eta$ be a valuation over $X_2$. Then $\eta$ is
  \emph{consistent with $\nu_1$ on $T$} if $\eta(y) = \nu_1(y)$ for every
  $y \in T \cap \dom(\eta)$, and a valuation $\nu'$ \emph{represents}
  $(\nu_1, \eta)$ if $\eta$ is consistent with $\nu_1$ on $T$ and
  \[
    \nu' = \nu_1|_R \cup \eta|_{X_2 \setminus T}.
  \]
\end{definition}

That is, $\nu'$ follows $\nu_1$ on the remembered registers, and $\eta$ on
the forgotten ones, including the registers of $(X_1 \cap X_2) \setminus T$,
which the restart clears; and the registers of $T$ that $\eta$ defines
hold the same pairs in $\eta$ and in $\nu_1$. The pair $(\nu_1, \eta)$
determines the valuation that represents it, if any. The restart of a
transition of $A_2$ and the checks of the later transitions maintain the
representation, as long as $A_2$ only writes into $T$ the letters that
$\nu_1$ stores there (Lemma~\ref{lem:sync-step} below).

\subsubsection{Pre-evaluation}
\label{app:pre-eval}

The guard of a transition is evaluated before the transition writes and
clears registers, on the current letter $\cur$ and on the registers as
they were before the letter was read. Two constructions below need a guard
that says what another guard says \emph{after} a transition: the
synchronized transitions of Appendix~\ref{app:sync}, which take two
transitions on the same letter, and the filtering construction
(Definition~\ref{def:filter-aut}), which evaluates a condition on the result of a
run while reading its last letter. The pre-evaluation provides such a
guard.

\begin{definition}
  \label{def:pre-eval}
  For a guard $\theta$ and disjoint sets of registers $W$ and $C$, the
  \emph{pre-evaluation} $\theta_{W, C}$ of $\theta$ under $(W, C)$ is the
  guard obtained from $\theta$ by replacing every atom that mentions a
  register of $C$, and every atom $x.\mathsf{type} = \fw{\edget}$ or
  $x.\mathsf{type} = \bw{\edget}$ with a register $x$, which is never
  true, by $\bot$, and then replacing every remaining occurrence of a
  register of $W$ by $\cur$; the other registers, and the occurrences of
  $\cur$, are left unchanged.
\end{definition}

That is, a register that the transition writes is read from the current
letter, a register that it clears makes its atoms false, and a register
that it keeps is read from itself. For example, if
$\theta = (x.\mathsf{value} = y.\mathsf{value})$ and a transition writes
$y$ and keeps $x$, then $\theta_{\{y\}, \emptyset} =
(x.\mathsf{value} = \cur.\mathsf{value})$: the guard compares the value
stored in $x$ with the value of the letter being read, which is the value
that $y$ holds after the transition.

\begin{lemma}
  \label{lem:pre-update}
  For every guard $\theta$, disjoint sets of registers $W$ and $C$, letter
  $a$ and valuation $\nu$: $(a, \nu) \models \theta_{W, C}$ if and only if
  $(a, \nu[W, C, a]) \models \theta$; if $\theta$ does not mention $\cur$,
  for instance if it is a condition, this says that
  $\nu[W, C, a] \models \theta$. Moreover, if $\theta$ is a condition,
  $\nu$ stores $\mu$ and $\vars(\theta) \subseteq \dom(\mu)$, then
  $\nu \models \theta$ if and only if $G, \mu \models \theta$.
\end{lemma}

\begin{proof}
  Both claims are proved by induction on $\theta$; the Boolean cases
  follow directly from the induction hypothesis, and $\top$ is evaluated
  in the same way on both sides, so we only consider an atom
  $\theta = R(x_1.\mathsf{value}, \ldots, x_k.\mathsf{value})$ with $R$ a
  comparison predicate, where each $x_i$ is a register or $\cur$, and the
  atoms on types and ids.

  For the first claim, note that $\cur$ refers to $a$ under both
  $(a, \nu)$ and $(a, \nu[W, C, a])$; that a register $z \in W$ refers to
  $(a.\mathsf{id}, a.\mathsf{value})$ under $(a, \nu[W, C, a])$, as $\cur$
  refers to $a$ under $(a, \nu)$; and that a register $z \notin W \cup C$
  refers to the same pair $\nu(z)$, or to nothing, under both. If some
  $x_i$ is in $C$, then $\theta_{W, C} = \bot$ is false, and
  $\nu[W, C, a](x_i)$ is undefined, so $\theta$ is false under
  $(a, \nu[W, C, a])$. Otherwise, $\theta_{W, C}$ is the atom
  $R(x'_1.\mathsf{value}, \ldots, x'_k.\mathsf{value})$, where
  $x'_i = \cur$ if $x_i \in W \cup \{\cur\}$ and $x'_i = x_i$ otherwise,
  and by the above, it tests $R$ on the same $k$ values under $(a, \nu)$
  as $\theta$ does under $(a, \nu[W, C, a])$, or is false on both sides.
  The atoms $x.\mathsf{type} = \nodet$ and $x.\mathsf{id} = y.\mathsf{id}$
  are handled in the same way: they test the ids of the same letters or
  pairs on both sides, since a register $x \in W$ refers to
  $(a.\mathsf{id}, a.\mathsf{value})$ after the transition, and $\cur$
  refers to $a$ before it, which have the same id. An atom
  $x.\mathsf{type} = \fw{\edget}$ or $x.\mathsf{type} = \bw{\edget}$ with
  a register $x$ is false on both sides, since it never holds for a
  register, and it was replaced by $\bot$; with $x = \cur$, it is
  unchanged and tests the first component of $a$ on both sides. If $\theta$ does not
  mention $\cur$, then whether $(a, \nu[W, C, a]) \models \theta$ does not
  depend on $a$, and it says that $\nu[W, C, a] \models \theta$.

  For the second claim, fix an arbitrary letter $b$; by the definition of
  $\nu \models \theta$, we may evaluate $\theta$ under $(b, \nu)$. Then
  $x_1, \ldots, x_k \in \dom(\mu)$, so every $\nu(x_i)$ is defined, with
  value $\lambda(\mu(x_i))$. Hence $(b, \nu) \models \theta$ if and only
  if $(\lambda(\mu(x_1)), \ldots, \lambda(\mu(x_k))) \in R$, that is, if
  and only if $G, \mu \models \theta$.
\end{proof}

\subsubsection{Synchronized Transitions}
\label{app:sync}

To merge two automata on a shared letter, a single transition must read
this letter on behalf of both automata: it ends the run of $A_1$ and
starts the run of $A_2$. A restart would read two letters here, with a
transition $t_1 = q \tr{\varphi_1}{W_1, C_1} f$ of $A_1$ into an accepting
state $f$, followed by $\mathsf{restart}_T(t_2, f)$ for a transition
$t_2 = q_0^2 \tr{\varphi_2}{W_2, C_2} q'$ of $A_2$. We \emph{fuse} these
two transitions into one, which takes both on the same letter. The
registers fall into the same three groups as in
Appendix~\ref{app:restart}.

\begin{definition}
  \label{def:fusion}
  The \emph{fusion} of two transitions $q \tr{\varphi}{W, C} f$ and
  $f \tr{\varphi'}{W', C'} q'$ is the transition
  \[
    q \tr{\varphi \land \varphi'_{W, C}}{W'',\ C''} q', \qquad
    W'' = W' \cup (W \setminus C'), \quad C'' = C' \cup (C \setminus W'),
  \]
  where $\varphi'_{W, C}$ is the pre-evaluation of $\varphi'$ under
  $(W, C)$ (Definition~\ref{def:pre-eval}). Let $A_1$ and $A_2$ be
  \sra{}s, $T \subseteq X_1 \cap X_2$, and
  $R = (X_1 \setminus X_2) \cup T$. For transitions
  $t_1 = q \tr{\varphi_1}{W_1, C_1} f$ of $A_1$ with $f \in F_1$ and
  $t_2 = q_0^2 \tr{\varphi_2}{W_2, C_2} q'$ of $A_2$, the
  \emph{synchronized transition} $\mathsf{sync}_T(t_1, t_2)$ is the fusion
  of $t_1$ and $\mathsf{restart}_T(t_2, f)$. Since the guard
  $\varphi_2^\bot$ of the restart mentions no register, it is
  \[
    \mathsf{sync}_T(t_1, t_2) =
    q \tr{\varphi_1 \land \varphi_2^\bot \land (\chi_{W_2})_{W_1, C_1}}{
    (W_1 \cap R) \cup (W_2 \setminus T),\
    (C_1 \cap R) \cup (X_2 \setminus (W_2 \cup T))} q' .
  \]
\end{definition}

A register is written by the fusion if the second transition writes it,
or the first writes it and the second does not clear it; symmetrically
for clearing. Hence, on the remembered registers $R$, a synchronized
transition acts as $t_1$, and on the forgotten registers
$X_2 \setminus T$, as the restart of $t_2$. It goes directly from the
state of $A_1$ before the shared letter to the state of $A_2$ after it, so
no new states are needed. If $t_1$ writes a register $y \in T$, the check
of $y$ in $(\chi_{W_2})_{W_1, C_1}$ becomes
$\cur.\mathsf{id} = \cur.\mathsf{id}$, which holds trivially: $A_1$ has
just stored the shared letter in $y$.

The following lemma describes the steps along these transitions.
Item~(1) is the basic property of fusions, and items~(2)--(4) show that
the three ways in which a combined automaton starts or continues a run of
$A_2$ maintain the representation of Definition~\ref{def:represent}.

\begin{lemma}
  \label{lem:sync-step}
  Let $A_1$ and $A_2$ be \sra{}s, let $X = X_1 \cup X_2$, let
  $T \subseteq X_1 \cap \Trace(A_2)$, and take restarts, checks and
  synchronized transitions relative to $T$. Let $w$ be a data-word and
  $b$ a letter of $w$.
  \begin{enumerate}
    \item \emph{Fusion.} For every letter $a$ and valuation $\nu$, the
          fusion of $q \tr{\varphi}{W, C} f$ and
          $f \tr{\varphi'}{W', C'} q'$ is enabled at $(a, \nu)$ if and only
          if the first transition is enabled at $(a, \nu)$ and the second
          at $(a, \nu[W, C, a])$, and
          \begin{equation}
            \label{eq:fuse}\tag{Fuse}
            \nu[W'', C'', a] = \nu[W, C, a][W', C', a].
          \end{equation}
          That is, the fusion leads from $(q, \nu)$ to where the two
          transitions lead, one after the other, on the same letter.
    \item \emph{Restart step.} Let $\nu_1$ be a valuation over $X_1$ that
          is defined on $T$ and stores letters of $w$, let
          $t = q_0^2 \tr{\varphi}{W, C} q'$ be a transition of $A_2$, let
          $q$ be a state, and let $\eta = \emptyset[W, C, b]$. Then
          $\mathsf{restart}_T(t, q)$ is enabled at $(b, \nu_1)$ if and only
          if $t$ is enabled at $(b, \emptyset)$ and $\eta$ is consistent
          with $\nu_1$ on $T$. In that case, it leads from $(q, \nu_1)$ to
          $(q', \nu')$, where $\nu'$ represents $(\nu_1, \eta)$.
    \item \emph{Check step.} Let $\nu_1$ be as in~(2), let $(q, \eta)$ be
          the last configuration of a run of $A_2$ from
          $(q_0^2, \emptyset)$, let $\nu'$ represent
          $(\nu_1, \eta)$, let $t = q \tr{\varphi}{W, C} q'$ be a
          transition of $A_2$, and let $\eta' = \eta[W, C, b]$. Then
          $\mathsf{check}_T(t)$ is enabled at $(b, \nu')$ if and only if $t$
          is enabled at $(b, \eta)$ and $\eta'$ is consistent with $\nu_1$
          on $T$. In that case, it leads from $(q, \nu')$ to
          $(q', \nu'')$, where $\nu''$ represents $(\nu_1, \eta')$.
    \item \emph{Synchronized step.} Let $\nu$ be a valuation over $X_1$,
          let $t_1 = q \tr{\varphi_1}{W_1, C_1} f$ be a transition of $A_1$
          with $f \in F_1$ such that $\nu_1 = \nu[W_1, C_1, b]$ is defined
          on $T$ and stores letters of $w$, let
          $t_2 = q_0^2 \tr{\varphi_2}{W_2, C_2} q'$ be a transition of
          $A_2$, and let $\eta = \emptyset[W_2, C_2, b]$. Then
          $\mathsf{sync}_T(t_1, t_2)$ is enabled at $(b, \nu)$ if and only
          if $t_1$ is enabled at $(b, \nu)$, $t_2$ is enabled at
          $(b, \emptyset)$, and $\eta$ is consistent with $\nu_1$ on $T$.
          In that case, it leads from $(q, \nu)$ to $(q', \nu')$, where
          $\nu'$ represents $(\nu_1, \eta)$.
  \end{enumerate}
\end{lemma}

\begin{proof}
  (1) By Lemma~\ref{lem:pre-update}, $(a, \nu) \models \varphi'_{W, C}$
  if and only if $(a, \nu[W, C, a]) \models \varphi'$. For the registers,
  let $x$ be a register. If $x \in W'$, both sides of~\eqref{eq:fuse} map $x$ to
  $(a.\mathsf{id}, a.\mathsf{value})$; if $x \in C'$, both leave it
  undefined; and otherwise the second transition keeps $x$, and both sides
  map $x$ to $(a.\mathsf{id}, a.\mathsf{value})$ if $x \in W$, leave it
  undefined if $x \in C$, and map it to $\nu(x)$ otherwise.

  (2) An atom that mentions an undefined register is false, so the atoms
  of $\varphi$ that mention a register are false at $(b, \emptyset)$, as
  they are in $\varphi^\bot$, while the other atoms only refer to $\cur$.
  Hence $(b, \nu_1) \models \varphi^\bot$ if and only if
  $(b, \emptyset) \models \varphi$. By~\eqref{eq:match-T},
  $(b, \nu_1) \models \chi_W$ if and only if
  $(b.\mathsf{id}, b.\mathsf{value}) = \nu_1(y)$ for every
  $y \in T \cap W$. The registers of $T \cap W$ are exactly those of
  $T \cap \dom(\eta)$, and $\eta$ maps them to
  $(b.\mathsf{id}, b.\mathsf{value})$; so this says that $\eta$ is
  consistent with $\nu_1$ on $T$. The restart writes $W \setminus T$,
  clears the other registers of $X_2 \setminus T$, and keeps those of
  $(X \setminus X_2) \cup T = R$. Since $\nu_1$ is a valuation over $X_1$,
  it leads to $\nu_1|_R \cup \eta|_{X_2 \setminus T}$, which represents
  $(\nu_1, \eta)$.

  (3) Let $D_2$ be a tracing of $T$ in $A_2$. By~\eqref{eq:defined},
  $T \cap \dom(\eta) = D_2(q)$.

  \emph{Same guard.} The valuations $\nu'$ and $\eta$ coincide on
  $Z = X_2 \setminus (T \setminus D_2(q))$, that is,
  $\nu'|_Z = \eta|_Z$: on $X_2 \setminus T$,
  both are $\eta$, by the definition of representing; and on
  $T \cap D_2(q)$, $\nu'$ is $\nu_1$, and $\eta$ is defined and consistent
  with $\nu_1$. By Definition~\ref{def:trace}, $\varphi$ does not mention
  the registers of $T \setminus D_2(q)$. Hence $t$ is enabled at
  $(b, \nu')$ if and only if it is enabled at $(b, \eta)$.

  \emph{Check.} The guard of $\mathsf{check}_T(t)$ is
  $\varphi \land \chi_W$. Since $\nu'$ agrees with $\nu_1$ on
  $T \subseteq R$, by~\eqref{eq:match-T} and the previous step,
  $\mathsf{check}_T(t)$ is enabled at $(b, \nu')$ if and only if $t$ is
  enabled at $(b, \eta)$ and~\eqref{eq:match-T} holds.

  \emph{Consistency.} If $t$ is not enabled at $(b, \eta)$, both sides of
  the claimed equivalence fail. Otherwise, $A_2$ moves along $t$ from
  $(q, \eta)$ to $(q', \eta')$, so $(q', \eta')$ is the last configuration
  of a run of $A_2$ as well, and $T \cap \dom(\eta') = D_2(q')$
  by~\eqref{eq:defined}. By Definition~\ref{def:trace}, a register
  $y \in T \cap D_2(q')$ is either in $D_2(q)$ and kept, so that
  $\eta'(y) = \eta(y) = \nu_1(y)$, or in $W$, so that
  $\eta'(y) = (b.\mathsf{id}, b.\mathsf{value})$; and every
  $y \in T \cap W$ is in $D_2(q')$. Hence~\eqref{eq:match-T} holds if and
  only if $\eta'$ is consistent with $\nu_1$ on $T$, which proves the
  claimed equivalence.

  \emph{Result.} The check writes $W \setminus T$ and clears
  $C \setminus T$, which are subsets of $X_2 \setminus T$; so it keeps the
  registers of $R$, where $\nu''$ is $\nu'$, that is, $\nu_1$. On
  $X_2 \setminus T$, it acts as $t$, and $\nu'$ and $\eta$ are equal
  there, so $\nu''$ is $\nu'[W, C, b] = \eta[W, C, b] = \eta'$ there.
  Since $R$ and $X_2 \setminus T$ partition $X$, and $\eta'$ is
  consistent with $\nu_1$ on $T$, $\nu''$ represents $(\nu_1, \eta')$.

  (4) By~(1), $\mathsf{sync}_T(t_1, t_2)$, the fusion of $t_1$ and
  $\mathsf{restart}_T(t_2, f)$, is enabled at $(b, \nu)$ if and only if
  $t_1$ is enabled at $(b, \nu)$ and the restart is enabled at
  $(b, \nu_1)$, and then it leads from $(q, \nu)$ to where the restart
  leads from $(f, \nu_1)$. Since $\nu$ is a valuation over $X_1$ and
  $W_1 \subseteq X_1$, so is $\nu_1$, and~(2) applies to the restart.
\end{proof}

\subsubsection{Passing from One Automaton to Another}
\label{app:crossing}

The concatenation and the repetition pass from a run of one automaton to
a fresh run of another one, or of the same one, by a restart or a
synchronized transition. The following lemma describes such runs once. It
concerns only the transitions that a run uses, not the automaton that
contains them.

\begin{lemma}
  \label{lem:crossing}
  Let $A_1$ and $A_2$ be \sra{}s, let $X = X_1 \cup X_2$, let
  $T \subseteq \Trace(A_1) \cap \Trace(A_2)$, and take restarts, checks
  and synchronized transitions relative to $T$. Let $w = a_1 \cdots a_n$
  be a data-word, let $1 \leq c \leq n$, and let $t_1, \ldots, t_n$ be
  transitions such that $t_j \in \Delta_1$ for $j < c$,
  $t_j = \mathsf{check}_T(t'_j)$ for a transition $t'_j$ of $A_2$ for
  $j > c$, and, for a transition $t$ of $A_2$ that leaves $q_0^2$, either
  $t_c = \mathsf{restart}_T(t, f)$ with $f \in F_1$ (the \emph{restart}
  case), or $t_c = \mathsf{sync}_T(t', t)$ for a transition
  $t' = q \tr{\varphi'}{W', C'} f$ of $A_1$ with $f \in F_1$ (the
  \emph{synchronized} case). Let $\nu_1 = \nu_{c-1}$ and
  $w_1 = w[1..c-1]$ in the restart case, and
  $\nu_1 = \nu_{c-1}[W', C', a_c]$ and $w_1 = w[1..c]$ in the
  synchronized case. Then $r = (q_0, \nu_0), \ldots, (q_n, \nu_n)$, with
  $(q_0, \nu_0) = (q_0^1, \emptyset)$, is a run on $w$ along
  $t_1, \ldots, t_n$ if and only if
  \begin{enumerate}
    \item $r[0..c-1]$ is a run of $A_1$ on $w[1..c-1]$ along
          $t_1, \ldots, t_{c-1}$, and in the synchronized case, $t'$ is
          enabled at $(a_c, \nu_{c-1})$; and
    \item there are valuations $\eta_c, \ldots, \eta_n$ such that
          $(q_0^2, \emptyset), (q_c, \eta_c), \ldots, (q_n, \eta_n)$ is a
          run of $A_2$ on $w[c..n]$ along $t, t'_{c+1}, \ldots, t'_n$, and
          $\nu_j$ represents $(\nu_1, \eta_j)$ for every $j \geq c$.
  \end{enumerate}
  In that case, $A_1$ has an accepting run on $w_1$ with result $\nu_1$.
\end{lemma}

\begin{proof}
  The transitions $t_j$, $j < c$, are transitions of $A_1$, which write
  and clear only registers of $X_1$ and read only those, by
  \eqref{eq:local}. Since $\nu_0 = \emptyset$, $r[0..c-1]$ is a run along
  them if and only if it is a run of $A_1$, and then every $\nu_j$,
  $j < c$, is a valuation over $X_1$ that stores letters of $w$.

  \emph{The crossing step.} Let $r[0..c-1]$ be a run of $A_1$. In the
  restart case, it ends at $(f, \nu_1)$, since $t_c$ leaves $f$. In the
  synchronized case, $t_c$ is enabled at $(a_c, \nu_{c-1})$ only if $t'$
  is, by Lemma~\ref{lem:sync-step}(1), and then $t'$ extends $r[0..c-1]$
  to a run that ends at $(f, \nu_1)$. In both cases, this run of $A_1$
  is accepting, so $\nu_1$ is defined on $T$ by~\eqref{eq:defined} for a
  tracing of $T$ in $A_1$, and $\nu_1$ is a valuation over $X_1$ that
  stores letters of $w$. Since the valuation that represents a pair is
  unique, Lemma~\ref{lem:sync-step}(2), respectively~(4), shows that
  $t_c$ leads from $(q_{c-1}, \nu_{c-1})$ to $(q_c, \nu_c)$ reading $a_c$
  if and only if $t'$ is enabled in the synchronized case, and $t$ leads
  from $(q_0^2, \emptyset)$ to some $(q_c, \eta_c)$ reading $a_c$ such
  that $\nu_c$ represents $(\nu_1, \eta_c)$.

  \emph{After the crossing step.} Let $j > c$, and let
  $(q_0^2, \emptyset), (q_c, \eta_c), \ldots, (q_{j-1}, \eta_{j-1})$ be a
  run of $A_2$ such that $\nu_{j-1}$ represents $(\nu_1, \eta_{j-1})$. By
  Lemma~\ref{lem:sync-step}(3), $t_j = \mathsf{check}_T(t'_j)$ leads from
  $(q_{j-1}, \nu_{j-1})$ to $(q_j, \nu_j)$ reading $a_j$ if and only if
  $t'_j$ leads from $(q_{j-1}, \eta_{j-1})$ to some $(q_j, \eta_j)$
  reading $a_j$ such that $\nu_j$ represents $(\nu_1, \eta_j)$. By
  induction on $j$, this proves the lemma.
\end{proof}

\subsection{Constructions}
\label{app:constructions}

We give the automata of the atoms, and then the constructions for the
operators. The automaton $A_\alpha$ of an atom $\alpha$ reads the letters of the
elements that $\alpha$ matches, one transition per element, and writes the
letter of the bound object into the register of the variable of $\alpha$.
\begin{itemize}[leftmargin=*]
  \item $A_{(x)}$ has the states $q_0, q_1$, the registers $\{x\}$, the
        single transition $q_0 \tr{\cur.\mathsf{type} = \nodet}{x
        \leftarrow \cur} q_1$, and the accepting state $q_1$.
  \item $A_{\efw{y}}$ has the states $q_0, q_1$, the registers $\{y\}$,
        the single transition $q_0 \tr{\cur.\mathsf{type} =
        \fw{\edget}}{y \leftarrow \cur} q_1$, and the accepting state
        $q_1$; $A_{\ebw{y}}$ is the same, with $\bw{\edget}$ in place of
        $\fw{\edget}$.
  \item $A_{\xrightarrow{y}}$ has the states $q_0, q_1, q_2, q_3$, the
        registers $\{y\}$, the transitions
        \[
          q_0 \tr{\cur.\mathsf{type} = \nodet}{\emptyset} q_1
          \tr{\cur.\mathsf{type} = \fw{\edget}}{y \leftarrow \cur} q_2
          \tr{\cur.\mathsf{type} = \nodet}{\emptyset} q_3,
        \]
        and the accepting state $q_3$; $A_{\xleftarrow{y}}$ is the same,
        with $\bw{\edget}$ in place of $\fw{\edget}$.
\end{itemize}
For an atom without a variable, the automaton is the same, with no
registers, and its transitions write nothing.

A run of a concatenation of automata passes from $A_1$ to $A_2$ once: by a
synchronized transition, which reads one letter on behalf of both, as the
merge does, or by a restart, which reads the first letter of $A_2$ after
the last letter of $A_1$, as the juxtaposition of paths does. The seam
concatenation allows both. The initial state of $A_2$ is omitted: no
transition enters it, and the transitions leaving it are replaced by their
restarts and synchronized transitions.

\begin{definition}
  \label{def:concat-aut}
  Let $A_1$ and $A_2$ be entry-free \sra{}s and $T \subseteq X_1 \cap X_2$.
  Let
  \begin{align*}
    \Delta_2^T &= \{\mathsf{check}_T(t) \mid t \in \Delta'_2\}, \\
    \Delta_{\bowtie} &= \{\mathsf{sync}_T(\tnd, \tst) \mid \tnd \in \Delta_1
      \text{ ending},\ \tst \in \Delta_2 \text{ starting}\}, \\
    \Delta_\to &= \{\mathsf{restart}_T(\tst, f) \mid \tst \in \Delta_2
      \text{ starting},\ f \in F_1\}.
  \end{align*}
  For ${\otimes} \in \{\cz, \co, \csm\}$, let
  \[
    A_1 \otimes_T A_2 = (Q_1 \cup Q'_2,\ q_0^1,\ X_1 \cup X_2,\
    \Delta_1 \cup \Delta_2^T \cup \Delta_\otimes,\ F),
  \]
  where $\Delta_{\co} = \Delta_{\bowtie}$, $\Delta_{\cz} = \Delta_\to$ and
  $\Delta_{\csm} = \Delta_{\bowtie} \cup \Delta_\to$, and where
  $F = F_2 \cap Q'_2$, extended with $F_1$ if
  ${\otimes} \in \{\cz, \csm\}$ and $q_0^2 \in F_2$. The
  \emph{concatenation} $A_1 \otimes A_2$ is $A_1 \otimes_T A_2$ for
  $T = \Trace(A_1) \cap \Trace(A_2)$.
\end{definition}

The union merges the initial states of its operands into a fresh state.

\begin{definition}
  \label{def:union-aut}
  Let $A_1$ and $A_2$ be entry-free \sra{}s. Then
  \[
    A_1 + A_2 = (Q'_1 \cup Q'_2 \cup \{q_s\},\ q_s,\ X_1 \cup X_2,\
    \Delta'_1 \cup \Delta'_2 \cup \Delta_{q_s},\ F),
  \]
  where $q_s$ is a fresh state,
  $\Delta_{q_s} = \{q_s \tr{\varphi}{W, C} q \mid q_0^i \tr{\varphi}{W, C} q \in
  \Delta_i,\ i = 1, 2\}$, and $F = (F_1 \cup F_2) \cap (Q'_1 \cup Q'_2)$,
  extended with $q_s$ if $q_0^1 \in F_1$ or $q_0^2 \in F_2$.
\end{definition}

Lemma~\ref{lem:closure}(3) states its correctness for runs from any
valuation, which Appendix~\ref{app:overlap} uses.

A repetition loops back from the end of an iteration to the beginning of
the next one, by restarts, by synchronized transitions, or by both,
following the concatenation of its language. All loops are relative to
$T = \emptyset$, so every iteration starts with all registers forgotten.
Zero iterations are read by a \emph{unit} automaton $U_\otimes$, which
accepts the data-words of the \emph{unit paths}: $\pth{}$ if
${\otimes} \in \{\cz, \csm\}$, and the single-node paths if
${\otimes} = {\co}$.

\begin{definition}
  \label{def:repetition-aut}
  Let $A = (Q, q_0, X, \Delta, F)$ be an entry-free \sra and
  ${\otimes} \in \{\cz, \co, \csm\}$.
  \begin{itemize}[leftmargin=*]
    \item \emph{Loop.} Taking $A_1 = A_2 = A$, let
      \begin{align*}
        \Delta_\to^\emptyset &= \{\mathsf{restart}_\emptyset(\tst, f) \mid
          \tst \text{ starting},\ f \in F\}, \\
        \Delta_{\bowtie}^\emptyset &= \{\mathsf{sync}_\emptyset(\tnd, \tst)
          \mid \tnd \text{ ending},\ \tst \text{ starting}\}.
      \end{align*}
      Then $A^{\otimes+} = (Q, q_0, X, \Delta \cup \Delta^\emptyset_\otimes,
      F)$, where $\Delta^\emptyset_{\cz} = \Delta_\to^\emptyset$,
      $\Delta^\emptyset_{\co} = \Delta_{\bowtie}^\emptyset$ and
      $\Delta^\emptyset_{\csm} = \Delta_\to^\emptyset \cup
      \Delta_{\bowtie}^\emptyset$. A restart from $f \in F$ ends an
      iteration at $f$ and starts the next one by $\tst$ on the next letter;
      a synchronized transition ends an iteration by $\tnd$ and starts the
      next one by $\tst$, on the same letter.
    \item \emph{Unit.} For ${\otimes} \in \{\cz, \csm\}$, the unit
      $U_\otimes = (\{q_\epsilon\}, q_\epsilon, X, \emptyset,
      \{q_\epsilon\})$ accepts only $\epsilon$. The unit
      \[
        U_{\co} = \bigl(\{q_\epsilon, q_n\},\ q_\epsilon,\ X,\
        \{q_\epsilon \tr{\cur.\mathsf{type} = \nodet}{\emptyset} q_n\},\
        \{q_n\}\bigr)
      \]
      accepts exactly the letters of type $\nodet$; its only transition
      keeps every register of $X$.
    \item \emph{Unfolding.} Every occurrence of $A$ and of $U_\otimes$
      below is a copy with fresh states. Let
      \[
        A^{0..0}_\otimes = U_\otimes, \qquad
        A^{0..(j+1)}_\otimes = U_\otimes + (A \otimes_\emptyset
        A^{0..j}_\otimes), \qquad
        A^{0..\infty}_\otimes = U_\otimes + A^{\otimes+},
      \]
      for $j \geq 0$, and, for $n \geq 0$,
      \[
        A^{(n+1)..(m+1)}_\otimes = A \otimes_\emptyset A^{n..m}_\otimes
        \text{ for } n \leq m < \infty, \qquad
        A^{(n+1)..\infty}_\otimes = A \otimes_\emptyset
        A^{n..\infty}_\otimes .
      \]
  \end{itemize}
\end{definition}

The automaton $A^{n..m}_\otimes$ reads $n$ mandatory iterations, followed
by up to $m - n$ optional ones, nested as in
$\epsilon + \pi \otimes (\epsilon + \pi \otimes (\cdots))$, or by any number
of them if $m = \infty$. The registers of the last iteration remain after
the repetition; capturing ignores them, since a repetition binds no
variable.

In a filtering $\sigma\langle\theta\rangle$, the condition $\theta$ is evaluated on
the final assignment, whereas the guard of the last transition of a run
is evaluated before it writes and clears registers. So the automaton
redirects the transitions that enter accepting states to a fresh state,
from which no transition leaves, and adds to their guards the
pre-evaluation of $\theta$ (Definition~\ref{def:pre-eval}).

\begin{definition}
  \label{def:filter-aut}
  Let $\theta$ be a condition, or more generally a guard that does not
  mention $\cur$, and let $A = (Q, q_0, X, \Delta, F)$ be an entry-free
  \sra. Then $A\langle\theta\rangle = (Q \cup \{\hat f\}, q_0, X,
  \Delta \cup \hat\Delta, \hat F)$, where $\hat f$ is a fresh state,
  \[
    \hat\Delta = \{q \tr{\varphi \land \theta_{W, C}}{W, C} \hat f \mid
    q \tr{\varphi}{W, C} f \in \Delta,\ f \in F\},
  \]
  and $\hat F = \{\hat f, q_0\}$ if $q_0 \in F$ and
  $\emptyset \models \theta$, and $\hat F = \{\hat f\}$ otherwise.
\end{definition}

The state $q_0$ is accepting for the empty word, which is needed for the
patterns $\sigma\langle\theta\rangle$ of \gqld and \gqlsym in which
$\sigma$ matches the empty path, such as $(()^{0..1})\langle\top\rangle$.

\subsection{Traces and Size}
\label{app:shape}

\begin{lemma}
  \label{lem:shape}
  Let $A$, $A_1$ and $A_2$ be entry-free \sra{}s, with the states $Q$,
  $Q_1$ and $Q_2$, and let $\alpha$ be an atom of \gqld, \gqlpat or
  \gqlsym. The automata below are entry-free, and have the
  following states, registers and traces, where the trace of
  $A_1 \otimes_T A_2$ is claimed if
  $X_1 \cap X_2 = T = \Trace(A_1) \cap \Trace(A_2)$.
  \begin{center}
    \begin{tabular}{@{}llll@{}}
      automaton & states & registers & trace \\ \hline
      $A_\alpha$ & $2$, or $4$ for edge-atoms of \gqlpat & $\vars(\alpha)$ &
        $= \vars(\alpha)$ \\
      $A_1 \otimes_T A_2$ & $|Q_1| + |Q_2| - 1$ & $X_1 \cup X_2$ &
        $\supseteq \Trace(A_1) \cup \Trace(A_2)$ \\
      $A_1 + A_2$ & $|Q_1| + |Q_2| - 1$ & $X_1 \cup X_2$ &
        $\supseteq \Trace(A_1) \cap \Trace(A_2)$ \\
      $A^{\otimes+}$ & $|Q|$ & $X$ & \\
      $A^{n..m}_\otimes$, $m < \infty$ & $\leq m(|Q| + 1) + 2$ & $X$ & \\
      $A^{n..\infty}_\otimes$ & $\leq (n + 1)|Q| + 1$ & $X$ & \\
      $A\langle\theta\rangle$ & $|Q| + 1$ & $X$ & $\supseteq \Trace(A)$
    \end{tabular}
  \end{center}
\end{lemma}

\begin{proof}
  \emph{Atoms.} No transition of $A_\alpha$ enters $q_0$, and the states
  and registers are read off the construction. If $\alpha$ has no
  variable, there are no registers. If it has the variable $y$, let
  $D(q) = \{y\}$ for the states $q$ that follow the transition that writes
  $y$, and $D(q) = \emptyset$ for the others. The transition that writes
  $y$ leaves a state where $y$ is not defined, its guard does not mention
  $y$, and it enters a state where $y$ is defined; the other transitions
  do not mention, write or clear $y$, and keep it defined or undefined. So
  $D$ is a tracing of $\{y\} = \vars(\alpha)$.

  \emph{Concatenation.} Let $B = A_1 \otimes_T A_2$. Its transitions lead
  within $Q_1$, within $Q'_2$, or from $Q_1$ to targets of transitions
  leaving $q_0^2$, which are in $Q'_2$ since $A_2$ is entry-free; none
  enters $q_0^1$, since $A_1$ is entry-free. So $B$ is entry-free, with
  $|Q_1| + |Q_2| - 1$ states and registers $X_1 \cup X_2$.
  For the trace, let $X_1 \cap X_2 = T = \Trace(A_1) \cap \Trace(A_2)$, let
  $Y_i = \Trace(A_i)$, let $D_i$ be tracings of $Y_i$ in $A_i$, and
  let $D(q) = D_1(q)$ for $q \in Q_1$ and $D(q) = Y_1 \cup D_2(q)$ for
  $q \in Q'_2$. We show that $D$ is a tracing of $Y_1 \cup Y_2$ in $B$.
  First, $D(q_0^1) = \emptyset$, and $D(f) = Y_1 \cup Y_2$ for
  $f \in F_2 \cap Q'_2$. If $F_1 \subseteq F$, then $q_0^2 \in F_2$, so
  $Y_2 = D_2(q_0^2) = \emptyset$, and $D = Y_1 = Y_1 \cup Y_2$ on $F_1$.
  Since $X_1 \cap X_2 = T \subseteq Y_1$, a register of $Y_2 \setminus Y_1$
  is not in $X_1$, and a register of $Y_1 \setminus T$ is not in $X_2$. We
  check the conditions of Definition~\ref{def:trace} for the transitions
  of each of the following forms.
  \begin{itemize}
    \item \emph{Transitions of $\Delta_1$.} They keep the registers of
          $Y_2 \setminus Y_1$ and do not mention them, and these registers
          are in no $D(q)$ with $q \in Q_1$; on $Y_1$, the conditions hold
          since they do for $D_1$.
    \item \emph{Checks} of transitions $q \tr{\varphi}{W, C} q'$ of
          $\Delta'_2$. They keep the registers of $T$ and of
          $Y_1 \setminus T \subseteq X_1 \setminus X_2$, which are in
          $D(q)$ and in $D(q')$; they act as the transition on
          $Y_2 \setminus T$; and $\chi_W$ only mentions registers of
          $T \subseteq D(q)$. So the conditions hold, since they do for
          $D_2$ on the transition.
    \item \emph{Synchronized transitions} $\mathsf{sync}_T(t_1, t_2)$,
          built from $t_1 = q \tr{\varphi_1}{W_1, C_1} f$ and
          $t_2 = q_0^2 \tr{\varphi_2}{W_2, C_2} q'$. Since
          $Y_1 \subseteq X_1$ and $Y_1 \cap X_2 \subseteq T$, the
          remembered registers $R$ include $Y_1$, so the synchronized
          transition acts as $t_1$ on $Y_1$, and
          $D_1(f) = Y_1 \subseteq D(q')$; hence for $y \in Y_1$ the
          conditions follow from those of $D_1$ on $t_1$: if
          $y \notin D_1(q)$, then $\varphi_1$ does not mention $y$; and
          $(\chi_{W_2})_{W_1, C_1}$ only mentions the registers
          $y' \in T \cap W_2$ that $t_1$ keeps, which are in $D_1(q)$ by
          the conditions of $D_1$, since $y' \in T \subseteq D_1(f)$, so it
          does not mention $y$ either. For
          $y \in Y_2 \setminus Y_1 \subseteq X_2 \setminus T$,
          $y \notin D(q)$, the guard does not mention $y$, and the
          synchronized transition writes $y$ if $y \in W_2$, that is, if
          $y \in D_2(q')$, and clears it otherwise, by the conditions of
          $D_2$ on $t_2$, since $D_2(q_0^2) = \emptyset$.
    \item \emph{Restarts} from $f \in F_1$, where $D(f) = Y_1$, of
          transitions $q_0^2 \tr{\varphi}{W, C} q'$. They keep $Y_1$, and
          $\varphi^\bot \land \chi_W$ mentions only registers of
          $T \subseteq Y_1$; on $Y_2 \setminus T$, the restart writes $y$
          if and only if $y \in W$, that is, if and only if
          $y \in D_2(q')$, since $D_2(q_0^2) = \emptyset$, and clears $y$
          otherwise.
  \end{itemize}

  \emph{Union.} The transitions of $A_1 + A_2$ lead within $Q'_1$, within
  $Q'_2$, or from $q_s$ to targets of transitions leaving $q_0^1$ or
  $q_0^2$, which are not initial states; so none enters $q_s$, and
  $A_1 + A_2$ has $(|Q_1| - 1) + (|Q_2| - 1) + 1$ states.
  For the trace, let $D_i$ be a tracing of $Y_i = \Trace(A_i)$, let
  $Y = Y_1 \cap Y_2$, and let $D(q_s) = \emptyset$ and
  $D(q) = D_i(q) \cap Y$ for $q \in Q'_i$. The transitions of $\Delta'_i$
  satisfy the conditions for $Y \subseteq Y_i$; the transitions leaving
  $q_s$ are copies of transitions leaving $q_0^1$ or $q_0^2$, where
  $D_i = \emptyset$; and an accepting state of $A_1 + A_2$ is in
  $F_1 \cup F_2$, or it is $q_s$ and $q_0^i \in F_i$ for some $i$, so that
  $Y \subseteq Y_i = D_i(q_0^i) = \emptyset$.

  \emph{Repetition.} The loop transitions of $A^{\otimes+}$ lead to
  targets of starting transitions, which are not $q_0$; so $A^{\otimes+}$
  is entry-free, with the states and registers of $A$. The units are
  entry-free, with registers $X$, so by the cases of the concatenation and
  the union, every automaton of the unfolding is entry-free, with
  registers $X$. For the states, let $u \leq 2$ be the
  number of states of $U_\otimes$, and $S(n..m)$ that of
  $A^{n..m}_\otimes$. By the cases of the concatenation
  and the union, $S(0..0) = u$,
  $S(0..(j+1)) = S(0..j) + |Q| + u - 2$, $S(0..\infty) = u + |Q| - 1$,
  $S((n+1)..(m+1)) = S(n..m) + |Q| - 1$ for $m < \infty$, and
  $S((n+1)..\infty) = S(n..\infty) + |Q| - 1$. Hence
  $S(n..m) = n(|Q| - 1) + (m - n)(|Q| + u - 2) + u \leq m(|Q| + 1) + 2$ if
  $m < \infty$, and
  $S(n..\infty) = n(|Q| - 1) + |Q| + u - 1 \leq (n + 1)|Q| + 1$.

  \emph{Filtering.} The transitions of $A\langle\theta\rangle$ between
  states of $Q$ are those of $A$, and the others enter $\hat f$, which is
  not $q_0$; so $A\langle\theta\rangle$ is entry-free, with $|Q| + 1$
  states and registers $X$.
  For the trace, let $B = A\langle\theta\rangle$, and let $D$ be a tracing of $Y = \Trace(A)$. It extends to
  $B$ with $D(\hat f) = Y$, since the transitions of $\hat\Delta$ are
  copies of transitions entering states of $F$, with $\theta_{W, C}$ added
  to their guards. The
  conditions of Definition~\ref{def:trace} only restrict the registers of
  $Y$. The pre-evaluation $\theta_{W, C}$ mentions a register $x \in Y$
  only if $x \notin W \cup C$, that is, if the transition keeps $x$, and
  then $x \in D(q)$, since $x \in D(\hat f)$. Finally, if $q_0$ is made
  accepting, then $q_0 \in F$, so $Y = D(q_0) = \emptyset$ already.
\end{proof}

\subsection{Closure Lemma}
\label{app:closure}

The following lemma describes the accepting runs of all the
constructions at once.

\begin{lemma}
  \label{lem:closure}
  Let $A$, $A_1$ and $A_2$ be entry-free \sra{}s, let
  ${\otimes} \in \{\cz, \co, \csm\}$, let
  $T \subseteq \Trace(A_1) \cap \Trace(A_2)$ and
  $R = (X_1 \setminus X_2) \cup T$, and let $\theta$ be a guard that does
  not mention $\cur$. Let $w$ be a data-word, and let $p$ be a path in an
  edge/node-data graph.
  \begin{enumerate}
    \item \emph{Atoms.} For every atom $\alpha$ of \gqld, \gqlpat or
          \gqlsym, $A_\alpha$ captures $\alpha$.
    \item \emph{Concatenation.} $A_1 \otimes_T A_2$ has an accepting run
          on $w_p$ with result $\nu$ if and only if $p = p_1 \otimes p_2$
          for paths $p_1$ and $p_2$ such that $A_i$ has an accepting run on
          $w_{p_i}$ with result $\nu_i$, $i = 1, 2$, where $\nu_1$ and
          $\nu_2$ agree on $T$, and
          $\nu = \nu_1|_R \cup \nu_2|_{X_2 \setminus T}$ if $p_2$ is
          nonempty, and $\nu = \nu_1$ otherwise. In particular,
          $A_1 \otimes_\emptyset A_2$ accepts $w_p$ if and only if
          $p = p_1 \otimes p_2$ for paths $p_1$ and $p_2$ such that $A_i$
          accepts $w_{p_i}$. Moreover, if $X_1 \cap X_2 = T$, then these
          results $\nu$ are the joins $\nu_1 \bowtie \nu_2$ of compatible
          $\nu_1$ and $\nu_2$.
    \item \emph{Union.} For every valuation $\nu$ over $X_1 \cup X_2$,
          $A_1 + A_2$ has an accepting run
          from $(q_s, \nu)$ on $w$ with result $\nu'$ if and only if, for
          some $i \in \{1, 2\}$, $A_i$ has an accepting run from
          $(q_0^i, \nu)$ on $w$ with result $\nu'$. In particular,
          $A_1 + A_2$ accepts exactly the data-words that $A_1$ or $A_2$
          accepts, and the results of its accepting runs are those of $A_1$
          and $A_2$.
    \item \emph{Repetition.}
          \begin{enumerate}
            \item $A^{\otimes+}$ accepts $w_p$ if and only if
                  $p = p_1 \otimes \cdots \otimes p_k$ for some $k \geq 1$
                  and paths $p_i$ such that $A$ accepts every $w_{p_i}$.
            \item Let $0 \leq n \leq m \leq \infty$, and if
                  ${\otimes} = {\co}$, let every path whose data-word $A$
                  accepts end with a node. Then $A^{n..m}_\otimes$ accepts
                  $w_p$ if and only if
                  $p = p_1 \otimes \cdots \otimes p_k \otimes u$ for some
                  $n \leq k \leq m$, a unit path $u$, and paths $p_i$ such
                  that $A$ accepts every $w_{p_i}$.
          \end{enumerate}
    \item \emph{Filtering.} $A\langle\theta\rangle$ has an accepting run on
          $w$ with result $\nu$ if and only if $A$ has an accepting run on
          $w$ with result $\nu$, and $\nu \models \theta$.
  \end{enumerate}
\end{lemma}

\begin{proof}
  In items (2), (4)(a) and~(5), $B$ is the automaton of the item, and
  $r = (q_0, \nu_0), \ldots, (q_n, \nu_n)$ is a run of $B$ on
  $w = a_1 \cdots a_n$, for which we fix transitions and readings
  (Appendix~\ref{app:translation}).

  \textbf{(1)} Let $p$ be a path in an edge/node-data graph $G$.
  The letter of an element $o$ of $p$ is $(o, \lambda(o))$, so its type
  is $\nodet$ if $o$ is a node, $\fw{\edget}$ if $o = \fw{e}$, and
  $\bw{\edget}$ if $o = \bw{e}$, for an edge $e$. $A_{(x)}$ has an accepting run on $w_p$ if and only if
  $w_p$ is a single letter of type $\nodet$, that is, $p = \pth{n}$ for a
  node $n$; the run is then unique, and its result
  $\{x \mapsto (n, \lambda(n))\}$ stores $\{x \mapsto n\}$, the only
  assignment with $(p, \mu) \in \sem{(x)}$. Likewise, $A_{\efw{y}}$ has an
  accepting run on $w_p$ if and only if $p = \pth{\fw{e}}$ for an edge
  $e$, and its unique result $\{y \mapsto (e, \lambda(e))\}$ stores
  $\{y \mapsto e\}$. Finally, $A_{\xrightarrow{y}}$ has an accepting run
  on $w_p$ if and only if $p = \pth{n_1, \fw{e}, n_2}$ for nodes
  $n_1, n_2$ and an edge $e$; by condition~(b) of the definition of paths,
  $n_1 = \src(e)$ and $n_2 = \tgt(e)$, so these are exactly the paths
  matched by $\xrightarrow{y}$, and the unique result
  $\{y \mapsto (e, \lambda(e))\}$ stores the assignment
  $\{y \mapsto e\}$ of the match. The atoms with backward edges are the
  same, with the type $\bw{\edget}$ in place of $\fw{\edget}$; the atoms
  without a variable are the same, with no registers, and the result
  $\emptyset$ stores the assignment $\mue$ of the match.

  \textbf{(2)} By the proof of Lemma~\ref{lem:shape}, the transitions of
  $B = A_1 \otimes_T A_2$ lead within $Q_1$, within $Q'_2$ (the checks),
  or from $Q_1$ to $Q'_2$ (the restarts, present only if
  ${\otimes} \in \{\cz, \csm\}$, and the synchronized transitions, only
  if ${\otimes} \in \{\co, \csm\}$). So $r$ either stays in
  $Q_1$, or enters $Q'_2$ by a single \emph{crossing step} $r[c-1..c]$.
  Let $w = w_p$, and let $D_2$ be a tracing of $T$ in $A_2$.

  \emph{Runs that stay in $Q_1$.} As in the proof of
  Lemma~\ref{lem:crossing}, they are the runs of $A_1$. Such a run is
  accepting in $B$ if and only if it ends in $F \cap Q_1$, which is $F_1$
  if ${\otimes} \in \{\cz, \csm\}$ and $q_0^2 \in F_2$, and empty
  otherwise. In the first case, $A_2$ accepts $\epsilon = w_{\pth{}}$ with
  the result $\emptyset$, and $T = D_2(q_0^2) = \emptyset$. These are the
  runs of the claim with $p_2 = \pth{}$, since $p_1 \cz \pth{} =
  p_1 \csm \pth{} = p_1$ and $p_1 \co \pth{}$ is undefined.

  \emph{Runs that cross.} By Lemma~\ref{lem:crossing}, $r$ is an accepting
  run of $B$ with crossing step $r[c-1..c]$ if and only if $A_1$ has an
  accepting run on $w_1$ with result $\nu_1$, and $A_2$ has an accepting
  run $(q_0^2, \emptyset), (q_c, \eta_c), \ldots, (q_n, \eta_n)$ on
  $w_2 = w[c..n] \neq \epsilon$ such that every $\nu_j$, $j \geq c$,
  represents $(\nu_1, \eta_j)$; here $w = w_1 \co w_2$ with
  $w_1 = w[1..c]$ if the crossing step is synchronized, and $w = w_1 w_2$
  with $w_1 = w[1..c-1]$ if it is a restart. Then $\nu_2 = \eta_n$ is
  defined on $D_2(q_n) = T$ by~\eqref{eq:defined}, so $\nu_1$ and $\nu_2$
  agree on $T$, and $\nu_n = \nu_1|_R \cup \nu_2|_{X_2 \setminus T}$.
  Conversely, let $A_1$ and $A_2$ have accepting runs on $w_1$ and on
  $w_2 \neq \epsilon$ with results $\nu_1$ and $\nu_2$ that agree on $T$,
  where $w = w_1 \co w_2$ and ${\otimes} \in \{\co, \csm\}$, or
  $w = w_1 w_2$ and ${\otimes} \in \{\cz, \csm\}$. A register $y \in T$
  that is defined in a valuation $\eta_j$ of the run of $A_2$ is kept
  until its end, by~\eqref{eq:defined}, so
  $\eta_j(y) = \nu_2(y) = \nu_1(y)$, and
  $\nu_1|_R \cup \eta_j|_{X_2 \setminus T}$ represents $(\nu_1, \eta_j)$.
  Lemma~\ref{lem:crossing}, applied to the synchronized transition of the
  last transition of the run of $A_1$, which is ending since
  $w_1 \neq \epsilon$, and the first transition $\tst$ of the run of $A_2$
  in the first case, and to the restart of $\tst$ from the last state of
  the run of $A_1$ in the second, gives, since the later transitions of
  the run of $A_2$ are in $\Delta'_2$ and their checks in $\Delta_2^T$, an
  accepting run
  of $B$ on $w$ with the result $\nu_1|_R \cup \nu_2|_{X_2 \setminus T}$.

  \emph{Paths.} By Lemma~\ref{lem:path-words}(3) and~(2), if
  $w_p = w_1 \co w_2$, respectively $w_p = w_1 w_2$, then
  $p = p_1 \co p_2 = p_1 \csm p_2$, respectively
  $p = p_1 \cz p_2 = p_1 \csm p_2$, with $w_{p_i} = w_i$. Conversely, if
  $p = p_1 \otimes p_2$ with $p_2$ nonempty, then by
  Lemma~\ref{lem:path-words}(1), $w_p = w_{p_1} \co w_{p_2}$ if the
  concatenation merges, which requires ${\otimes} \in \{\co, \csm\}$, and
  $w_p = w_{p_1} w_{p_2}$ if it juxtaposes, which requires
  ${\otimes} \in \{\cz, \csm\}$. This proves the main claim, and the
  claim for $T = \emptyset$ is a special case. If $X_1 \cap X_2 = T$, then
  $R = X_1$, and since $\nu_1$ and $\nu_2$ are defined on $T$
  by~\eqref{eq:defined}, they agree on $T$ if and only if
  $\nu_1 \sim \nu_2$, and then
  $\nu_1 \cup \nu_2|_{X_2 \setminus T} = \nu_1 \bowtie \nu_2$; this is
  also the result $\nu_1$ if $p_2 = \pth{}$, since then $\nu_2 = \emptyset$.

  \textbf{(3)} By the proof of Lemma~\ref{lem:shape}, a run of $B = A_1 + A_2$ from $(q_s, \nu)$ on a
  nonempty $w$ has the form $(q_s, \nu), (q_1, \nu_1), \ldots,
  (q_n, \nu_n)$ with $q_1, \ldots, q_n \in Q'_i$ for a single $i$; its
  first step uses a copy of a starting transition of $A_i$, with the same
  guard, written and cleared registers, and its later steps use
  transitions of $\Delta'_i$. The runs of $A_i$ from $(q_0^i, \nu)$ have
  the same form, so the sequence above is a run of $B$ if and only if
  $(q_0^i, \nu), (q_1, \nu_1), \ldots, (q_n, \nu_n)$ is a run of $A_i$,
  and one is accepting if and only if the other is, since
  $F \cap Q'_i = F_i \cap Q'_i$. On $\epsilon$, $B$ accepts from
  $(q_s, \nu)$ if and only if $q_0^i \in F_i$ for some $i$, with the
  result $\nu$, in $B$ and in $A_i$. For $\nu = \emptyset$, this gives the
  claims on accepted words and results.

  \textbf{(4)(a)} Let $B = A^{\otimes+}$, which is entry-free
  (Lemma~\ref{lem:shape}). We call the steps of a run of
  $B$ read in $\Delta$ \emph{plain}, and the others \emph{loop steps}.
  The runs of $A$ are the runs of $B$ whose steps are all plain. Relative
  to $T = \emptyset$, with $A_1 = A$ and $A_2 = B$, which have the
  registers $X$, the remembered registers are $R = \emptyset$, so a
  valuation represents $(\nu_1, \eta)$ if and only if it is $\eta$; and
  every transition of $B$ is its own check.

  \emph{First steps.} Every accepting run of $B$ on a nonempty data-word
  can be read with a plain first step. Indeed, if the first step is a
  loop step, it leaves $q_0$, with the valuation $\emptyset$, along
  $\mathsf{restart}_\emptyset(\tst, q_0)$ or
  $\mathsf{sync}_\emptyset(\tnd, \tst)$; by Lemma~\ref{lem:sync-step}(2),
  respectively~(4), $\tst$ is enabled at $(a_1, \emptyset)$ and leads from
  $(q_0, \emptyset)$ to the same configuration.

  \emph{Decomposition.} Let $r$ be an accepting run of $B$ on $w_p$. If
  $n = 0$, then $q_0 \in F$, so $A$ accepts $w_p$, and $k = 1$. Otherwise,
  let the first step of $r$ be plain, and let $j$ be the number of its
  loop steps; we proceed by induction on $j$. If $j = 0$, $r$ is an
  accepting run of $A$, and $k = 1$. If $j > 0$, let $r[c-1..c]$ be the
  first loop step, so that $c \geq 2$. By Lemma~\ref{lem:crossing},
  $A$ accepts $w_1$, and $(q_0, \emptyset), (q_c, \nu_c), \ldots,
  (q_n, \nu_n)$ is an accepting run of $B$ on $w_2 = w_p[c..n]$, with a
  plain first step and $j - 1$ loop steps; and as in~(2),
  $p = p_1 \otimes p'$ with $w_{p_1} = w_1$ and $w_{p'} = w_2$. By the
  induction hypothesis, $p' = p_2 \otimes \cdots \otimes p_k$, and so
  $p = p_1 \otimes \cdots \otimes p_k$ by Lemma~\ref{lem:assoc}.

  \emph{Composition.} By induction on $k$. For $k = 1$, an accepting run
  of $A$ is one of $B$. For $k > 1$, $p = p_1 \otimes p'$ with
  $p' = p_2 \otimes \cdots \otimes p_k$ by Lemma~\ref{lem:assoc}, and
  $B$ accepts $w_{p'}$ by the induction hypothesis. If $p_1$ or $p'$ is
  empty, then $p$ is the other one. Otherwise, let $\rho$ be an accepting
  run of $A$ on $w_{p_1}$, and let $r'$ be an accepting run of $B$ on
  $w_{p'}$ with a plain first step, along a starting transition $\tst$.
  As in~(2), Lemma~\ref{lem:crossing} turns $\rho$ and $r'$ into an
  accepting run of $B$ on $w_p$, along $\mathsf{restart}_\emptyset(\tst, f)$
  if $p_1 \otimes p'$ juxtaposes, and along
  $\mathsf{sync}_\emptyset(\tnd, \tst)$ for the last transition $\tnd$ of
  $\rho$ if it merges.

  \textbf{(4)(b)} The unit $U_\otimes$ accepts $w_p$ if and only if $p$ is
  a unit path. By~(3) (all automata of the unfolding are entry-free, by
  Lemma~\ref{lem:shape}), $U_\otimes + C$ accepts $w_p$ if and only if
  $U_\otimes$ or $C$ does; and by~(2), $A \otimes_\emptyset C$ accepts
  $w_p$ if and only if $p = p_1 \otimes p'$ with $A$ accepting $w_{p_1}$
  and $C$ accepting $w_{p'}$. By induction on $j$ and on $n$, with
  Lemma~\ref{lem:assoc}, this proves~(b) for $m < \infty$, and reduces the
  case $m = \infty$ to $A^{0..\infty}_\otimes = U_\otimes + A^{\otimes+}$.
  By~(a), it accepts $w_p$ if and only if $p$ is a unit path or
  $p = p_1 \otimes \cdots \otimes p_k$ with $k \geq 1$ and $A$ accepting
  every $w_{p_i}$. For $k \geq 1$, these paths are the paths
  $p_1 \otimes \cdots \otimes p_k \otimes u$ for unit paths $u$, by the
  units of Appendix~\ref{app:assoc}: for ${\otimes} = {\co}$, $p_k$ ends
  with a node, and $p_k \co \pth{n}$ is defined if and only if $n$ is
  this node, and is then $p_k$.

  \textbf{(5)} Let $B = A\langle\theta\rangle$. By the proof of
  Lemma~\ref{lem:shape}, $B$ adds to $A$ only transitions into $\hat f$.
  It accepts $\epsilon$ if and only if $q_0 \in F$ and
  $\emptyset \models \theta$, that is, if and only if $A$ accepts
  $\epsilon$, with the result $\emptyset$, and $\emptyset \models \theta$.
  Let $w$ be nonempty. An accepting run of $B$ on $w$ does not end in
  $q_0$, since $A$ is entry-free and the transitions of $\hat\Delta$
  enter $\hat f$, so it ends in $\hat f$; since no
  transition leaves $\hat f$, it is a run
  $(q_0, \nu_0), \ldots, (q_{n-1}, \nu_{n-1})$ of $A$ followed by a step
  along a transition of $\hat\Delta$. This step is possible if and only if
  $A$ can move from $(q_{n-1}, \nu_{n-1})$ to some $(f, \nu_n)$ with
  $f \in F$ along a transition $q_{n-1} \tr{\varphi}{W, C} f$ with
  $(a_n, \nu_{n-1}) \models \theta_{W, C}$, which, by
  Lemma~\ref{lem:pre-update}, holds if and only if
  $\nu_n = \nu_{n-1}[W, C, a_n] \models \theta$; and then both steps lead
  to the valuation $\nu_n$.
\end{proof}

\subsection{Proof of Theorem~\ref{thm:translation}}
\label{app:proof-translation}

\begin{proof}[Proof of Theorem~\ref{thm:translation}]
  Let $\pi$ be a pattern of a language
  $\mathcal{L} \in \{\gqld, \gqlpat, \gqlsym\}$, and let $\otimes$ be the
  concatenation of $\mathcal{L}$. By the convention of
  Section~\ref{sec:capture}, $\pi$ satisfies conditions~(i) and~(ii),
  that is, it is in normal form (Definition~\ref{def:normal-form}). We let
  $A_\alpha$ be the automata of Appendix~\ref{app:constructions} for atoms
  $\alpha$,
  and
  \begin{gather*}
    A_{\pi_1 \otimes \pi_2} = A_{\pi_1} \otimes A_{\pi_2}, \qquad
    A_{\pi_1 + \pi_2} = A_{\pi_1} + A_{\pi_2}, \\
    A_{\sigma^{n..m}} = (A_\sigma)^{n..m}_\otimes, \qquad
    A_{\sigma\langle\theta\rangle} = A_\sigma\langle\theta\rangle,
  \end{gather*}
  using the constructions of Definitions~\ref{def:concat-aut},
  \ref{def:union-aut}, \ref{def:repetition-aut}
  and~\ref{def:filter-aut}. By Lemma~\ref{lem:shared}(0), every
  subpattern of $\pi$ is in normal form. We show by induction on $\pi$ that
  \begin{enumerate}[label=(R\arabic*)]
    \item the registers of $A_\pi$ are $\vars(\pi)$;
    \item $A_\pi$ has at most $2|\pi|$ states;
    \item $\fv(\pi) \subseteq \Trace(A_\pi)$;
    \item $A_\pi$ captures $\pi$;
    \item $A_\pi$ is entry-free.
  \end{enumerate}
  Condition~(R5) makes the constructions applicable. Throughout, fix an
  edge/node-data graph $G$, and recall that every match $(p, \mu)$ of a
  pattern satisfies $\dom(\mu) = \fv$ of the pattern
  (Section~\ref{sec:semantics}). For an assignment $\mu$, let $\nu_\mu$ be
  the valuation with domain $\dom(\mu)$ that stores $\mu$, namely
  $\nu_\mu(x) = (\mu(x), \lambda(\mu(x)))$. Since the id of $\nu_\mu(x)$
  is the object $\mu(x)$, two assignments $\mu_1$ and $\mu_2$ satisfy
  $\nu_{\mu_1} \sim \nu_{\mu_2}$ if and only if $\mu_1 \sim \mu_2$, and
  then $\nu_{\mu_1} \bowtie \nu_{\mu_2} = \nu_{\mu_1 \bowtie \mu_2}$. A
  valuation $\nu$ stores an assignment $\mu$ with $\dom(\mu) = \fv(\pi)$ if
  and only if $\nu|_{\fv(\pi)} = \nu_\mu$. Hence~(R4) says that for every
  path $p \in \Paths(G)$,
  \begin{equation}
    \label{eq:capture}\tag{Capture}
    \{\nu|_{\fv(\pi)} \mid \nu \text{ is the result of an accepting run
    of } A_\pi \text{ on } w_p\} = \{\nu_\mu \mid (p, \mu) \in \sem{\pi}\},
  \end{equation}
  where the inclusion~$\supseteq$ is completeness, and $\subseteq$ is
  soundness. The results themselves may be defined on more registers than
  $\fv(\pi)$, such as those of local variables, so we show, for each
  operator, that the projection $\nu \mapsto \nu|_{\fv(\pi)}$ of the
  results commutes with it.

  \emph{States, registers, traces.} For atoms, (R1), (R3) and~(R5) hold by
  Lemma~\ref{lem:shape}, and so does~(R2): $A_\alpha$ has $2$ states and
  $|\alpha| = 1$, or $4$ states and $|\alpha| = 3$ for the edge-atoms of
  \gqlpat. For the operators, they follow from
  Lemma~\ref{lem:shape} and the induction hypothesis, with
  $|Q_i| \leq 2|\pi_i|$ and $|Q| \leq 2|\sigma|$ for the automata of the
  subpatterns. The registers are the union of those of the operands, that
  is, $\vars(\pi)$; for a filtering, $\vars(\theta) \subseteq \fv(\sigma)
  \subseteq \vars(\sigma)$ by condition~(i), which also makes $\theta$ a
  guard over the registers of $A_\sigma$. A concatenation and a union have
  $|Q_1| + |Q_2| - 1 < 2|\pi_1| + 2|\pi_2| + 2 = 2|\pi|$ states, a
  filtering $|Q| + 1 < 2|\pi|$, and a repetition at most
  $m(2|\sigma| + 1) + 2 \leq 2(m(|\sigma| + 1) + 1) = 2|\pi|$ if
  $m < \infty$, and at most $2(n + 1)|\sigma| + 1 < 2|\pi|$ if
  $m = \infty$. For~(R3), let $\pi = \pi_1 \otimes \pi_2$, let
  $A_i = A_{\pi_i}$, with registers $X_i = \vars(\pi_i)$, and let
  $T = \Trace(A_1) \cap \Trace(A_2)$. By Lemma~\ref{lem:shared}(2)
  and~(R3), $X_1 \cap X_2 \subseteq \fv(\pi_1) \cap \fv(\pi_2) \subseteq
  T$; as $T \subseteq X_1 \cap X_2$, we get
  \begin{equation}
    \label{eq:shared}\tag{Shared}
    X_1 \cap X_2 = T = \fv(\pi_1) \cap \fv(\pi_2),
  \end{equation}
  so $\Trace(A_\pi) \supseteq \Trace(A_1) \cup \Trace(A_2) \supseteq
  \fv(\pi)$. For a union, $\fv(\pi) = \fv(\pi_1) = \fv(\pi_2)$ by
  well-formedness, which is in $\Trace(A_{\pi_1}) \cap \Trace(A_{\pi_2})$;
  for a filtering, $\fv(\pi) = \fv(\sigma) \subseteq \Trace(A_\sigma)$;
  and a repetition has no free variables.

  \emph{Capturing atoms.} By Lemma~\ref{lem:closure}(1).

  \emph{Capturing concatenations.} Let $\pi = \pi_1 \otimes \pi_2$, with
  $A_i$ and $T$ as above, and let $p \in \Paths(G)$. By
  Lemma~\ref{lem:closure}(2) and~\eqref{eq:shared}, the results of
  the accepting runs of $A_\pi$ on $w_p$ are the joins
  $\nu_1 \bowtie \nu_2$ of compatible results $\nu_i$ of accepting runs of
  $A_i$ on $w_{p_i}$, for the decompositions $p = p_1 \otimes p_2$.

  For such results, by~(R4) for $\pi_i$, $\nu_i|_{\fv(\pi_i)} =
  \nu_{\mu_i}$ for some $(p_i, \mu_i) \in \sem{\pi_i}$.
  By~\eqref{eq:shared}, $\nu_1$ and $\nu_2$ are defined on
  $T = \fv(\pi_1) \cap \fv(\pi_2)$, and their domains meet only in $T$;
  so $\nu_1 \sim \nu_2$ if and only if $\mu_1 \sim \mu_2$, and then
  $(\nu_1 \bowtie \nu_2)|_{\fv(\pi)} = \nu_{\mu_1} \bowtie \nu_{\mu_2} =
  \nu_{\mu_1 \bowtie \mu_2}$, since $\fv(\pi) = \fv(\pi_1) \cup
  \fv(\pi_2)$. Compatibility and this projection depend only on
  $\nu_{\mu_1}$ and $\nu_{\mu_2}$, so~\eqref{eq:capture} for $\pi_1$ and
  $\pi_2$ and the semantics of $\otimes$ give~\eqref{eq:capture} for
  $\pi$.

  \emph{Capturing unions.} Let $\pi = \pi_1 + \pi_2$. By
  Lemma~\ref{lem:closure}(3), the results of the accepting runs of
  $A_\pi$ on $w_p$ are those of $A_{\pi_1}$ and of $A_{\pi_2}$. Since the
  three patterns have the same free variables, the left-hand side
  of~\eqref{eq:capture} for $\pi$ is the union of those for $\pi_1$ and
  $\pi_2$, and so is the right-hand side, since
  $\sem{\pi} = \sem{\pi_1} \cup \sem{\pi_2}$.

  \emph{Capturing repetitions.} Let $\pi = \sigma^{n..m}$. By~(R4) for
  $\sigma$, $A_\sigma$ accepts $w_{p'}$ if and only if $p'$ matches
  $\sigma$; if $\pi$ is a \gqlpat pattern, every such $p'$ ends with a node,
  by Lemma~\ref{lem:bound}\ref{it:bound-gql}. Hence, by
  Lemma~\ref{lem:closure}(4)(b), $A_\pi$ accepts $w_p$ if and only if
  $p = p_1 \otimes \cdots \otimes p_k \otimes u$ for some
  $n \leq k \leq m$, a unit path $u$, and paths $p_i$ that match
  $\sigma$. By the definition of $\semo{\sigma}{k}$ and
  Lemma~\ref{lem:assoc}, these are exactly the paths $p$ with
  $(p, \mue) \in \sem{\pi}$. Since $\fv(\pi) = \emptyset$ and every match
  of $\pi$ has the assignment $\mue$, both sides of~\eqref{eq:capture} are
  $\{\emptyset\}$ if $A_\pi$ accepts $w_p$, and empty otherwise. The
  projection forgets the registers of the last iteration, which the
  results keep.

  \emph{Capturing filterings.} Let $\pi = \sigma\langle\theta\rangle$. By
  Lemma~\ref{lem:closure}(5), the results of the
  accepting runs of $A_\pi$ on $w_p$ are the results $\nu$ of the
  accepting runs of $A_\sigma$ on $w_p$ with $\nu \models \theta$. For
  such a result $\nu$, by~(R4) for $\sigma$, $\nu|_{\fv(\sigma)} = \nu_\mu$
  for a match $(p, \mu) \in \sem{\sigma}$, so $\nu$ stores $\mu$. By
  condition~(i) of the normal form, $\vars(\theta) \subseteq \fv(\sigma) =
  \dom(\mu)$, so $\nu \models \theta$ if and only if
  $G, \mu \models \theta$, by Lemma~\ref{lem:pre-update}. Hence, since
  $\fv(\pi) = \fv(\sigma)$, the left-hand side of~\eqref{eq:capture} for
  $\pi$ consists of the valuations $\nu_\mu$ of the matches
  $(p, \mu) \in \sem{\sigma}$ with $G, \mu \models \theta$, which are the
  matches of $\pi$.
\end{proof}

\section{Proofs for Section~\ref{sec:memory}}
\label{app:memory}

This appendix proves the results of Section~\ref{sec:memory}.

The appendices use the following notation for the partial
isomorphisms of Definition~\ref{def:partial-iso}.

\begin{definition}
  \label{def:iso}
  For finite sets $F \subseteq S \subseteq D$, $\Iso_F(S)$ is the set of
  partial isomorphisms $h$ on $S$ such that $h(d) = d$ for every
  $d \in F$.
\end{definition}

A partial isomorphism $h$ acts on a valuation $\nu$ by applying $h$ to
the values it stores: $h(\nu)$ has the domain of $\nu$, and maps every
register $r$ with $\nu(r) = (o, d)$ to $(o, h(d))$.

\subsection{Runs Are Invariant under Partial Isomorphisms}
\label{app:invariance}

This subsection proves Theorem~\ref{thm:memory}. A run that has not
stored a value cannot tell whether the rest of the word is reassigned
by a partial isomorphism that fixes the stored values
(Lemma~\ref{lem:invariance-sra}). The same lemma shows that the set of
data-words that an \sra accepts is a property
(Corollary~\ref{cor:sra-property}).

\begin{lemma}
  \label{lem:invariance-sra}
  For every \sra $A$, every run $(q'_0, \nu'_0), \ldots, (q'_n, \nu'_n)$
  of $A$ on a data-word $y$ from $(q'_0, \nu'_0)$, and every partial
  isomorphism $h$ on a finite set
  $S \supseteq \mathsf{val}(\nu'_0) \cup \mathsf{val}(y)$, the word
  $h(y)$ is a data-word, and the sequence
  $(q'_0, h(\nu'_0)), \ldots, (q'_n, h(\nu'_n))$ is a run of $A$ on
  $h(y)$ from $(q'_0, h(\nu'_0))$.
\end{lemma}

\begin{proof}
  Let $X$ be the set of registers of $A$. We first show that for every
  guard $\varphi$ over $X$, letter $a$ and valuation $\nu$ with
  $\{a.\mathsf{value}\} \cup \mathsf{val}(\nu) \subseteq S$,
  \[
    (a, \nu) \models \varphi \iff (h(a), h(\nu)) \models \varphi .
  \]
  Under $(a, \nu)$, the symbol $\cur$ refers to the letter $a$, and a
  register $r \in \dom(\nu)$ to the pair $\nu(r)$; under
  $(h(a), h(\nu))$, they refer to $h(a)$ and $h(\nu)(r)$, which have the
  same ids, and the same values up to $h$. A register refers to something
  under one of them if and only if it does under the other. We proceed by
  induction on $\varphi$; the cases $\top$, $\neg$, $\land$ and $\lor$ are
  immediate. An atom that mentions a register outside
  $\dom(\nu) = \dom(h(\nu))$ is false on both sides. An atom
  $r.\mathsf{type} = \tau$ has the same truth value on both sides, since
  it depends only on the id that $r$ refers to and, for $r = \cur$, on the
  first component of the letter, and $h$ keeps both. An atom
  $r.\mathsf{id} = r'.\mathsf{id}$ has the same truth value on both sides,
  since $h$ keeps ids. An atom $R(r_1.\mathsf{value}, \ldots,
  r_k.\mathsf{value})$ holds under $(h(a), h(\nu))$ if and only if
  $(h(d_1), \ldots, h(d_k)) \in R$, where $d_i \in S$ is the value that
  $r_i$ refers to under $(a, \nu)$; since $h$ is a partial isomorphism on
  $S$, this is the case if and only if $(d_1, \ldots, d_k) \in R$, that
  is, if and only if the atom holds under $(a, \nu)$.

  Next, for all disjoint $W, C \subseteq X$, every letter $a$ and every
  valuation $\nu$ as above, $h(\nu)[W, C, h(a)] = h(\nu[W, C, a])$: for
  $r \in W$, both sides map $r$ to $(a.\mathsf{id}, h(a.\mathsf{value}))$;
  for $r \in C$, both sides are undefined on $r$; and otherwise both sides
  are defined on $r$ if and only if $r \in \dom(\nu)$, and then map $r$ to
  $h(\nu)(r)$.

  Now let $y = \gamma_1 \cdots \gamma_n$. The word $h(y)$ is a data-word:
  $h$ keeps the ids, and two letters of $y$ with the same id have the same
  value, which $h$ maps to the same value. By induction on $i$,
  $\mathsf{val}(\nu'_i) \subseteq S$ for every $0 \leq i \leq n$: for
  $i = 0$ by assumption, and for $i \geq 1$, the valuation $\nu'_i$ stores
  only pairs stored by $\nu'_{i-1}$ and the pair of $\gamma_i$, whose value
  is in $\mathsf{val}(y) \subseteq S$. For $1 \leq i \leq n$, let
  $q'_{i-1} \tr{\varphi}{W, C} q'_i$ be a transition such that
  $(\gamma_i, \nu'_{i-1}) \models \varphi$ and
  $\nu'_i = \nu'_{i-1}[W, C, \gamma_i]$. By the two facts above,
  $(h(\gamma_i), h(\nu'_{i-1})) \models \varphi$ and
  $h(\nu'_i) = h(\nu'_{i-1})[W, C, h(\gamma_i)]$, so the same transition
  leads from $(q'_{i-1}, h(\nu'_{i-1}))$ to $(q'_i, h(\nu'_i))$ while
  reading $h(\gamma_i)$.
\end{proof}

\begin{corollary}
  \label{cor:sra-property}
  For every \sra $A$, the set of data-words that $A$ accepts is a
  property.
\end{corollary}

\begin{proof}
  Let $A$ accept $w = a_1 \cdots a_n$, and let $w' = a'_1 \cdots a'_n$
  be $\cC$-equivalent to $w$. Let $h$ map $a_i.\mathsf{value}$ to
  $a'_i.\mathsf{value}$ for $1 \leq i \leq n$. Since $\cC$ contains
  equality, $a_i.\mathsf{value} = a_j.\mathsf{value}$ if and only if
  $a'_i.\mathsf{value} = a'_j.\mathsf{value}$; so $h$ is well defined and
  injective. For $R \in \cC$ of arity $k$ and positions
  $i_1, \ldots, i_k$, the values of $w$ at these positions form a tuple of
  $R$ if and only if those of $w'$ do; so $h$ is a partial isomorphism on
  $\mathsf{val}(w)$. The words $w$ and $w'$ have the same node or traversed
  edge at every position, so $h(w) = w'$. Let $(q_0, \nu_0), \ldots, (q_n, \nu_n)$ be an accepting
  run of $A$ on $w$, where $\nu_0 = \emptyset$. By
  Lemma~\ref{lem:invariance-sra} with $S = \mathsf{val}(w)$,
  $(q_0, h(\nu_0)), \ldots, (q_n, h(\nu_n))$ is a run of $A$ on $w'$ from
  $(q_0, \emptyset)$, which is accepting since it ends in $q_n$. So $A$
  accepts $w'$.
\end{proof}

For data-words $x, y$ and a value $g \in \mathsf{val}(x)$, let
$F = \mathsf{val}(x) \setminus \{g\}$. A \emph{$g$-reassignment} for
$(x, y)$ is a map $h \in \Iso_F(F \cup \mathsf{val}(y))$ such that
$x\, h(y)$ is a data-word. By Definition~\ref{def:memory}, for a
property $P$ with $xy \in P$, the value $g$ is pinned by $y$ in $x$ for
$P$ if and only if $x\, h(y) \notin P$ for some $g$-reassignment $h$.

\begin{proof}[Proof of Theorem~\ref{thm:memory}]
  Let $x = \gamma_1 \cdots \gamma_n$ and
  $y = \gamma_{n+1} \cdots \gamma_{n+m}$, and let
  $(q_0, \nu_0), \ldots, (q_{n+m}, \nu_{n+m})$ be the accepting run of
  $A$ on $xy$, so that $\nu_0 = \emptyset$ and $(q_n, \nu_n) = (q, \nu)$.
  Since $A$ accepts $xy$, $xy \in P$. We show that the stored
  values come from $x$ (Claim~1), and that a value of $x$ that is not
  stored is not pinned (Claim~2); then we bound the memory.

  \emph{Claim~1. For every $0 \leq i \leq n$,
  $\mathsf{val}(\nu_i) \subseteq \mathsf{val}(\gamma_1 \cdots \gamma_i)$.}
  By induction on $i$. For $i = 0$, $\nu_0 = \emptyset$. For
  $i \geq 1$, $\nu_i = \nu_{i-1}[W, C, \gamma_i]$ for some $W$ and $C$, so
  $\nu_i$ stores only pairs stored by $\nu_{i-1}$, whose values are in
  $\mathsf{val}(\gamma_1 \cdots \gamma_{i-1})$ by the induction
  hypothesis, and the pair of $\gamma_i$. In particular,
  $\mathsf{val}(\nu) \subseteq \mathsf{val}(x)$.

  \emph{Claim~2. Let $g \in \mathsf{val}(x) \setminus \mathsf{val}(\nu)$,
  and let $h$ be a $g$-reassignment for $(x, y)$. Then
  $x\, h(y) \in P$.} Let $F = \mathsf{val}(x) \setminus \{g\}$.
  By Claim~1, $\mathsf{val}(\nu) \subseteq F$, so $h$ fixes the values of
  $\nu$, that is, $h(\nu) = \nu$, and the domain $F \cup \mathsf{val}(y)$
  of $h$ contains $\mathsf{val}(\nu) \cup \mathsf{val}(y)$. The sequence
  $(q_n, \nu_n), \ldots, (q_{n+m}, \nu_{n+m})$ is a run of $A$ on $y$
  from $(q, \nu)$. By Lemma~\ref{lem:invariance-sra}, $h(y)$ is a
  data-word and $(q_n, h(\nu_n)), \ldots, (q_{n+m}, h(\nu_{n+m}))$ is a
  run of $A$ on $h(y)$ from $(q, h(\nu)) = (q, \nu)$, which ends in the
  accepting state $q_{n+m}$. Preceded by
  $(q_0, \nu_0), \ldots, (q_{n-1}, \nu_{n-1})$, which reads $x$ and leads
  to $(q, \nu)$, it is an accepting run of $A$ on $x\, h(y)$, which is a
  data-word since $h$ is a $g$-reassignment. So $A$ accepts
  $x\, h(y)$, that is, $x\, h(y) \in P$.

  \emph{Conclusion.} By Claim~2, no value of
  $\mathsf{val}(x) \setminus \mathsf{val}(\nu)$ is pinned by $y$ in $x$,
  so $\mathrm{Pin}_P(x, y) \subseteq \mathsf{val}(\nu)$; and
  $\mathsf{val}(\nu) \subseteq \mathsf{val}(x)$ by Claim~1.

  \emph{The memory bound.} Let $xy \in P$. Then $A$ has an
  accepting run on $xy$; let $(q, \nu)$ be its configuration after
  reading $x$. By the above,
  $|\mathrm{Pin}_P(x, y)| \leq |\mathsf{val}(\nu)| \leq
  |\dom(\nu)| \leq |X|$. Taking the supremum over all such $x$ and $y$,
  $\mathrm{mem}(P) \leq |X|$.
\end{proof}

\subsection{From Automata to Patterns and Properties}
\label{app:memory-patterns}

The automaton of a pattern is constrained only on data-words of
paths, since every word of $P_\pi$ is one. We therefore compare
automata and properties only on these words.

\begin{definition}
  \label{def:recognize}
  An \sra $A$ \emph{recognizes} a property $P$ if, for every path $p$ in
  every edge/node-data graph, $A$ accepts $w_p$ if and only if
  $w_p \in P$.
\end{definition}

\begin{lemma}
  \label{lem:capture-recognize}
  Let $\pi$ be a pattern of \gqld, \gqlpat or \gqlsym, and let $A$ be an
  \sra that captures $\pi$. Then $P_\pi$ is a property, and $A$
  recognizes $P_\pi$.
\end{lemma}

\begin{proof}
  By completeness and soundness (Definition~\ref{def:capture}), a path
  $p$ in a graph $G$ matches $\pi$ in $G$ if and only if $A$ accepts
  $w_p$. Since $P_\pi$ consists of the data-words of such paths, $A$
  recognizes $P_\pi$. Let $w_p \in P_\pi$, where
  $p = \pth{o_1, \ldots, o_n}$ matches $\pi$ in $G$, and let $w'$ be
  $\cC$-equivalent to $w_p$. Since $w'$ has the same node or traversed edge
  as $w_p$ at every position, $w' = (o_1, d_1) \cdots (o_n, d_n)$, and
  since $w'$ is a data-word, giving the object of every $o_i$ the value
  $d_i$ yields a graph in which $p$ is a path with the data-word $w'$.
  Since $A$ accepts $w_p$, it accepts $w'$ by
  Corollary~\ref{cor:sra-property}, so $w' \in P_\pi$.
\end{proof}

\begin{lemma}
  \label{lem:same-pins}
  Let $P$ and $P'$ be properties that contain the same data-words of
  paths, and let $x, y$ be data-words such that $xy \in P$ is the
  data-word of a path. Then $\mathrm{Pin}_P(x, y) = \mathrm{Pin}_{P'}(x, y)$.
\end{lemma}

\begin{proof}
  Let $xy = w_p$ for a path $p$ in a graph $G$; then $xy \in P'$. Let
  $g \in \mathsf{val}(x)$, and let $h$ be a $g$-reassignment for
  $(x, y)$. Replacing the value $d$ of every object that occurs in $y$
  by $h(d)$ yields a graph in which $p$ is a path with the data-word
  $x\, h(y)$: a letter of $x$ whose object occurs in $y$ keeps its value
  $d$, since $x\, h(y)$ is a data-word and so $h(d) = d$. Hence
  $x\, h(y) \in P$ if and only if $x\, h(y) \in P'$, and $g$ is pinned
  for $P$ if and only if it is pinned for $P'$.
\end{proof}

\begin{lemma}
  \label{lem:mem-property}
  For every property $P$ whose words are data-words of paths and every
  \sra $A$ with registers $X$ that recognizes $P$,
  $\mathrm{mem}(P) \leq |X|$. Consequently, if $\mathrm{mem}(P) = \infty$,
  then no \sra recognizes $P$, and no pattern of \gqld, \gqlpat or \gqlsym
  expresses $P$.
\end{lemma}

\begin{proof}
  The set $P'$ of data-words that $A$ accepts is a property by
  Corollary~\ref{cor:sra-property}, and contains the same data-words of
  paths as $P$. For $xy \in P$, Lemma~\ref{lem:same-pins} and
  Theorem~\ref{thm:memory} give
  $|\mathrm{Pin}_P(x, y)| = |\mathrm{Pin}_{P'}(x, y)| \leq |X|$; so
  $\mathrm{mem}(P) \leq |X|$. Let $\mathrm{mem}(P) = \infty$. Then no
  \sra recognizes $P$. If a pattern $\pi$ expressed $P$, then a pattern
  $\pi'$ in normal form with the same semantics on every graph
  (Proposition~\ref{prop:normalization}) would satisfy $P_{\pi'} = P$,
  and $A_{\pi'}$ would recognize $P$, by Theorem~\ref{thm:translation}
  and Lemma~\ref{lem:capture-recognize}.
\end{proof}

\begin{proof}[Proof of Corollary~\ref{cor:memory-vars}]
  Let $\pi$ be a pattern of \gqld, \gqlpat or \gqlsym, in normal form as
  everywhere from Section~\ref{sec:capture} on. By
  Theorem~\ref{thm:translation} and Lemma~\ref{lem:capture-recognize},
  $A_\pi$, whose registers are $\vars(\pi)$, recognizes the property
  $P_\pi$, whose words are data-words of paths; so
  $\mathrm{mem}(P_\pi) \leq |\vars(\pi)|$ by
  Lemma~\ref{lem:mem-property}. The rest of the corollary is proved in
  Appendix~\ref{app:infinite-memory}.
\end{proof}

\subsection{Properties of Infinite Memory}
\label{app:infinite-memory}

This subsection proves that the three properties of
Corollary~\ref{cor:memory-vars} have infinite memory. In all three, a
path is split in the middle, and a reassignment by the values $a_i$ of
Section~\ref{sec:memory} moves one value of the second half and breaks
the property; so every value of the first half is pinned.

\begin{proof}[Proof of Corollary~\ref{cor:memory-vars} for pairwise distinct values]
  Let $m \geq 1$ and $M = 3m + 1$. Let $G$ be the graph with
  distinct nodes $n_1, \ldots, n_{2m}$ and distinct edges
  $e_1, \ldots, e_{2m-1}$ with $\src(e_j) = n_j$ and
  $\tgt(e_j) = n_{j+1}$, and values $\lambda(n_i) = a_{3i}$,
  $\lambda(n_{m+i}) = a_{3i+1}$ for $1 \leq i \leq m$, and
  $\lambda(e_j) = a_0$. Let
  $p = \pth{n_1, \fw{e_1}, n_2, \ldots, \fw{e_{2m-1}}, n_{2m}}$, and split
  $w_p = xy$ after the letter of $n_m$:
  \begin{gather*}
    x = (n_1, a_3)(\fw{e_1}, a_0)(n_2, a_6) \cdots
        (\fw{e_{m-1}}, a_0)(n_m, a_{3m}), \\
    y = (\fw{e_m}, a_0)(n_{m+1}, a_4) \cdots
        (\fw{e_{2m-1}}, a_0)(n_{2m}, a_{3m+1}).
  \end{gather*}
  The path $p$ starts and ends with a node, and the values of its nodes
  are pairwise distinct; hence $xy \in P$ for the property $P$ of having
  distinct node values. We show that each value $a_{3i}$,
  $1 \leq i \leq m$, is pinned by $y$ in $x$. Let
  $F = \mathsf{val}(x) \setminus \{a_{3i}\}$ and
  $S = F \cup \mathsf{val}(y)$, and let $h_i$ map $a_{3i+1}$ to
  $a_{3i}$ and fix the other values of $S$. On the indices, $h_i$ maps
  $3i + 1$ to $3i$ and fixes the other indices of $S$, which are $0$,
  $3j$ and $3j + 1$ for $j \neq i$. The indices of $S$ next to $3i + 1$
  are $3i - 2$ or $0$ below and $3i + 3$ above, if any, so $h_i$
  preserves the order of the indices, and $h_i \in \Iso_F(S)$ by the
  choice of the $a_i$. The word $x\, h_i(y)$ is the data-word of $p$ in
  the graph obtained from $G$ by giving $n_{m+i}$ the value $a_{3i}$, so
  $h_i$ is an $a_{3i}$-reassignment for $(x, y)$. In this graph, the
  nodes $n_i$ and $n_{m+i}$ both have the value $a_{3i}$, so
  $x\, h_i(y) \notin P$. Hence
  $|\mathrm{Pin}_{P}(x, y)| \geq m$, for every $m$.

  For the property $P$ of having distinct edge values, swap the roles
  of nodes and edges: let $G$ have distinct nodes $n_1, \ldots, n_{2m+1}$
  with the value $a_0$ and distinct edges $e_1, \ldots, e_{2m}$ from
  $n_j$ to $n_{j+1}$ with $\lambda(e_i) = a_{3i}$ and
  $\lambda(e_{m+i}) = a_{3i+1}$, and split after the letter of
  $\fw{e_m}$. The set $S$ is the same as for the nodes, so the same $h_i$
  is an $a_{3i}$-reassignment, and $x\, h_i(y) \notin P$, since $e_i$ and
  $e_{m+i}$ now both have the value $a_{3i}$.

  For both properties, $\mathrm{mem}(P) = \infty$, so the rest
  follows from Lemma~\ref{lem:mem-property}.
\end{proof}

For node values that read the same forward and backward, the witnesses
are the following paths. For $m \geq 1$, let $G_m$ be the graph with
distinct nodes $n_1, \ldots, n_{2m}$, distinct edges
$e_1, \ldots, e_{2m-1}$, $\src(e_j) = n_j$, $\tgt(e_j) = n_{j+1}$,
$\lambda(n_i) = \lambda(n_{2m+1-i}) = a_{3i}$ for $1 \leq i \leq m$ and
$\lambda(e_j) = a_0$. Let
$p^{\mathrm{mir}}_m = \pth{n_1, \fw{e_1}, n_2, \ldots, \fw{e_{2m-1}},
n_{2m}}$, which starts and ends with a node and is \emph{mirrored}:
its node values read the same forward and backward. Split its
data-word in $G_m$ as $xy$ after the letter of $n_m$.

\begin{lemma}
  \label{lem:mirror-pins}
  For every $m \geq 1$ and every property $P$ that contains the
  data-word $xy$ of $p^{\mathrm{mir}}_m$ in $G_m$ and contains the
  data-word of no path that is not mirrored,
  $\{a_{3i} \mid 1 \leq i \leq m\} \subseteq \mathrm{Pin}_P(x, y)$.
\end{lemma}

\begin{proof}
  Let $1 \leq i \leq m$, let $F = \mathsf{val}(x) \setminus \{a_{3i}\}$,
  and let $h_i$ map $a_{3i}$ to $a_{3i-1}$ and fix the other values of
  $F \cup \mathsf{val}(y) = \{a_0, a_3, \ldots, a_{3m}\}$. On the
  indices, $h_i$ maps $3i$ to $3i - 1$ and fixes $0$ and $3j$ for
  $j \neq i$; this preserves the order, since the indices next to $3i$
  are $3i - 3$ or $0$ below and $3i + 3$ above, if any. So $h_i$ is in
  $\Iso_F(F \cup \mathsf{val}(y))$ by the choice of the $a_i$, with
  $M = 3m$.
  The word $x\, h_i(y)$ is the data-word of $p^{\mathrm{mir}}_m$ in the
  graph obtained from $G_m$ by giving $n_{2m+1-i}$ the value $a_{3i-1}$,
  so $h_i$ is an $a_{3i}$-reassignment for $(x, y)$; in this graph,
  $n_i$ and $n_{2m+1-i}$ have different values. So $p^{\mathrm{mir}}_m$ is
  not mirrored there, and
  $x\, h_i(y) \notin P$.
\end{proof}

\begin{proof}[Proof of Corollary~\ref{cor:memory-vars} for mirrored node values]
  Let $m \geq 1$. The path $p^{\mathrm{mir}}_m$ is mirrored and starts
  and ends with a node, so its data-word $xy$ in $G_m$ is in $P$. A data-word
  determines the values at the node positions, so $P$ contains the data-word
 of no path that is not mirrored. By
  Lemma~\ref{lem:mirror-pins}, $|\mathrm{Pin}_{P}(x, y)| \geq m$, for
  every $m$. Hence $\mathrm{mem}(P) = \infty$, and the rest follows from
  Lemma~\ref{lem:mem-property}.
\end{proof}

\subsection{Normal Form Is Needed}
\label{app:normal-needed}
Corollary~\ref{cor:memory-vars} can fail for patterns that violate
condition~(ii) of the normal form, which may reuse a variable at every
level of nested repetitions.

\begin{proposition}
  \label{prop:normal-needed}
  There is a \gqlpat pattern $\sigma$ that violates condition~(ii) of the
  normal form and satisfies $\mathrm{mem}(P_\sigma) > |\vars(\sigma)|$.
\end{proposition}

\begin{proof}
For $k \geq 1$, let $\tau = \xrightarrow{} + \xleftarrow{}$ and
\begin{gather*}
  \sigma_1 = ((x) \co \tau \co (y))\langle
  x.\mathsf{value} = y.\mathsf{value}\rangle, \\
  \sigma_{k+1} = ((x) \co \tau \co \sigma_k^{1..1} \co \tau \co
  (y))\langle x.\mathsf{value} = y.\mathsf{value}\rangle .
\end{gather*}
The pattern $\sigma_3$ violates condition~(ii), since $x$ occurs both
inside and outside $\sigma_2^{1..1}$, and $\vars(\sigma_3) = \{x, y\}$.
By induction on $k$, the paths that match $\sigma_k$ are exactly the
mirrored paths with $2k$ node positions: $\sigma_1$ matches the paths
with one edge whose two nodes have the same value, and the merges of $(x)$, $\tau$, a
match of $\sigma_k^{1..1}$, $\tau$ and $(y)$ add one node at each end
of a mirrored path with $2k$ node positions, and the condition compares
these two nodes. So $P_{\sigma_3}$ contains the data-word of
$p^{\mathrm{mir}}_3$ in $G_3$ and, since a data-word determines the
values at the node positions, the data-word of no path that is not
mirrored. It is a property: by Proposition~\ref{prop:normalization},
$\sigma_3$ has the semantics of a pattern in normal form, whose property
is a property by Theorem~\ref{thm:translation} and
Lemma~\ref{lem:capture-recognize}. By Lemma~\ref{lem:mirror-pins} with
$m = 3$, $\mathrm{mem}(P_{\sigma_3}) \geq 3 > 2 = |\vars(\sigma_3)|$.
\end{proof}

Renaming the variables of every level of $\sigma_k$ apart, as in
Proposition~\ref{prop:normalization}, gives a pattern in normal form with
the same matches up to the names of the variables, and with $2k$
variables.

\section{Proofs for Section~\ref{sec:overlap}}
\label{app:overlap}

This appendix proves the results of Section~\ref{sec:overlap}, and
shows that d-RPQs, which do not forget, express exactly the properties
that \sra{}s recognize (Appendix~\ref{sec:drpq}).
Throughout, a letter of a factor
$y$ of a data-word $w$ is \emph{private} if its id occurs in $w$ only at
positions of $y$. If $h$ is a map on values such that $x\, h(y)\, z$ is
a data-word, then $h$ keeps the value of every letter of $y$ that is not
private.
\subsection{Patterns Are Invariant under Comparison-Preserving Reassignments}
\label{app:invariance-patterns}

A pattern depends on the values only through its conditions, only on the
values of the objects of the matched path, and only through the
comparison predicates.

\begin{definition}
  \label{def:preserving}
  Let $G$ and $G'$ be edge/node-data graphs that differ only in their
  values $\lambda$ and $\lambda'$, and let $S \subseteq N \cup E$. Then
  $G'$ \emph{preserves the comparisons} of $G$ on $S$ if the map
  $\lambda(o) \mapsto \lambda'(o)$, for $o \in S$, is well defined and a
  partial isomorphism (Definition~\ref{def:partial-iso}).
\end{definition}

For instance, this holds if $\lambda' = h \circ \lambda$ on $S$ for a
partial isomorphism $h$, and in particular if $G'$ agrees with $G$ on $S$.

\begin{proposition}
  \label{prop:invariance}
  For all edge/node-data graphs $G$ and $G'$ that differ only in their
  values, every path $p$ such that $G'$ preserves the comparisons of $G$
  on the objects of $p$, every pattern $\pi$ of \gqld, \gqlpat or
  \gqlsym and every assignment $\mu$, $(p, \mu) \in \semG{\pi}{G}$ if
  and only if $(p, \mu) \in \semG{\pi}{G'}$.
\end{proposition}

\begin{proof}
  By Proposition~\ref{prop:normalization}, we may assume that $\pi$ is in
  normal form, so that $A_\pi$ captures $\pi$
  (Theorem~\ref{thm:translation}). Let $h$ map $\lambda(o)$ to
  $\lambda'(o)$ for every object $o$ of $p$. By assumption, $h$ is a
  partial isomorphism on $\mathsf{val}(w_p)$, and
  $h(w_p) = w'_p$, the data-word of $p$ in $G'$. By
  Lemma~\ref{lem:invariance-sra}, applied to $h$ and to $h^{-1}$, the
  accepting runs of $A_\pi$ on $w'_p$ are the images under $h$ of its
  accepting runs on $w_p$, and their results are the images $h(\nu)$ of
  the results $\nu$. Such a $\nu$ stores $\mu$ in $G$ if and only if
  $h(\nu)$ stores $\mu$ in $G'$, since $h(\lambda(\mu(x))) =
  \lambda'(\mu(x))$.

  Let $(p, \mu) \in \semG{\pi}{G}$. By completeness, some accepting run
  of $A_\pi$ on $w_p$ has a result $\nu$ that stores $\mu$ in $G$; so
  $h(\nu)$ stores $\mu$ in $G'$, and, by soundness, it stores an
  assignment $\mu'$ with $(p, \mu') \in \semG{\pi}{G'}$. By
  Lemma~\ref{lem:bound}, $\dom(\mu) = \dom(\mu') = \fv(\pi)$, and for
  every $x \in \fv(\pi)$, both $\mu(x)$ and $\mu'(x)$ are the id stored
  in $x$; so $\mu' = \mu$. The converse is symmetric.
\end{proof}

\subsection{Factorizations of Paths}
\label{app:path-factorizations}

\begin{definition}
  \label{def:path-factorization}
  Let $p$ be a path, with positions $1, \ldots, |p|$. A
  \emph{factorization} of $p$ is a sequence $p_0, \ldots, p_r$,
  $r \geq 1$, of nonempty segments of $p$, at intervals of positions
  $I_0, \ldots, I_r$, such that $I_0$ starts at $1$, $I_r$ ends at $|p|$,
  and for $0 \leq t < r$, the interval $I_{t+1}$ starts either at the
  last position $b$ of $I_t$ or right after it. In the first case, the
  \emph{seam} between $p_t$ and $p_{t+1}$ \emph{shares} the element at
  $b$, its \emph{position} is $b$, and its \emph{shape} is $\shp{N}$ or
  $\shp{E}$ if this element is a node or an edge, respectively; it is
  then a \emph{node seam} or an \emph{edge seam}. In the second case, the
  seam places $p_t$ and $p_{t+1}$ \emph{side by side}, its position is
  $b + \frac12$, and its shape is $\epsilon$. For $0 < i \leq j < r$, we
  write $p_{i..j}$ for the segment of $p$ at $I_i \cup \cdots \cup I_j$,
  the path from $p_i$ to $p_j$. If some position lies strictly between
  the position of the seam before $p_i$ and that of the seam after $p_j$,
  then the \emph{inside} of $p_{i..j}$, namely $\mathring{p}_{i..j}$, is
  the segment of $p$ at these positions. We write $\mathring{p}_t$ for
  $\mathring{p}_{t..t}$.
\end{definition}

So $\mathring{p}_{i..j}$ is $p_{i..j}$ without the elements that it shares
with $p_{i-1}$ and $p_{j+1}$.

The positions of the seams do not decrease, and an inside contains
neither $1$ nor $|p|$, which are positions of $p_0$ and $p_r$.
Segments of $p$ are compared by their positions, not as paths, since the
same path may occur at several positions of $p$. A segment
$\seg{p}{a}{b}$ is \emph{contained} in a segment $\seg{p}{c}{d}$ if
$c \leq a$ and $b \leq d$, and \emph{disjoint} from it if $b < c$ or
$d < a$. An object is \emph{private} to a segment $p'$ of $p$ if all its
occurrences in $p$ are at positions of $p'$.

A factorization of a segment of a path extends to the whole path: its
first and its last part absorb whatever lies before and after the
segment.

\begin{lemma}
  \label{lem:extension}
  Let $p'$ be the segment of a path $p$ at an interval $J$ of positions,
  and let $p'_0, \ldots, p'_r$ be a factorization of $p'$, whose
  positions we identify with those of $J$. Let $p_0$ be the segment of
  $p$ at the positions before $J$ and of $p'_0$, let $p_t = p'_t$ for
  $0 < t < r$, and let $p_r$ be the segment at the positions of $p'_r$
  and after $J$. Then $p_0, \ldots, p_r$ is a factorization of $p$ with
  the same seams, and for $0 < i \leq j < r$, the segments $p_{i..j}$
  and $\mathring{p}_{i..j}$ are at the same positions in both. Moreover,
  every segment of $p$ that shares with $p'$ at most its first or its
  last position is disjoint from every inside $\mathring{p}_{i..j}$.
\end{lemma}

\begin{proof}
  Only $I_0$ and $I_r$ change, and they keep their last and their first
  position, respectively; so the seams and their positions are the same,
  and so are the segments $p_{i..j}$ and $\mathring{p}_{i..j}$. An inside
  of the factorization of $p'$ consists of positions of $J$ other than
  its first and last ones, which gives the last claim.
\end{proof}

The iterations of a repetition form a factorization, and the next lemma
says what many or few seams give. It counts the positions of the seams,
not the seams: two seams have the same position when the iterations
between them are single elements, each shared with both of its
neighbours, as $\pth{n}$ in $\pth{n} \co \pth{n} \co \pth{n, \fw{e}, n'}$.
So there may be many more iterations than positions of seams.

\begin{lemma}
  \label{lem:grouping}
  Let ${\otimes} \in \{\cz, \co, \csm\}$, let $k \geq 1$, and let
  $p = r_1 \otimes \cdots \otimes r_\ell$, where the \emph{iterations}
  $r_1, \ldots, r_\ell$ of $p$ are $\ell \geq 1$ nonempty paths. If
  $\ell \geq 2$, then the positions of $r_1, \ldots, r_\ell$ form a
  factorization of $p$; let $d$ be the number of different positions of
  its seams. If $\ell = 1$, let $d = 0$.
  \begin{enumerate}
    \item If $d \geq 3k + 1$, then grouping consecutive iterations gives a
          factorization $p_0, \ldots, p_{k+1}$ of $p$ whose $k + 1$ seams
          are seams between iterations, all of the same shape, and in which
          every $p_s$, $1 \leq s \leq k$, has an inside.
    \item $|p| \leq (d + 1) \max_t |r_t|$.
  \end{enumerate}
\end{lemma}

\begin{proof}
  The first claim holds by induction on $\ell \geq 2$, since
  $p = r_1 \otimes (r_2 \otimes \cdots \otimes r_\ell)$ by
  Lemma~\ref{lem:assoc}, and $\otimes$ either places two nonempty paths
  side by side or shares their boundary element.

  (1) Every seam has one of the three shapes $\epsilon$, $\shp{N}$ and
  $\shp{E}$, so among $3k + 1$ seams at different positions, $k + 1$ have
  the same shape, say
  the seams after $r_{\tau_0}, \ldots, r_{\tau_k}$ with
  $\tau_0 < \cdots < \tau_k$. Let $p_0$ consist of
  $r_1, \ldots, r_{\tau_0}$, let $p_s$ consist of
  $r_{\tau_{s-1}+1}, \ldots, r_{\tau_s}$ for $1 \leq s \leq k$, and let
  $p_{k+1}$ consist of the remaining iterations. Its seams are the chosen
  ones. Every $p_s$ has an inside: between two different positions
  of seams side by side lies a position, and so it does between two
  different positions of nodes, or of traversed edges, since nodes and
  traversed edges alternate along a path.

  (2) By induction on $\ell$; for $\ell = 1$, $p = r_1$. Let
  $\ell \geq 2$. If $\ell \geq 3$ and the seams before and after $r_2$
  have the same position $b$, then both seams share an element, since a
  seam that places two paths side by side has a position that is not an
  integer, and $r_2$ is nonempty. So $r_2 = \pth{o}$ for the element $o$
  at $b$, $r_1 \otimes r_2 = r_1$, and
  $p = r_1 \otimes r_3 \otimes \cdots \otimes r_\ell$, whose seams have
  the same positions; the induction hypothesis applies. Otherwise, the
  seam after $r_1$ has a smaller position than every other seam, and the
  other seams are those of $p' = r_2 \otimes \cdots \otimes r_\ell$. So
  the seams of $p'$ have $d - 1$ positions, and
  $|p| \leq |r_1| + |p'| \leq (d + 1) \max_t |r_t|$ by the induction
  hypothesis.
\end{proof}

\subsection{Long Matches Have Chain Factorizations}
\label{app:chains}

This subsection proves Theorem~\ref{thm:overlap} and
Corollary~\ref{cor:seam-test}. The theorem reassigns the values of a
factor of a data-word. On a path, a value belongs to an object, and
reassigning it changes it at every occurrence of the object. So a segment
of a path can be reassigned on its own only through the objects private
to it.

\begin{definition}
  \label{def:reassignment}
  Let $p_0, \ldots, p_r$ be a factorization of a path $p$ in an
  edge/node-data graph $G$, and let $0 < i \leq j < r$ be such that
  $p_{i..j}$ has an inside. A \emph{reassignment of
  $\mathring{p}_{i..j}$ within $p$ in $G$} is an edge/node-data graph
  $G'$ that differs from $G$ only in the values of objects private to
  $\mathring{p}_{i..j}$, and that preserves the comparisons of $G$ on
  the objects of $p_{i..j}$.
\end{definition}

\begin{definition}
  \label{def:chain-bound}
  For $k \geq 1$, the \emph{chain bound} $n_k(\pi)$ of a pattern $\pi$ of
  \gqld, \gqlpat or \gqlsym is defined by $n_k(\alpha) = 3$ for the
  edge-atoms $\xrightarrow{y}$, $\xleftarrow{y}$, $\xrightarrow{}$ and
  $\xleftarrow{}$ of \gqlpat, $n_k(\alpha) = 1$ for every other atom
  $\alpha$, and
  \begin{gather*}
    n_k(\pi_1 \otimes \pi_2) = n_k(\pi_1) + n_k(\pi_2), \qquad
    n_k(\pi_1 + \pi_2) = \max(n_k(\pi_1), n_k(\pi_2)), \\
    n_k(\sigma\langle\theta\rangle) = n_k(\sigma), \qquad
    n_k(\sigma^{n..m}) = (3k + 1)\, n_k(\sigma).
  \end{gather*}
\end{definition}

Every match $(p, \mu)$ of an atom $\alpha$ has $|p| = n_k(\alpha)$, and
$n_k(\pi) \geq 1$ for every $\pi$.

\begin{definition}
  \label{def:chain}
  Let $\mathcal{L} \in \{\gqld, \gqlpat, \gqlsym\}$, let $k \geq 1$, and
  let $(p, \mu) \in \semG{\pi}{G}$ for a pattern $\pi$ of $\mathcal{L}$.
  A \emph{chain factorization} of $(p, \mu)$ for $\pi$ in $G$ is a
  factorization of $p$ into $p_0, p_1, \ldots, p_k, p_{k+1}$ such that
  \begin{enumerate}[label=(\arabic*)]
    \item \label{chain:seams} its $k + 1$ seams all have the same shape
          $f$, with $f \in \Sh_{\mathcal{L}}$, and every $p_t$,
          $1 \leq t \leq k$, has an inside;
    \item \label{chain:bound} no object private to
          $\mathring{p}_{1..k}$ is bound by $\mu$; and
    \item \label{chain:reassign} for all $1 \leq i \leq j \leq k$ and
          every reassignment $G'$ of $\mathring{p}_{i..j}$ within $p$ in
          $G$, $(p, \mu) \in \semG{\pi}{G'}$.
  \end{enumerate}
\end{definition}

By condition~\ref{chain:seams}, every $p_{i..j}$ with
$1 \leq i \leq j \leq k$ has an inside, which contains $\mathring{p}_i$;
so condition~\ref{chain:reassign} is well-defined, and
$\mathring{p}_{i..j}$ is contained in $\mathring{p}_{1..k}$.

The next three lemmas carry the proof that long matches have chain
factorizations. The first one says that a reassignment of
$\mathring{p}_{i..j}$ keeps every match at a segment that lies within
$p_{i..j}$ or away from $\mathring{p}_{i..j}$.

\begin{lemma}
  \label{lem:enclosed}
  Let $p_0, \ldots, p_{k+1}$ be a factorization of a path $p$ in an
  edge/node-data graph $G$ in which every $p_t$, $1 \leq t \leq k$, has
  an inside, let $1 \leq i \leq j \leq k$, and let $G'$ be a reassignment
  of $\mathring{p}_{i..j}$ within $p$ in $G$. For every segment $p'$ of
  $p$ that is contained in $p_{i..j}$ or disjoint from
  $\mathring{p}_{i..j}$, every pattern $\sigma$ and every assignment
  $\mu'$, if $(p', \mu') \in \semG{\sigma}{G}$, then
  $(p', \mu') \in \semG{\sigma}{G'}$.
\end{lemma}

\begin{proof}
  If $p'$ is contained in $p_{i..j}$, then the objects of $p'$ are objects
  of $p_{i..j}$, on which $G'$ preserves the comparisons of $G$. If $p'$
  is disjoint from $\mathring{p}_{i..j}$, then no object of $p'$ is
  private to $\mathring{p}_{i..j}$, so $G'$ agrees with $G$ on the objects
  of $p'$. In both cases, Proposition~\ref{prop:invariance} applies.
\end{proof}

The second lemma lets a chain factorization of a match at a segment of
$p$ serve for $p$.

\begin{lemma}
  \label{lem:inheritance}
  Let $p'$ be a segment of a path $p$ in an edge/node-data graph $G$, let
  $p'_0, \ldots, p'_{k+1}$ be a factorization of $p'$ in which every
  $p'_t$, $1 \leq t \leq k$, has an inside, and let $p_0, \ldots, p_{k+1}$
  be its extension to $p$ by Lemma~\ref{lem:extension}. For all
  $1 \leq i \leq j \leq k$, every object private to $\mathring{p}_{i..j}$
  in $p$ is private to $\mathring{p}'_{i..j}$ in $p'$, and every
  reassignment of $\mathring{p}_{i..j}$ within $p$ in $G$ is a
  reassignment of $\mathring{p}'_{i..j}$ within $p'$ in $G$.
\end{lemma}

\begin{proof}
  By Lemma~\ref{lem:extension}, $p_{i..j}$ and $\mathring{p}_{i..j}$ are
  at the same positions as $p'_{i..j}$ and $\mathring{p}'_{i..j}$. An
  object all of whose occurrences in $p$ are at these positions has all
  its occurrences in $p'$ there as well. So a graph that differs from $G$
  only in the values of objects private to $\mathring{p}_{i..j}$ in $p$,
  and preserves the comparisons of $G$ on the objects of $p_{i..j}$, is a
  reassignment of $\mathring{p}'_{i..j}$ within $p'$ in $G$.
\end{proof}

The third lemma writes a match of a repetition as a concatenation of
nonempty iterations, and says when it survives a change of values.

\begin{lemma}
  \label{lem:rep-iterations}
  Let $\mathcal{L} \in \{\gqld, \gqlpat, \gqlsym\}$, let ${\otimes}$ be its
  concatenation, let $\pi = \sigma^{n..m}$ be a pattern of $\mathcal{L}$,
  let $G$ be an edge/node-data graph, and let
  $(p, \mu) \in \semG{\pi}{G}$ with $|p| \geq 2$. Then $\mu = \mue$, and
  there are $\ell \geq 1$ matches $(r_1, \mu_1), \ldots, (r_\ell,
  \mu_\ell) \in \semG{\sigma}{G}$ with nonempty paths, such that
  $p = r_1 \otimes \cdots \otimes r_\ell$, the seams between
  $r_1, \ldots, r_\ell$ have shapes in $\Sh_{\mathcal{L}}$, and
  $(p, \mue) \in \semG{\pi}{G''}$ for every edge/node-data graph $G''$
  that differs from $G$ only in its values and in which
  $(r_t, \mu_t) \in \semG{\sigma}{G''}$ for $1 \leq t \leq \ell$.
\end{lemma}

\begin{proof}
  A repetition exports no variables, so $\mu = \mue$, and
  $(p, \mue) \in \semo{\sigma}{c}$ for some $n \leq c \leq m$. Then
  $c \geq 1$, since the matches of $\semo{\sigma}{0}$ have at most one
  element. Since the unit paths are identities and $\otimes$ is
  associative (Lemma~\ref{lem:assoc}), $p$ is the concatenation of $c$
  matches of $\sigma$. We drop the empty ones: the empty path is an
  identity for $\cz$ and $\csm$, and the matches of a \gqlpat pattern are
  nonempty. Let $r_1, \ldots, r_\ell$ be the remaining ones, in order;
  $\ell \geq 1$, since $p$ is nonempty. In \gqld, $\cz$ places them side
  by side, with shape $\epsilon$; in \gqlpat, $\co$ shares their boundary
  element, a node, with shape $\shp{N}$; and $\Sh_{\gqlsym}$ contains all
  three shapes. Finally, let $G''$ be as in the statement. The dropped
  iterations have no objects, so they are matches of $\sigma$ in $G''$ as
  well, by Proposition~\ref{prop:invariance}, and the same $c$ iterations
  give $(p, \mue) \in \semo{\sigma}{c}$ in $G''$.
\end{proof}

\begin{lemma}
  \label{lem:chains}
  Let $\mathcal{L} \in \{\gqld, \gqlpat, \gqlsym\}$. For every pattern $\pi$
  of $\mathcal{L}$, every $k \geq 1$, every edge/node-data graph $G$ and
  every
  $(p, \mu) \in \semG{\pi}{G}$ with $|p| > n_k(\pi)$, the pair
  $(p, \mu)$ has a chain factorization for $\pi$ in $G$.
\end{lemma}

\begin{proof}
  By induction on $\pi$, we show that every $(p, \mu) \in \semG{\pi}{G}$
  is \emph{short}, that is, $|p| \leq n_k(\pi)$, or has a chain
  factorization for $\pi$ in $G$. By the induction hypothesis, a match of
  a proper subpattern that is not short has a chain factorization. A
  chain factorization of $(p, \mu)$ is either \emph{inherited} from such a
  match, or \emph{created} by a repetition whose iterations have many
  seams. Each case below constructs a factorization
  $p_0, \ldots, p_{k+1}$ of $p$ and checks the conditions of
  Definition~\ref{def:chain}. For condition~\ref{chain:reassign}, we fix
  $1 \leq i \leq j \leq k$ and a reassignment $G'$ of
  $\mathring{p}_{i..j}$ within $p$ in $G$, and show
  $(p, \mu) \in \semG{\pi}{G'}$.

  For a repetition $\pi = \sigma^{n..m}$ with $|p| \geq 2$, we fix
  iterations $(r_1, \mu_1), \ldots, (r_\ell, \mu_\ell)$ as in
  Lemma~\ref{lem:rep-iterations}, and let $d$ be as in
  Lemma~\ref{lem:grouping}: the number of different positions of their
  seams, and $0$ if $\ell = 1$. We consider each iteration $r_t$ as the
  segment of $p$ at its interval of positions.

  \emph{Short.}
  \begin{itemize}
    \item An atom $\alpha$: $|p| = n_k(\alpha)$.
    \item A concatenation $\pi_1 \otimes \pi_2$ whose two operands have
          short matches $(p', \mu_1)$ and $(p'', \mu_2)$, with
          $p = p' \otimes p''$: then
          $|p| \leq |p'| + |p''| \leq n_k(\pi)$.
    \item A union or a filtering whose operand has a short match:
          $n_k(\pi_1 + \pi_2) \geq n_k(\pi_i)$ and
          $n_k(\sigma\langle\theta\rangle) = n_k(\sigma)$.
    \item A repetition with $|p| \leq 1$: $n_k(\pi) \geq 1$.
    \item A repetition with $|p| \geq 2$, $d \leq 3k$ and short
          iterations: then
          $|p| \leq (d + 1) \max_t |r_t| \leq (3k + 1)\, n_k(\sigma)
          = n_k(\pi)$ by Lemma~\ref{lem:grouping}(2).
  \end{itemize}

  \emph{Inherited.} In each case, a subpattern $\sigma$ has a match
  $(p', \mu')$ at a segment $p'$ of $p$ that is not short, and we extend
  its chain factorization to $p$ by Lemma~\ref{lem:extension}.
  Condition~\ref{chain:seams} holds, since the seams and the insides are
  the same. By Lemma~\ref{lem:inheritance}, an object private to
  $\mathring{p}_{1..k}$ in $p$ is private to it in $p'$, so it is not
  bound by $\mu'$, by condition~\ref{chain:bound} for $(p', \mu')$.
  Likewise, $G'$ is a reassignment within $p'$, so
  $(p', \mu') \in \semG{\sigma}{G'}$, by condition~\ref{chain:reassign}
  for $(p', \mu')$. Each case derives conditions~\ref{chain:bound}
  and~\ref{chain:reassign} for $(p, \mu)$ from these two facts.
  \begin{itemize}
    \item A union $\pi = \pi_1 + \pi_2$ with
          $(p, \mu) \in \semG{\pi_i}{G}$; here $p' = p$, $\mu' = \mu$
          and $\sigma = \pi_i$. Condition~\ref{chain:bound} is the first
          fact, and $(p, \mu) \in \semG{\pi_i}{G'}
          \subseteq \semG{\pi}{G'}$ by the second.
    \item A filtering $\pi = \sigma\langle\theta\rangle$; here $p' = p$
          and $\mu' = \mu$. Condition~\ref{chain:bound} is the first fact,
          and $(p, \mu) \in \semG{\sigma}{G'}$ by the second. Since
          $\mathring{p}_{i..j}$ is contained in $\mathring{p}_{1..k}$, the
          first fact shows that $G'$ changes the value of no object bound
          by $\mu$, so $G', \mu \models \theta$.
    \item A concatenation $\pi = \pi_1 \otimes \pi_2$, with
          $p = p' \otimes p''$ and $\mu = \mu_1 \bowtie \mu_2$ for
          $(p', \mu_1) \in \semG{\pi_1}{G}$ and
          $(p'', \mu_2) \in \semG{\pi_2}{G}$, where $(p', \mu_1)$ is not
          short; here $\mu' = \mu_1$ and $\sigma = \pi_1$. The path $p''$
          shares with $p'$ at most the last position of $p'$, so it is
          disjoint from $\mathring{p}_{1..k}$ and from
          $\mathring{p}_{i..j}$, by Lemma~\ref{lem:extension}. For
          condition~\ref{chain:bound}, an object private to
          $\mathring{p}_{1..k}$ thus does not occur in $p''$, so it is not
          bound by $\mu_2$ (Lemma~\ref{lem:bound}), nor by $\mu_1$, by the
          first fact. For condition~\ref{chain:reassign},
          $(p', \mu_1) \in \semG{\pi_1}{G'}$ by the second fact, and
          $(p'', \mu_2) \in \semG{\pi_2}{G'}$ by
          Lemma~\ref{lem:enclosed}; whether $p' \otimes p''$ is defined
          does not depend on the values. The case where $(p'', \mu_2)$ is
          not short is symmetric.
    \item A repetition with $|p| \geq 2$, $d \leq 3k$ and an iteration
          $(r_t, \mu_t)$ that is not short; here $p' = r_t$ and
          $\mu' = \mu_t$. Condition~\ref{chain:bound} holds since
          $\mu = \mue$ binds nothing. For condition~\ref{chain:reassign},
          $(r_t, \mu_t) \in \semG{\sigma}{G'}$ by the second fact. Every
          other iteration shares with $r_t$ at most the first or the last
          position of $r_t$, so it is disjoint from $\mathring{p}_{i..j}$,
          by Lemma~\ref{lem:extension}, and it is a match of $\sigma$ in
          $G'$ by Lemma~\ref{lem:enclosed}. Lemma~\ref{lem:rep-iterations}
          gives $(p, \mue) \in \semG{\pi}{G'}$.
  \end{itemize}

  \emph{Created.} A repetition with $|p| \geq 2$ and $d \geq 3k + 1$.
  Lemma~\ref{lem:grouping}(1) groups the iterations into a factorization
  $p_0, \ldots, p_{k+1}$ whose seams are seams between iterations, all of
  the same shape.
  \begin{itemize}
    \item[\ref{chain:seams}] The seams have the same shape and every
          $p_t$, $1 \leq t \leq k$, has an inside by
          Lemma~\ref{lem:grouping}(1), and this shape is in
          $\Sh_{\mathcal{L}}$ by Lemma~\ref{lem:rep-iterations}.
    \item[\ref{chain:bound}] $\mue$ binds nothing.
    \item[\ref{chain:reassign}] Every iteration lies within one of
          $p_0, \ldots, p_{k+1}$. If it lies within one of
          $p_i, \ldots, p_j$, then it is contained in $p_{i..j}$;
          otherwise, it is disjoint from $\mathring{p}_{i..j}$, which lies
          strictly between the seam before $p_i$ and the seam after $p_j$.
          Either way, the iteration is a match of $\sigma$ in $G'$ by
          Lemma~\ref{lem:enclosed}, and Lemma~\ref{lem:rep-iterations}
          gives $(p, \mue) \in \semG{\pi}{G'}$.
  \end{itemize}

  Every match falls into one of these cases: a match of an atom is short;
  a match of a union, a filtering or a concatenation is short unless one
  of its operands has a match that is not short; and a repetition with
  $|p| \geq 2$ has $d \geq 3k + 1$, or $d \leq 3k$ and short iterations,
  or $d \leq 3k$ and an iteration that is not short.
\end{proof}

\begin{proof}[Proof of Theorem~\ref{thm:overlap}]
  Let $\mathcal{L} \in \{\gqld, \gqlpat, \gqlsym\}$, let $\pi$ be a pattern
  of $\mathcal{L}$, let $k \geq 1$, and let $n = n_k(\pi)$
  (Definition~\ref{def:chain-bound}). Let $w \in P_\pi$ with $|w| > n$.
  Let $p$ be a path in a graph $G$ that matches $\pi$, say
  $(p, \mu) \in \semG{\pi}{G}$, with $w_p = w$. The data-word of a path
  has one letter for each element of the path, so $|p| = |w| > n_k(\pi)$,
  and we can take a chain
  factorization of $(p, \mu)$ for $\pi$ in $G$ into
  $p_0, p_1, \ldots, p_{k+1}$ by Lemma~\ref{lem:chains}. For
  $0 \leq t \leq k$, let $b_t$ be the position of the seam after $p_t$,
  let $s_t$ be the letter of $w$ at $b_t$ if the seams share a letter,
  and the empty word if they are side by side, and for $1 \leq t \leq k$
  let $y_t$ be the factor of $w$ at the positions of $\mathring{p}_t$,
  which exists by condition~\ref{chain:seams} of
  Definition~\ref{def:chain}. Then
  $w = x\, s_0\, y_1\, s_1 \cdots y_k\, s_k\, z$, where $x$ and $z$ are
  the factors before $b_0$ and after $b_k$, and by the same condition,
  the seams $s_0, \ldots, s_k$ all have the same shape, which is in
  $\Sh_{\mathcal{L}}$.

  We show that this factorization is a local split for $P_\pi$. Let
  $0 \leq i < j \leq k$, let
  $y = y_{i+1}\, s_{i+1} \cdots s_{j-1}\, y_j$, the factor of $w$ at the
  positions of $\mathring{p}_{i+1..j}$, and write $w = x'\, y\, z'$. The
  private letters of $y$ are exactly the letters of the objects private
  to $\mathring{p}_{i+1..j}$. Let $g \in \mathsf{val}(x'\, z') \setminus \mathsf{val}(s_i\,
  s_j)$, let $F = \mathsf{val}(x'\, z') \setminus \{g\}$, and let
  $h \in \Iso_F(F \cup \mathsf{val}(y))$ be such that $x'\, h(y)\, z'$
  is a data-word; we show that
  $x'\, h(y)\, z' \in P_\pi$, so that $g$ is not pinned. The seams $s_i$
  and $s_j$ are factors of $x'$ and $z'$, and $g$ is not one of their
  values, so $\mathsf{val}(s_i\, s_j) \subseteq F$, and $h$ fixes them.
  Let $G'$ be obtained from $G$ by giving every object $o$ that is
  private to $\mathring{p}_{i+1..j}$ the value $h(\lambda(o))$. The
  segment $p_{i+1..j}$ consists of $\mathring{p}_{i+1..j}$ and the
  elements of the shared seams among $s_i$ and $s_j$. An object $o$ of
  $p_{i+1..j}$ that is not private to $\mathring{p}_{i+1..j}$ keeps its
  value in $G'$, and $h$ keeps it as well:
  if $o$ is an element of $s_i$ or $s_j$, then $\lambda(o) \in F$; and if
  $o$ occurs in $y$, then it also occurs in $x'\, z'$, and $h$ keeps the
  value of $o$ since $x'\, h(y)\, z'$ is a data-word. So
  $\lambda'(o) = h(\lambda(o))$ for every object $o$ of $p_{i+1..j}$, and
  $G'$ preserves the comparisons of $G$ on these objects, since $h$ is a
  partial isomorphism on a set that contains their values. So $G'$ is a
  reassignment of $\mathring{p}_{i+1..j}$ within $p$ in $G$. By
  condition~\ref{chain:reassign} of Definition~\ref{def:chain}, $p$
  matches $\pi$ in $G'$, and the data-word
  of $p$ in $G'$ is $x'\, h(y)\, z'$, which is therefore in $P_\pi$.
\end{proof}

\begin{proof}[Proof of Corollary~\ref{cor:seam-test}]
  Let $\pi$ be a pattern of $\mathcal{L}$ that expresses $P$, so that
  $P = P_\pi$, and let $k \geq 1$. Theorem~\ref{thm:overlap} gives an $n$
  such that every $w \in P_\pi = P$ with $|w| > n$ has a local split for
  $P$ with $k$ parts and seams of some shape in $\Sh_{\mathcal{L}}$.
\end{proof}
\subsection{Patterns for Equal and Increasing Values}
\label{app:patterns}

As in Example~\ref{ex:local-seams}, $\eboth{}$ stands for
$\efw{} + \ebw{}$.

\begin{lemma}
  \label{lem:patterns}
  \leavevmode
  \begin{enumerate}
    \item For $R \in \{=, <\}$, the \gqlpat pattern
          \[
            \pi^R_{\gqlpat} = \big(((x) \co (\xrightarrow{} + \xleftarrow{})
            \co (y))\langle R(x.\mathsf{value}, y.\mathsf{value})\rangle
            \big)^{0..\infty}
          \]
          expresses that the values of the nodes are all equal, if $R$ is
          $=$, and that they strictly increase along the path, if $R$ is
          $<$.
    \item For $R \in \{=, <\}$, the \gqlsym pattern
          \[
            \pi^R_{\shp{E}} = () + \big(() \csm \eboth{} \csm
            \sigma_R^{0..\infty} \csm \eboth{} \csm ()\big), \qquad
            \sigma_R = (\eboth{y} \csm () \csm \eboth{z})\langle
            R(y.\mathsf{value}, z.\mathsf{value})\rangle,
          \]
          expresses that the values of the edges are all equal, if $R$ is
          $=$, and that they strictly increase along the path, if $R$ is
          $<$. For $R$ being $<$, the pattern of
          Example~\ref{ex:local-seams} is the simpler
          $() \csm \sigma_<^{1..\infty} \csm ()$, up to the names of its
          variables, which matches only the paths with at least two
          edges.
  \end{enumerate}
\end{lemma}

\begin{proof}
  Every path that starts and ends with a node is
  $\pth{n_0, t_1, n_1, \ldots, t_k, n_k}$ for some $k \geq 0$, nodes $n_i$
  and traversed edges $t_i$ with $\src(t_i) = n_{i-1}$ and
  $\tgt(t_i) = n_i$. Since $<$ and $=$ are transitive, its node values
  are all equal, or strictly increase, if and only if
  $\lambda(n_{i-1}) \mathrel{R} \lambda(n_i)$ for $1 \leq i \leq k$, and
  similarly for the edges. So it suffices to show that the paths that
  match each pattern are exactly the paths of this form that satisfy the
  local condition.

  (1) The body $\sigma$ of $\pi^R_{\gqlpat}$ matches the paths
  $\pth{n, t, n'}$ with $\lambda(n) \mathrel{R} \lambda(n')$. By induction
  on $k$, the paths of $\semo{\sigma}{k}$ are the paths
  $\pth{n_0, t_1, n_1, \ldots, t_k, n_k}$ with
  $\lambda(n_{i-1}) \mathrel{R} \lambda(n_i)$ for $1 \leq i \leq k$: for
  $k = 0$, these are the paths $\pth{n}$, and $\pth{n, t, n'} \co p'$ is
  defined if and only if $p'$ starts with $n'$.

  (2) The matches of $\sigma_R$ are the paths $\pth{t, n, t'}$ with
  $\tgt(t) = n = \src(t')$ and $\lambda(t) \mathrel{R} \lambda(t')$. Two
  of them are never juxtaposed, since two traversed edges would be
  adjacent. Since the unit paths are identities and $\csm$ is associative
  (Lemma~\ref{lem:assoc}), a nonempty match of $\sigma_R^{0..\infty}$ is
  the seam concatenation of its nonempty iterations, so it is a path
  $\pth{t'_1, n'_1, t'_2, \ldots, n'_j, t'_{j+1}}$, $j \geq 1$, in which
  consecutive iterations $\pth{t'_i, n'_i, t'_{i+1}}$ merge $t'_{i+1}$, so
  that $\lambda(t'_i) \mathrel{R} \lambda(t'_{i+1})$ for
  $1 \leq i \leq j$; conversely, every such path is a match, with these
  iterations. A
  match of $() \csm \eboth{}$ is a path $\pth{n, t}$ with $\src(t) = n$.
  Its seam concatenation with a nonempty match of $\sigma_R^{0..\infty}$,
  which starts with a traversed edge, is defined only as a merge, so this
  match starts with $t$; with the empty match, the result is $\pth{n, t}$.
  Similarly, the next atom $\eboth{}$ is merged with the last traversed
  edge, and $()$ is juxtaposed after it. Hence the matches of
  $() \csm \eboth{} \csm \sigma_R^{0..\infty} \csm \eboth{} \csm ()$ are
  the paths $\pth{n_0, t_1, n_1, \ldots, t_k, n_k}$ with $k \geq 1$ and
  $\lambda(t_{i-1}) \mathrel{R} \lambda(t_i)$ for $2 \leq i \leq k$: for
  $k = 1$ with zero
  iterations, and for $k \geq 2$ with the $k - 1$ iterations
  $\pth{t_i, n_i, t_{i+1}}$. The atom $()$ adds the paths with $k = 0$.

  So the paths that match $\pi^R_{\shp{E}}$ are the paths
  $\pth{n_0, t_1, n_1, \ldots, t_k, n_k}$, $k \geq 0$, with
  $\lambda(t_{i-1}) \mathrel{R} \lambda(t_i)$ for $2 \leq i \leq k$.
\end{proof}

\subsection{The Six Properties of the Table}
\label{app:ov}

This subsection proves Proposition~\ref{prop:ov}.

Each property $P$ of Proposition~\ref{prop:ov} consists of the
data-words of the paths that start and end with a node and whose values at the
node and edge positions satisfy a condition. If $w = x\, y\, z \in P$ and
$h$ is a map on values such that $x\, h(y)\, z$ is a data-word, then
$x\, h(y)\, z$ has the same ids and types as $w$, so it is in $P$ if and
only if its values satisfy this condition. We first prove the memory
column of the table, and then the columns of the seam shapes.

\begin{lemma}
  \label{lem:memory-table}
  For each of the six properties $P$ of the table, and for the variants
  of rows~\ref{row:eq-nodes} and~\ref{row:eq-edges} with strictly
  increasing values, $\mathrm{mem}(P)$ is the number in its row.
\end{lemma}

\begin{proof}
  \emph{Upper bounds.} For each property $P$, we describe an \sra that
  recognizes $P$ with one register, or with two for
  rows~\ref{row:alt-nodes} and~\ref{row:alt-edges}; then
  $\mathrm{mem}(P)$ is at most its number of registers by
  Lemma~\ref{lem:mem-property}.
  \begin{itemize}
    \item Row~\ref{row:repeat}: the automaton guesses a node, stores it,
          and accepts after a later node with the same value
          (Example~\ref{ex:some-repeats}).
    \item Rows~\ref{row:eq-nodes}--\ref{row:eq-both}: the automaton
          stores the first node, the first edge, or the first letter, and
          compares the value of every later node, edge, or letter with it.
          For strictly increasing node values, it compares every node
          with the stored one and then stores it instead, as the
          automaton of Figure~\ref{fig:sra-example}; likewise for edges.
    \item Row~\ref{row:alt-nodes}: the automaton stores the first node
          in a register $r$ and the second in a register $r'$. It then
          compares every later node with $r$ or with $r'$, in turn: the
          third node with $r$, the fourth with $r'$, and so on, so that
          every node is compared with the node two positions before it.
          It stores nothing else, and it accepts after every node.
    \item Row~\ref{row:alt-edges}: the same automaton with the roles of
          nodes and edges swapped. It reads the first node without
          storing it, and, as before, it accepts after every node.
  \end{itemize}

  \emph{Lower bounds.} Let $n_1, n_2, \ldots$ be distinct
  nodes and $e_1, e_2, \ldots$ distinct edges with $\src(e_i) = n_i$ and
  $\tgt(e_i) = n_{i+1}$. In each case below, $xy$ is the data-word of the
  path $\pth{n_1, \fw{e_1}, n_2, \ldots}$ that it spells, and
  $xy \in P$. A value $g$ of
  $x$ is pinned by $y$ in $x$ via a map $h$ on $F \cup \mathsf{val}(y)$,
  for $F = \mathsf{val}(x) \setminus \{g\}$, that fixes $F$ and preserves
  the order of the indices; so $h \in \Iso_F(F \cup \mathsf{val}(y))$
  (Definition~\ref{def:iso}), by the choice of the values $a_i$ of
  Section~\ref{sec:memory}. The word $x\, h(y)$
  spells the same path with other values, so it is a data-word and $h$
  is a $g$-reassignment for $(x, y)$; and these values break $P$, so
  $x\, h(y) \notin P$.
  \begin{itemize}
    \item Some node value repeats, and the nodes all
          have the same value: $x = (n_1, a_2)$,
          $y = (\fw{e_1}, a_0)(n_2, a_2)$, and $h$ maps $a_2$ to $a_3$, and
          the indices $0, 2$ to $0, 3$. The two nodes get the different
          values $a_2$ and $a_3$.
    \item The edges all have the same value: $x = (n_1, a_0)(\fw{e_1},
          a_2)$, $y = (n_2, a_0)(\fw{e_2}, a_2)(n_3, a_0)$, and $h$ maps
          $a_2$ to $a_3$, and the indices $0, 2$ to $0, 3$. The two edges
          get the different values $a_2$ and $a_3$.
    \item The nodes and the edges all have the same value:
          $x = (n_1, a_2)$, $y = (\fw{e_1}, a_2)(n_2, a_2)$, and $h$ maps
          $a_2$ to $a_3$, and the index $2$ to $3$. The edge $e_1$ gets a
          value other than that of $n_1$.
    \item The values of the nodes alternate:
          \[
            x = (n_1, a_2)(\fw{e_1}, a_0)(n_2, a_4), \quad
            y = (\fw{e_2}, a_0)(n_3, a_2)(\fw{e_3}, a_0)(n_4, a_4).
          \]
          Both
          $a_2$ and $a_4$ are pinned: the map $a_2 \mapsto a_1$, which maps
          the indices $0, 2, 4$ to $0, 1, 4$, gives $n_3$ a value other
          than that of $n_1$, and the map $a_4 \mapsto a_3$, which maps
          them to $0, 2, 3$, gives $n_4$ a value other than that of $n_2$.
    \item The values of the edges alternate:
          \[
            x = (n_1, a_0)(\fw{e_1}, a_2)(n_2, a_0)(\fw{e_2}, a_4), \quad
            y = (n_3, a_0)(\fw{e_3}, a_2)(n_4, a_0)(\fw{e_4}, a_4)
            (n_5, a_0).
          \]
          As for the nodes, the map $a_2 \mapsto a_1$ gives $e_3$ a value
          other than that of $e_1$, and the map $a_4 \mapsto a_3$ gives
          $e_4$ a value other than that of $e_2$.
    \item The variants with strictly increasing values:
          \[
            x = (n_1, a_2), \quad y = (\fw{e_1}, a_0)(n_2, a_4)
          \]
          for node values, and
          \[
            x = (n_1, a_0)(\fw{e_1}, a_2), \quad
            y = (n_2, a_0)(\fw{e_2}, a_4)(n_3, a_0)
          \]
          for edge values. In both, $h$ maps $a_4$ to $a_1$, and the
          indices $0, 4$ to $0, 1$, so the second value drops below the
          first.
  \end{itemize}
\end{proof}

The entries ``no'' of the table are shown on the following witnesses.
For $m \geq 4$, let $p_m$ be the path
$\pth{n_1, \fw{e_1}, n_2, \ldots, \fw{e_{m-1}}, n_m}$ in a graph with
pairwise distinct nodes $n_1, \ldots, n_m$ and pairwise distinct edges
$e_1, \ldots, e_{m-1}$, where $e_i$ goes from $n_i$ to $n_{i+1}$. Every
object occurs once on $p_m$, so every letter of every factor $y$ of its
data-word $x\, y\, z$ is private, and $x\, h(y)\, z$ is a data-word for
every map $h$ on $\mathsf{val}(y)$. Let $M = 2m + 4$, and give $p_m$ the
following values. All of them have even indices, so that a value can be
moved to an odd index next to another value without changing any other
comparison.
\begin{itemize}
  \item Row~\ref{row:eq-nodes}: the nodes have the value $a_2$, or, for increasing
        values, $\lambda(n_i) = a_{2i}$; the edges have the value $a_0$.
  \item Row~\ref{row:eq-edges}: the edges have the value $a_2$, or, for increasing
        values, $\lambda(e_i) = a_{2i}$; the nodes have the value $a_0$.
  \item Row~\ref{row:eq-both}: all nodes and edges have the value $a_2$.
  \item Row~\ref{row:alt-nodes}: $\lambda(n_i) = a_2$ for odd $i$, $\lambda(n_i) = a_4$
        for even $i$, and the edges have the value $a_0$.
  \item Row~\ref{row:alt-edges}: $\lambda(e_i) = a_2$ for odd $i$, $\lambda(e_i) = a_4$
        for even $i$, and the nodes have the value $a_0$.
\end{itemize}
In each row, $w$ denotes the data-word of $p_m$, which is in $P$.

\begin{proof}[Proof of Proposition~\ref{prop:ov}]
  The memory column is Lemma~\ref{lem:memory-table}.

  \emph{Entries ``no''.} Let $w = x\, s_0\, y_1\, s_1 \cdots y_4\, s_4\,
  z$ be a factorization of the witness $w$ of the row, with nonempty
  parts and seams of the shape $f$ of the entry. We find a part $y$
  between seams $s_i$ and $s_j$, with $w = x'\, y\, z'$, a value
  $g \in \mathsf{val}(x'\, z') \setminus \mathsf{val}(s_i\, s_j)$, and a
  map $h$ on $S = F \cup \mathsf{val}(y)$, where
  $F = \mathsf{val}(x'\, z') \setminus \{g\}$, such that
  $x'\, h(y)\, z' \notin P$. Each map $h$ below fixes every value of $S$
  but one, which it moves to an odd index: either $g$ itself, to the odd
  index right above it, or a value of $y$ outside
  $\mathsf{val}(x'\, z')$, across the index of $g$, which is not in $S$,
  and across no other index of $S$. Since all values of $w$ have even
  indices, $h$ preserves the order of the indices of $S$, and it fixes
  $F$; so $h \in \Iso_F(S)$ by the choice of the $a_i$. Every letter of
  $y$ is private, so $x'\, h(y)\, z'$ is a data-word. Hence $y$ pins $g$,
  and the factorization is not a local split for $P$. We write $g$ for
  the value of the outside letter named in each case.
  \begin{itemize}
    \item Row~\ref{row:eq-nodes}, $f = \epsilon$. The part $y = y_1\, y_2$ has two
          letters or more, so it contains a node; let $n_b$ be its last
          node. The rest $y_3\, y_4\, z$ is nonempty and ends with $n_m$,
          so it contains $n_{b+1}$. For equal values, $g = a_2$, and
          $h$ maps $a_2$ to $a_3$: the nodes of $y$ get the value $a_3$,
          while $n_{b+1}$ keeps $a_2$. For increasing values,
          $g = \lambda(n_{b+1}) = a_{2b+2}$, and $h$ maps
          $\lambda(n_b) = a_{2b}$ to $a_{2b+3}$, above $g$.
    \item Row~\ref{row:eq-nodes}, $f = \shp{E}$. The part $y = y_1$ starts with a node
          $n_a$, after the edge $s_0 = e_{a-1}$, so $n_{a-1}$ is in $x'$.
          Here $\mathsf{val}(s_0\, s_1) = \{a_0\}$. For equal values,
          $g = a_2$, and $h$ maps $a_2$ to $a_3$ as before. For
          increasing values, $g = \lambda(n_{a-1}) = a_{2a-2}$, and $h$
          maps $\lambda(n_a) = a_{2a}$ to $a_{2a-3}$, below $g$.
    \item Row~\ref{row:eq-edges}, $f = \epsilon$. A part without an edge is a single
          node, and two such parts are not adjacent, since two nodes are
          not adjacent on a path. So two of $y_1, \ldots, y_4$ contain an
          edge; let $y = y_t$ be the first of them, and $e_b$ its last
          edge. Then $e_{b+1}$ lies in a later part. For equal values,
          $g = a_2$, and $h$ maps $a_2$ to $a_3$. For increasing values,
          $g = \lambda(e_{b+1}) = a_{2b+2}$, and $h$ maps
          $\lambda(e_b) = a_{2b}$ to $a_{2b+3}$.
    \item Row~\ref{row:eq-edges}, $f = \shp{N}$. The part $y = y_1$ lies between the
          node seams $s_0$ and $s_1$, so it contains an edge; let $e_b$ be
          its last edge. The part $y_2$ starts with $e_{b+1}$. Here
          $\mathsf{val}(s_0\, s_1) = \{a_0\}$, and the two cases are as for
          $f = \epsilon$.
    \item Row~\ref{row:eq-both}, $f = \epsilon$. Let $y = y_1$; the part $y_2$ lies
          outside it, and all values are $a_2$. Let $g = a_2$, and let
          $h$ map $a_2$ to $a_3$: the letters of $y$ get the value $a_3$,
          while those of $y_2$ keep $a_2$.
    \item Row~\ref{row:alt-nodes}, $f = \epsilon$ or $f = \shp{E}$. The parts
          $y = y_1\, s_1\, y_2$ and $y' = y_3\, s_3\, y_4$ each contain a
          node: for $f = \epsilon$, they have two letters or more, and for
          $f = \shp{E}$, a part between two edges starts with a node. Let
          $n_b$ be the last node of $y$; then $n_{b+1}$ is the first node
          of $y'$, since only the seam $s_2$, empty or an edge, lies
          between them. The seams have no value of a node. If $n_{b+2}$
          exists, it lies outside $y$, and $y$ pins
          $g = \lambda(n_b) = \lambda(n_{b+2})$: for $g = a_{2l}$, $h$
          maps $a_{2l}$ to $a_{2l+1}$, so the nodes of $y$ with the value
          $g$ get $a_{2l+1}$, while $n_{b+2}$ keeps $g$. Otherwise,
          $n_{b+1} = n_m$, and $y'$ pins
          $g = \lambda(n_{b+1}) = \lambda(n_{b-1})$, where $n_{b-1}$
          precedes $y'$, in the same way.
    \item Row~\ref{row:alt-nodes}, $f = \shp{N}$. Among the node seams $s_0, s_1, s_2$,
          two have the same value; say $s_i = n_a$ and $s_j = n_{a'}$,
          with $i < j \leq 2$, so that $a' - a \geq 2$ is even. The part
          $y$ between them contains $n_{a+1}$, and $n_{a'+1}$ follows
          $s_j$ and lies outside $y$, since the seam $s_3$ comes after
          it. Both have the value $g$ other than that of $s_i$ and $s_j$;
          for $g = a_{2l}$, $h$ maps $a_{2l}$ to $a_{2l+1}$, so $n_{a+1}$
          gets $a_{2l+1}$, while $n_{a'+1}$ keeps $g$.
    \item Row~\ref{row:alt-edges}, $f = \epsilon$ or $f = \shp{N}$. The
          parts $y = y_1\, s_1\, y_2$ and $y' = y_3\, s_3\, y_4$ each
          contain an edge: for $f = \epsilon$, they have two letters or
          more, and for $f = \shp{N}$, a part between two nodes starts
          with an edge. Let $e_b$ be the last edge of $y$; then $e_{b+1}$
          is the first edge of $y'$, since only the seam $s_2$, empty or
          a node, lies between them. The seams have no value of an edge.
          If $e_{b+2}$ exists, it lies outside $y$, and $y$ pins
          $g = \lambda(e_b) = \lambda(e_{b+2})$: for $g = a_{2l}$, $h$
          maps $a_{2l}$ to $a_{2l+1}$, so the edges of $y$ with the value
          $g$ get $a_{2l+1}$, while $e_{b+2}$ keeps $g$. Otherwise,
          $e_{b+1} = e_{m-1}$ is the last edge, and $e_{b-1}$ exists since
          $b - 1 = m - 3 \geq 1$; it precedes $y'$, and $y'$ pins
          $g = \lambda(e_{b+1}) = \lambda(e_{b-1})$ in the same way.
    \item Row~\ref{row:alt-edges}, $f = \shp{E}$. Among the edge seams
          $s_0, s_1, s_2$, two have the same value; say $s_i = e_a$ and
          $s_j = e_{a'}$, with $i < j \leq 2$, so that $a' - a \geq 2$ is
          even. The part $y$ between them contains $e_{a+1}$ and
          $e_{a'-1}$, and $e_{a'+1}$ exists and lies outside $y$, since
          the later edge seam $s_3$ comes after $e_{a'}$. The edges
          $e_{a+1}$, $e_{a'-1}$ and $e_{a'+1}$ have the value $g$ other
          than that of $s_i$ and $s_j$. For $g = a_{2l}$, $h$ maps
          $a_{2l}$ to $a_{2l+1}$, so the edges of $y$ with the value $g$,
          among them $e_{a'-1}$, get $a_{2l+1}$, while $e_{a'+1}$ keeps
          $g$.
  \end{itemize}
  In each case, the values of $x'\, h(y)\, z'$ break $P$: two nodes, or
  two edges, that $P$ requires to have equal values get different
  values, or an increase is reversed.

  \emph{Entries ``yes''.} Let $k \geq 1$ and let $w \in P$ be long
  enough, as specified below. In each case, we give a factorization of
  $w$ with $k$ parts and seams of the shape of the entry, and show, for
  every part $y$ between seams $s_i$ and $s_j$, every
  $g \in \mathsf{val}(x'\, z') \setminus \mathsf{val}(s_i\, s_j)$ and
  every $h \in \Iso_F(F \cup \mathsf{val}(y))$ with
  $F = \mathsf{val}(x'\, z') \setminus \{g\}$ such that
  $x'\, h(y)\, z'$ is a data-word, that $x'\, h(y)\, z' \in P$. Note that $h$ fixes the values of $s_i$
  and $s_j$, which are in $F$.
  \begin{itemize}
    \item Row~\ref{row:repeat}, every shape. Let $w$ have more than $3(2k + 3)$
          letters, and fix two node letters with the same value. The other positions form at most three intervals,
          one of which has at least $2k + 3$ positions; within it, choose
          $k + 1$ letters of the shape of the entry, or $k$ consecutive
          letters for $\epsilon$, as seams, with the parts between them.
          No part contains the two fixed letters, and $h$ changes only
          values of $y$, so the two fixed letters keep their common value.
    \item Row~\ref{row:eq-nodes}, $\shp{N}$. Let $w$ have more than $2k + 1$ letters,
          and let its first $k + 1$ node letters be the seams, with the
          edges between them as the parts. For equal values, the nodes of
          $y$ have the value of $s_i$, which $h$ fixes. For increasing
          values, the node values of $y$ increase strictly between those
          of $s_i$ and $s_j$, which $h$ fixes, and $h$ preserves $<$; so
          they still increase strictly between them.
    \item Row~\ref{row:eq-edges}, $\shp{E}$: as row~\ref{row:eq-nodes}, with the first $k + 1$ edge
          letters as the seams.
    \item Row~\ref{row:eq-both}, $\shp{N}$ and $\shp{E}$: as rows~\ref{row:eq-nodes} and~\ref{row:eq-edges}; all
          letters of $y$ have the common value, which is a value of $s_i$
          and $h$ fixes.
  \end{itemize}
  The entries in rows~\ref{row:eq-nodes} and~\ref{row:eq-edges} for strictly increasing values are
  shown alongside those for equal values.
\end{proof}

\subsection{Separations}
\label{app:separations}

\begin{proof}[Proof of Corollary~\ref{cor:expressiveness}]
  Let $\mathcal{L} \in \{\gqld, \gqlpat, \gqlsym\}$ and let $P$ be a property of
  Proposition~\ref{prop:ov}, or its variant with strictly increasing
  values. If $\mathcal{L}$ expresses $P$, then by
  Corollary~\ref{cor:seam-test} with $k = 4$, every long enough word of
  $P$ has a local split for $P$ with four parts and seams of some
  shape in $\Sh_{\mathcal{L}}$. If the row of $P$ has ``no'' under every
  shape in $\Sh_{\mathcal{L}}$, the witnesses of the row are arbitrarily
  long words of $P$ without such a split, so $\mathcal{L}$ does not
  express $P$.

  (1) The positive claim is Lemma~\ref{lem:patterns}(1). Row~\ref{row:eq-nodes} has
  ``no'' under $\epsilon$, and $\Sh_{\gqld} = \{\epsilon\}$.

  (2) The positive claim is Lemma~\ref{lem:patterns}(2). Row~\ref{row:eq-edges} has
  ``no'' under $\shp{N}$, and $\Sh_{\gqlpat} = \{\shp{N}\}$.

  (3) The inclusions are Corollary~\ref{cor:comparison}, and
  items~(1) and~(2) show that they are strict.

  (4) Rows~\ref{row:alt-nodes} and~\ref{row:alt-edges} have ``no'' under $\epsilon$, $\shp{N}$ and
  $\shp{E}$, and every $\Sh_{\mathcal{L}}$ is a subset of these shapes.
\end{proof}

\subsection{d-RPQs: Iterations That Do Not Forget}
\label{sec:drpq}

The patterns of Sections~\ref{sec:languages}--\ref{sec:overlap} forget:
every iteration of a repetition binds its variables anew, and
Section~\ref{sec:overlap} shows that this is what prevents them from
expressing alternating values. The dl-RPQs of~\cite{libkin_querying_2025}
do not forget: they extend the path read so far together with the
elements stored so far, and a test refers to the element last stored in
a variable, however many iterations ago. They build on the regular
expressions with memory of~\cite{libkin_regular_2015}, which express
exactly what register automata recognize. Their fragment without list variables is called d-RPQs there. In this
subsection we adapt d-RPQs to our setting. We show that d-RPQs with
at most $k$ variables express exactly the properties that \sra{}s with at
most $k$ registers recognize.

\subsubsection{Syntax}
\label{sec:drpq-syntax}

A d-RPQ is a regular expression whose letters are atoms. An atom acts on
one element of the path: it either stores this element in a variable, or
tests it with a guard.

\begin{definition}
  \label{def:drpq}
  A \emph{test} is either a \emph{store} $x \mathrel{:=} \cur$ with
  $x \in \mathsf{Var}$, or a guard $\varphi$ over $\mathsf{Var}$
  (Definition~\ref{def:guard-sat}), in which $\cur$ refers to the current
  element. The \emph{atoms} are
  \[
    (\mathit{et}), \quad \efw{\mathit{et}}, \quad \ebw{\mathit{et}},
  \]
  where $\mathit{et}$ is a test. The
  \emph{type} of an atom is $\nodet$ for $(\cdot)$, $\fw{\edget}$ for
  $\efw{\cdot}$, and $\bw{\edget}$ for $\ebw{\cdot}$. A \emph{d-RPQ} is an
  expression
  \[
    R \;::=\; \alpha \;\mid\; R\,R \;\mid\; R + R \;\mid\; R^*,
  \]
  where $\alpha$ is an atom.
\end{definition}

Definition~\ref{def:drpq} follows~\cite{libkin_querying_2025}, with four
changes: there are no list variables; edge atoms come in both directions,
since our paths traverse edges in both directions; a store binds the
current element rather than its value; and a test is a guard, which
compares values only by the predicates of $\cC$, with no constants.
In~\cite{libkin_querying_2025}, an atom may also append its element to a
list, which is returned with the path. No test reads these lists, so
they do not affect which paths match. If a test could read the last
element of a list, as in~\cite{arenas_compositional_2026}, the list
would act as a store. The guard
$\cur.\mathsf{id} = x.\mathsf{id}$ requires the current element to be the
element stored in $x$. In a pattern, a repeated variable requires this
implicitly; in a d-RPQ, a store overwrites, so this guard must be written
explicitly. We write $\blank$
for the test $\top$, as in $(\blank)$ and $\efw{\blank}$, and
$\eboth{\mathit{et}}$ for $\efw{\mathit{et}} + \ebw{\mathit{et}}$, which
traverses an edge in either direction.

For instance, $(x \mathrel{:=} \cur)\,\efw{\blank}\,(\cur.\mathsf{id} = x.\mathsf{id})$ is a
d-RPQ. On the other hand,
$x \mathrel{:=} y$ is not a test: a store always stores the current
element.

\subsubsection{Semantics}
\label{sec:drpq-semantics}

A d-RPQ is evaluated from left to right: each atom extends the path read
so far by one element, or acts again on its last element, and updates the
assignment.

\begin{definition}
  \label{def:drpq-semantics}
  Let $G$ be an edge/node-data graph. The semantics of a d-RPQ $R$ on $G$
  is the relation $\to_R$ between pairs $(p, \mu)$ of a path in $G$ and an
  assignment over $G$ defined as follows.
  \begin{itemize}
    \item For an atom $\alpha$ of type $\tau$ with test $\mathit{et}$,
          $(p, \mu) \to_\alpha (p', \mu')$ if $p' = p \csm \pth{o}$ for an
          element $o$ of $G$ whose letter $(o, \lambda(o))$ has type
          $\tau$, and
          \begin{itemize}
            \item $\mu' = \mu[x \mapsto \obj(o)]$ if $\mathit{et}$ is
                  $x \mathrel{:=} \cur$;
            \item $\mu' = \mu$ and $\bigl((o, \lambda(o)), \nu\bigr)
                  \models \varphi$ if $\mathit{et}$ is a guard $\varphi$,
                  where $\nu$ is the valuation with domain $\dom(\mu)$
                  that stores $\mu$.
          \end{itemize}
    \item $(p, \mu) \to_{R_1 R_2} (p', \mu')$ if
          $(p, \mu) \to_{R_1} (p'', \mu'') \to_{R_2} (p', \mu')$ for some
          $(p'', \mu'')$.
    \item $(p, \mu) \to_{R_1 + R_2} (p', \mu')$ if
          $(p, \mu) \to_{R_1} (p', \mu')$ or
          $(p, \mu) \to_{R_2} (p', \mu')$.
    \item $(p, \mu) \to_{R^*} (p', \mu')$ if there are $k \geq 0$ and
          pairs $(p_0, \mu_0), \ldots, (p_k, \mu_k)$ such that
          $(p_0, \mu_0) = (p, \mu)$, $(p_k, \mu_k) = (p', \mu')$, and
          $(p_{i-1}, \mu_{i-1}) \to_R (p_i, \mu_i)$ for every
          $1 \leq i \leq k$. In particular, $(p, \mu) \to_{R^*} (p, \mu)$,
          with $k = 0$, and $\mu_i$ is not reset between iterations.
  \end{itemize}
  Further, $\sem{R} = \{(p, \mu) \mid (\pth{}, \mue) \to_R (p, \mu)\}$. A
  path $p$ \emph{matches} $R$ if $(p, \mu) \in \sem{R}$ for some $\mu$; the
  property $P_R$ of $R$, and the properties that $R$ expresses, are
  defined as for patterns.
\end{definition}

Since $\csm$ is seam concatenation, an atom acts on the last element of
$p$ if both are nodes or both are traversed edges in the same direction, on a new element adjacent
to it if exactly one of the element and the atom is a node, and not at all if both are
traversed edges of different directions. So consecutive atoms of the same
type act on one element: in
$(\cur.\mathsf{value} > x.\mathsf{value})(x \mathrel{:=} \cur)$, the
second atom stores the node that the first one tested. An atom of a guard
that mentions an unset variable is false, by
Definition~\ref{def:guard-sat}.

For example, the \gqlpat pattern $(x) \co \xrightarrow{} \co (x)$ requires its
two nodes to be equal by repeating $x$, while the d-RPQ
$(x \mathrel{:=} \cur)\,\efw{\blank}\,(\cur.\mathsf{id} = x.\mathsf{id})$
states it with an explicit guard; and the d-RPQ
$(x \mathrel{:=} \cur)\bigl(\eboth{\blank}(x.\mathsf{value} <
\cur.\mathsf{value})(x \mathrel{:=} \cur)\bigr)^*$ matches the paths whose
node values strictly increase, comparing every node with the node stored
last and then storing it instead.

\begin{example}
  \label{ex:drpq-alt}
  Let
  \[
    S = (x \mathrel{:=} \cur)\,\eboth{\blank}\,(y \mathrel{:=} \cur)
    \bigl(\eboth{\blank}(\cur.\mathsf{value} =
    x.\mathsf{value})\,\eboth{\blank}(\cur.\mathsf{value} =
    y.\mathsf{value})\bigr)^* .
  \]
  Then $S$ stores the first two nodes in $x$ and $y$, and each iteration
  compares the next two nodes with them. So the d-RPQ
  \[
    (\blank) + S + S\,\eboth{\blank}(\cur.\mathsf{value} =
    x.\mathsf{value})
  \]
  matches the paths whose node values alternate, which no pattern of
  \gqld, \gqlpat or \gqlsym expresses (Corollary~\ref{cor:expressiveness}).
  Similarly, with
  \[
    S' = (\blank)\,\eboth{x \mathrel{:=} \cur}\,(\blank)\,\eboth{y
    \mathrel{:=} \cur}\,(\blank) \bigl(\eboth{\cur.\mathsf{value} =
    x.\mathsf{value}}(\blank)\,\eboth{\cur.\mathsf{value} =
    y.\mathsf{value}}(\blank)\bigr)^*,
  \]
  the d-RPQ
  $(\blank) + (\blank)\eboth{\blank}(\blank) + S' +
  S'\,\eboth{\cur.\mathsf{value} = x.\mathsf{value}}(\blank)$ matches the
  paths whose edge values alternate. Indeed, the node and edge atoms of
  $S$ alternate, so every node atom reads a new node; after $S$ has read $2j$ nodes,
  $j \geq 1$, the variables $x$ and $y$ still hold the first two nodes,
  and every node at an odd position from the third on was compared with
  $x$, and every node at an even position with $y$. The three summands
  cover one node, an even number of nodes, and an odd number of nodes, at
  least three; the argument for edges is the same. In both, the variables
  stored before the Kleene star are compared in every iteration, which a
  repetition cannot do, since its iterations forget their variables.
  Likewise, $(x \mathrel{:=} \cur)\bigl(\eboth{\blank}\bigl((\cur.\mathsf{value}
  = x.\mathsf{value}) + (x.\mathsf{value} < \cur.\mathsf{value})\bigr)\bigr)^*$
  matches the paths in which no node has a smaller value than the first
  node. This property has finite memory and local splits of shape
  $\shp{N}$, though none of shape $\epsilon$ or $\shp{E}$: if all nodes
  have the same value, a factor that contains a node pins it. We
  conjecture that no pattern of \gqlpat or \gqlsym expresses it, so the two
  conditions would not suffice. On paths that traverse every edge forward, and up to notation, these
  d-RPQs are dl-RPQs of~\cite{libkin_querying_2025}.
\end{example}

\subsubsection{From d-RPQs to Automata}
\label{sec:drpq-sra}

Every d-RPQ is captured by an \sra whose registers are its variables.
This adapts the translation of regular expressions with memory into
register automata of~\cite{libkin_regular_2015}, which is built by
induction and, like ours, works from every starting valuation. The
automaton is built as for patterns (Theorem~\ref{thm:translation}), with
one difference: a d-RPQ never forgets. In a pattern, the second operand of
a concatenation joins the first on their shared variables, and every
iteration of a repetition starts with no variable bound; so the automaton
of the second operand, or of the next iteration, turns its writes of
shared registers into checks and starts with the registers of the previous
iteration cleared (Section~\ref{sec:constructions}). In a d-RPQ, the
second operand, and the next iteration, continue with the registers as
they are: a write overwrites, and a guard reads the element last written.

\begin{proposition}
  \label{prop:drpq-sra}
  For every d-RPQ $R$ there is an \sra $A_R$ that captures $R$
  (Definition~\ref{def:capture}), with registers $\vars(R)$ and at most
  twice as many states as $R$ has occurrences of atoms.
\end{proposition}

The automata never clear a register, so every transition has
$C = \emptyset$, and we omit it; starting and ending transitions are as in
Appendix~\ref{app:constructions}.

\begin{definition}
  \label{def:drpq-aut}
  The automaton $A_R$ of a d-RPQ $R$ is defined by induction on $R$.
  \begin{itemize}[leftmargin=*]
    \item \emph{Atoms.} For an atom $\alpha$ of type $\tau$, $A_\alpha$
      has the states $q_0, q_1$, the registers $\vars(\alpha)$, the single
      transition
      $q_0 \tr{\cur.\mathsf{type} = \tau \,\land\, \varphi}{W} q_1$, and
      the accepting state $q_1$, where $\varphi = \top$ and $W = \{x\}$ if
      $\alpha$ stores $x \mathrel{:=} \cur$, and $W = \emptyset$ if
      $\alpha$ tests the guard $\varphi$.
    \item \emph{Union.} $A_{R_1 + R_2} = A_{R_1} + A_{R_2}$
      (Definition~\ref{def:union-aut}).
    \item \emph{Concatenation.} Let $A_i = A_{R_i}$ for $i = 1, 2$, let
      $Q'_2 = Q_2 \setminus \{q_0^2\}$, let $\Delta'_2$ be the set of
      transitions of $A_2$ that do not leave $q_0^2$, and let
      \begin{align*}
        \Delta_\to &= \{f \tr{\varphi}{W} q \mid q_0^2 \tr{\varphi}{W} q
          \in \Delta_2,\ f \in F_1\},\\
        \Delta_{\bowtie} &= \{\text{the fusion of } t_1 \text{ and }
          f \tr{\varphi}{W} q \mid t_1 \in \Delta_1 \text{ enters }
          f \in F_1,\ q_0^2 \tr{\varphi}{W} q \in \Delta_2\}.
      \end{align*}
      Then $A_{R_1 R_2} = (Q_1 \cup Q'_2,\ q_0^1,\ X_1 \cup X_2,\
      \Delta_1 \cup \Delta'_2 \cup \Delta_\to \cup \Delta_{\bowtie},\ F)$,
      where $F = F_2 \cap Q'_2$, extended with $F_1$ if $q_0^2 \in F_2$.
    \item \emph{Kleene star.} Let $A = A_R$. Let
      \[
        \Delta_\to = \{f \tr{\varphi}{W} q \mid q_0 \tr{\varphi}{W} q \in
        \Delta,\ f \in F\},
      \]
      and let $\Delta_{\bowtie}$ be the least set that contains the fusion
      of $\tnd$ and $f \tr{\varphi}{W} q$ for every ending
      $\tnd \in \Delta \cup \Delta_\to \cup \Delta_{\bowtie}$ that enters
      $f$ and every starting $q_0 \tr{\varphi}{W} q \in \Delta$. Then
      $A^+ = (Q, q_0, X, \Delta \cup \Delta_\to \cup \Delta_{\bowtie}, F)$
      and $A_{R^*} = U + A^+$, where
      $U = (\{q_\epsilon\}, q_\epsilon, X, \emptyset, \{q_\epsilon\})$.
  \end{itemize}
\end{definition}

Compared with the concatenation and repetition of patterns
(Definitions~\ref{def:concat-aut} and~\ref{def:repetition-aut}), the
transitions of the second operand, or of the next iteration, are copied
as they are, with no checks and no clearing, and the fusions of a Kleene
star are repeated.

\begin{proof}[Proof sketch for Proposition~\ref{prop:drpq-sra}]
  The set $\Delta_{\bowtie}$ of the Kleene star is finite and computable:
  by Definition~\ref{def:fusion} with $C = C' = \emptyset$, each of its
  transitions goes between states of $A$, writes a subset of $X$, and has
  as guard a conjunction of guards $\varphi_{W, \emptyset}$ with $\varphi$
  a guard of $\Delta$ and $W \subseteq X$. We identify such a conjunction
  with its set of conjuncts, and there are finitely many such sets. Since a d-RPQ never forgets, the induction shows a statement for
  every starting assignment: $A_R$ is entry-free and \emph{continues}
  $R$, that is, for all paths $p, p'$ and assignments $\mu$, with
  $\nu_\mu(x) = (\mu(x), \lambda(\mu(x)))$, the results of the accepting
  runs of $A_R$ from $(q_0, \nu_\mu)$ on words $w$ with
  $w_{p'} = w_p\, w$ or $w_{p'} = w_p \co w$ are exactly the valuations
  $\nu_{\mu'}$ with $(p, \mu) \to_R (p', \mu')$; the merge covers the
  runs that begin on the last letter of $w_p$. For $p = \pth{}$ and
  $\mu = \mue$, this says that $A_R$ captures $R$.

  For an atom, the single transition is enabled exactly on the letters of
  the elements $o$ with $p' = p \csm \pth{o}$ that pass its test, and it
  leads to $\nu_{\mu'}$. For a union, this follows from
  Lemma~\ref{lem:closure}(3), which holds from every valuation. For a
  concatenation, as in the proof of Lemma~\ref{lem:closure}(2), an
  accepting run of $A_{R_1 R_2}$ crosses from $Q_1$ to $Q'_2$ at most
  once, by a copied transition (juxtaposition) or by a fusion (merge),
  which Lemma~\ref{lem:sync-step}(1) splits into the two transitions on
  the shared letter; so its accepting runs from $(q_0^1, \nu)$ are an
  accepting run of $A_1$ from $\nu$ followed by one of $A_2$ from its
  result, with no restart in between, and juxtaposition and merge of
  data-words compose as $\to_{R_1}$ and $\to_{R_2}$ do. For a Kleene
  star, every transition of $\Delta_{\bowtie}$ unfolds, again by
  Lemma~\ref{lem:sync-step}(1), into an ending transition followed by
  starting transitions on the same letter, so the accepting runs of $A^+$
  cut into accepting runs of $A$, juxtaposed or merged, one per
  iteration; $U$ adds zero iterations, by Lemma~\ref{lem:closure}(3).

  The registers are the variables of the atoms, that is, $\vars(R)$. An
  atom has two states, a union and a concatenation have
  $|Q_1| + |Q_2| - 1$, and $U + A^+$ has $|Q|$, since the union merges
  the initial states.
\end{proof}

\subsubsection{From Automata to d-RPQs}
\label{sec:sra-drpq}

In the other direction, every \sra can be turned into a d-RPQ whose
variables are its registers, as every register automaton can be turned
into a regular expression with memory~\cite{libkin_regular_2015}.

\begin{proposition}
  \label{prop:sra-drpq}
  For every \sra $A$ with registers $X$ there is a d-RPQ $R_A$ with
  $\vars(R_A) \subseteq X$ such that, for every edge/node-data graph $G$
  and every path $p$ in $G$:
  \begin{itemize}
    \item for every accepting run of $A$ on $w_p$, with result $\nu$,
          there is an assignment $\mu$ with $(p, \mu) \in \sem{R_A}$ and
          $\nu(x) = (\mu(x), \lambda(\mu(x)))$ for every
          $x \in \dom(\nu)$; and
    \item for every $(p, \mu) \in \sem{R_A}$, there is an accepting run of
          $A$ on $w_p$ whose result $\nu$ satisfies
          $\nu(x) = (\mu(x), \lambda(\mu(x)))$ for every
          $x \in \dom(\nu)$.
  \end{itemize}
  In particular, $p$ matches $R_A$ if and only if $A$ accepts $w_p$.
\end{proposition}

\begin{proof}[Proof sketch for Proposition~\ref{prop:sra-drpq}]
  As in~\cite{libkin_regular_2015}, we turn every transition into a
  d-RPQ, and then eliminate the states as in the proof of Kleene's
  theorem~\cite{sakarovitch_elements_2009}. Since one guard may accept
  both node letters and edge letters, every transition is first split into three
  copies, for nodes, for forward edges and for backward edges, whose guards add
  the restrictions $\cur.\mathsf{type} = \nodet$,
  $\cur.\mathsf{type} = \fw{\edget}$ and $\cur.\mathsf{type} = \bw{\edget}$. A transition
  then becomes its guard, followed by one store for each register that it writes, all
  in atoms of the type of the letter that it reads, so that they act on one element.
  Two points need care, and both are new. First, if two consecutive
  transitions both read nodes or both read edges, their d-RPQs act on the same
  element, and the d-RPQ would match paths on which $A$ has no run; so the
  states record whether the last letter is a node letter, and only transitions that
  alternate between nodes and edges are kept, which removes no run on the data-word of a
  path. Second, a d-RPQ cannot clear a variable, and a cleared register
  must not be read with its old value; so the states record which
  registers are set, and every atom of a guard that reads a register that is not
  set is replaced by $\bot$. The elimination of
  states then goes through unchanged, with $(\bot)$ for the empty set of
  paths and $(\bot)^*$ for the empty path: the label $K L^* H$ that replaces an
  eliminated state denotes the composition of $\to_K$, any number of
  $\to_L$, and $\to_H$ (Definition~\ref{def:drpq-semantics}).
\end{proof}

Together, the two propositions give Theorem~\ref{thm:drpq}. Moreover,
every property expressed by a pattern of \gqld, \gqlpat or \gqlsym is
expressed by a d-RPQ.

\begin{proof}[Proof of Theorem~\ref{thm:drpq}]
  If a d-RPQ $R$ with at most $k$ variables expresses a property $P$, then
  $A_R$, which has the registers $\vars(R)$, captures $R$
  (Proposition~\ref{prop:drpq-sra}) and so recognizes $P$. Conversely, if
  an \sra $A$ with at most $k$ registers recognizes a property $P$ of
  paths, then $R_A$, whose variables are registers of $A$, expresses it,
  by Proposition~\ref{prop:sra-drpq}. Every pattern $\pi$ is captured by
  $A_\pi$ (Theorem~\ref{thm:translation}), which recognizes $P_\pi$
  (Lemma~\ref{lem:capture-recognize}); the
  alternating values of Example~\ref{ex:drpq-alt} are expressed by a
  d-RPQ, and by no pattern (Corollary~\ref{cor:expressiveness}).
\end{proof}

\subsubsection{Finite Memory of d-RPQs}
\label{sec:drpq-memory}

Proposition~\ref{prop:drpq-sra} and Theorem~\ref{thm:memory} bound the
memory of a d-RPQ by its number of variables. Since d-RPQs with at most
$k$ variables and \sra{}s with at most $k$ registers express the same
properties (Theorem~\ref{thm:drpq}), this bound loses nothing
compared with Theorem~\ref{thm:memory}.

\begin{corollary}
  \label{cor:drpq-memory}
  Every d-RPQ $R$ satisfies $\mathrm{mem}(P_R) \leq |\vars(R)|$.
\end{corollary}

\begin{proof}[Proof of Corollary~\ref{cor:drpq-memory}]
  Let $R$ be a d-RPQ. By Proposition~\ref{prop:drpq-sra}, $A_R$ captures
  $R$ and has the registers $\vars(R)$, so, as in the proof of
  Theorem~\ref{thm:drpq}, $A_R$ recognizes $P_R$. Every word of
  $P_R$ is the data-word of a path, so
  $\mathrm{mem}(P_R) \leq |\vars(R)|$ by
  Lemma~\ref{lem:mem-property}.

  Moreover, no transition of $A_R$ clears a register: the transitions of
  an atom have $C = \emptyset$, and every construction of
  Definition~\ref{def:drpq-aut} copies transitions or fuses two of them,
  and the fusion of two transitions that clear nothing clears nothing
  (Definition~\ref{def:fusion}). So, after a run of $A_R$ has read a
  data-word $x$, every register $r$ that is set holds the last letter of
  $x$ read by a transition that writes $r$, that is, the element last
  stored in $r$. By Theorem~\ref{thm:memory}, every value pinned by $y$ in
  $x$ for the set of data-words that $A_R$ accepts is the value of such
  an element.
\end{proof}


\begin{thebibliography}{26}


\ifx \showCODEN    \undefined \def \showCODEN     #1{\unskip}     \fi
\ifx \showISBNx    \undefined \def \showISBNx     #1{\unskip}     \fi
\ifx \showISBNxiii \undefined \def \showISBNxiii  #1{\unskip}     \fi
\ifx \showISSN     \undefined \def \showISSN      #1{\unskip}     \fi
\ifx \showLCCN     \undefined \def \showLCCN      #1{\unskip}     \fi
\ifx \shownote     \undefined \def \shownote      #1{#1}          \fi
\ifx \showarticletitle \undefined \def \showarticletitle #1{#1}   \fi
\ifx \showURL      \undefined \def \showURL       {\relax}        \fi
\providecommand\bibfield[2]{#2}
\providecommand\bibinfo[2]{#2}
\providecommand\natexlab[1]{#1}
\providecommand\showeprint[2][]{arXiv:#2}
\makeatletter
\@ifundefined{NAT@parse@date}{}{\let\NAT@parse@date@orig\NAT@parse@date}
\@ifundefined{NAT@parse@date}{}{\def\NAT@parse@date#1#2#3#4#5#6@@{\NAT@parse@date@orig#1#2#3#4#5#6@@\def\NAT@tempyear{0000}\def\NAT@tempexlab{{?}}\ifx\NAT@year\NAT@tempyear\ifx\NAT@exlab\NAT@tempexlab\def\NAT@date{[n.\,d.]}\else\edef\NAT@date{[n.\,d.]\NAT@exlab}\fi\fi}}
\makeatother

\bibitem[Alevizos et~al\mbox{.}(2018)]%
        {alevizos_symbolic_2018}
\bibfield{author}{\bibinfo{person}{Elias Alevizos}, \bibinfo{person}{Alexander
  Artikis}, {and} \bibinfo{person}{Georgios Paliouras}.}
  \bibinfo{year}{2018}\natexlab{}.
\newblock \bibinfo{title}{Symbolic Automata with Memory: A Computational Model
  for Complex Event Processing}.
\newblock \bibinfo{howpublished}{arXiv:1804.09999}.
\newblock


\bibitem[Alevizos et~al\mbox{.}(2024)]%
        {alevizos_complex_2024}
\bibfield{author}{\bibinfo{person}{Elias Alevizos}, \bibinfo{person}{Alexander
  Artikis}, {and} \bibinfo{person}{Georgios Paliouras}.}
  \bibinfo{year}{2024}\natexlab{}.
\newblock \showarticletitle{Complex Event Recognition with Symbolic Register
  Transducers}.
\newblock \bibinfo{journal}{\emph{Proceedings of the {VLDB} Endowment}}
  \bibinfo{volume}{17}, \bibinfo{number}{11} (\bibinfo{year}{2024}),
  \bibinfo{pages}{3165--3177}.
\newblock
\href{https://doi.org/10.14778/3681954.3681991}{doi:\nolinkurl{10.14778/3681954.3681991}}


\bibitem[Arenas et~al\mbox{.}(2026)]%
        {arenas_compositional_2026}
\bibfield{author}{\bibinfo{person}{Marcelo Arenas}, \bibinfo{person}{Leonid
  Libkin}, {and} \bibinfo{person}{Wim Martens}.}
  \bibinfo{year}{2026}\natexlab{}.
\newblock \showarticletitle{A Compositional Language for Property Graphs}. In
  \bibinfo{booktitle}{\emph{The Semantic Web -- {ISWC} 2026}}
  \emph{(\bibinfo{series}{Lecture Notes in Computer Science},
  Vol.~\bibinfo{volume}{17127})}. \bibinfo{publisher}{Springer},
  \bibinfo{pages}{118--136}.
\newblock
\href{https://doi.org/10.1007/978-3-032-42026-8_6}{doi:\nolinkurl{10.1007/978-3-032-42026-8_6}}


\bibitem[Barcel{\'o} et~al\mbox{.}(2015)]%
        {barcelo_expressive_2015}
\bibfield{author}{\bibinfo{person}{Pablo Barcel{\'o}},
  \bibinfo{person}{Ga{\"e}lle Fontaine}, {and} \bibinfo{person}{Anthony~Widjaja
  Lin}.} \bibinfo{year}{2015}\natexlab{}.
\newblock \showarticletitle{Expressive Path Queries on Graph with Data}.
\newblock \bibinfo{journal}{\emph{Logical Methods in Computer Science}}
  \bibinfo{volume}{11}, \bibinfo{number}{4} (\bibinfo{year}{2015}).
\newblock
\href{https://doi.org/10.2168/LMCS-11(4:1)2015}{doi:\nolinkurl{10.2168/LMCS-11(4:1)2015}}


\bibitem[Benedikt et~al\mbox{.}(2010a)]%
        {benedikt_minimal_2010}
\bibfield{author}{\bibinfo{person}{Michael Benedikt}, \bibinfo{person}{Clemens
  Ley}, {and} \bibinfo{person}{Gabriele Puppis}.}
  \bibinfo{year}{2010}\natexlab{a}.
\newblock \bibinfo{booktitle}{\emph{Minimal Memory Automata}}.
\newblock \bibinfo{type}{{T}echnical {R}eport}. \bibinfo{institution}{Oxford
  University Computing Laboratory}.
\newblock
\urldef\tempurl%
\url{https://www.cs.ox.ac.uk/publications/publication4870-abstract.html}
\showURL{%
\tempurl}


\bibitem[Benedikt et~al\mbox{.}(2010b)]%
        {benedikt_what_2010}
\bibfield{author}{\bibinfo{person}{Michael Benedikt}, \bibinfo{person}{Clemens
  Ley}, {and} \bibinfo{person}{Gabriele Puppis}.}
  \bibinfo{year}{2010}\natexlab{b}.
\newblock \showarticletitle{What You Must Remember When Processing Data Words}.
  In \bibinfo{booktitle}{\emph{Proceedings of the 4th Alberto Mendelzon
  International Workshop on Foundations of Data Management ({AMW} 2010)}}
  \emph{(\bibinfo{series}{{CEUR} Workshop Proceedings},
  Vol.~\bibinfo{volume}{619})}. \bibinfo{publisher}{CEUR-WS.org}.
\newblock
\urldef\tempurl%
\url{https://ceur-ws.org/Vol-619/paper11.pdf}
\showURL{%
\tempurl}


\bibitem[Benedikt et~al\mbox{.}(2026)]%
        {benedikt_revisiting_2025}
\bibfield{author}{\bibinfo{person}{Michael Benedikt},
  \bibinfo{person}{Anthony~Widjaja Lin}, {and} \bibinfo{person}{Di-De Yen}.}
  \bibinfo{year}{2026}\natexlab{}.
\newblock \bibinfo{title}{Revisiting the Expressiveness Landscape of Data Graph
  Queries}.
\newblock \bibinfo{howpublished}{arXiv:2406.17871, version~3}.
\newblock


\bibitem[Boja{\'n}czyk et~al\mbox{.}(2014)]%
        {bojanczyk_automata_2014}
\bibfield{author}{\bibinfo{person}{Miko{\l}aj Boja{\'n}czyk},
  \bibinfo{person}{Bartek Klin}, {and} \bibinfo{person}{S{\l}awomir Lasota}.}
  \bibinfo{year}{2014}\natexlab{}.
\newblock \showarticletitle{Automata Theory in Nominal Sets}.
\newblock \bibinfo{journal}{\emph{Logical Methods in Computer Science}}
  \bibinfo{volume}{10}, \bibinfo{number}{3} (\bibinfo{year}{2014}).
\newblock
\href{https://doi.org/10.2168/LMCS-10(3:4)2014}{doi:\nolinkurl{10.2168/LMCS-10(3:4)2014}}


\bibitem[D'Antoni et~al\mbox{.}(2019)]%
        {dantoni_symbolic_2019}
\bibfield{author}{\bibinfo{person}{Loris D'Antoni}, \bibinfo{person}{Tiago
  Ferreira}, \bibinfo{person}{Matteo Sammartino}, {and}
  \bibinfo{person}{Alexandra Silva}.} \bibinfo{year}{2019}\natexlab{}.
\newblock \showarticletitle{Symbolic Register Automata}. In
  \bibinfo{booktitle}{\emph{Proceedings of the 31st International Conference on
  Computer Aided Verification ({CAV} 2019)}} \emph{(\bibinfo{series}{Lecture
  Notes in Computer Science}, Vol.~\bibinfo{volume}{11561})}.
  \bibinfo{publisher}{Springer}, \bibinfo{pages}{3--21}.
\newblock
\href{https://doi.org/10.1007/978-3-030-25540-4_1}{doi:\nolinkurl{10.1007/978-3-030-25540-4_1}}


\bibitem[D'Antoni and Veanes(2017)]%
        {dantoni_power_2017}
\bibfield{author}{\bibinfo{person}{Loris D'Antoni} {and}
  \bibinfo{person}{Margus Veanes}.} \bibinfo{year}{2017}\natexlab{}.
\newblock \showarticletitle{The Power of Symbolic Automata and Transducers}. In
  \bibinfo{booktitle}{\emph{Proceedings of the 29th International Conference on
  Computer Aided Verification ({CAV} 2017)}} \emph{(\bibinfo{series}{Lecture
  Notes in Computer Science}, Vol.~\bibinfo{volume}{10426})}.
  \bibinfo{publisher}{Springer}, \bibinfo{pages}{47--67}.
\newblock
\href{https://doi.org/10.1007/978-3-319-63387-9_3}{doi:\nolinkurl{10.1007/978-3-319-63387-9_3}}


\bibitem[Deutsch et~al\mbox{.}(2022)]%
        {deutsch_graph_2022}
\bibfield{author}{\bibinfo{person}{Alin Deutsch}, \bibinfo{person}{Nadime
  Francis}, \bibinfo{person}{Alastair Green}, \bibinfo{person}{Keith~W. Hare},
  \bibinfo{person}{Bei Li}, \bibinfo{person}{Leonid Libkin},
  \bibinfo{person}{Tobias Lindaaker}, \bibinfo{person}{Victor Marsault},
  \bibinfo{person}{Wim Martens}, \bibinfo{person}{Jan Michels},
  \bibinfo{person}{Filip Murlak}, \bibinfo{person}{Stefan Plantikow},
  \bibinfo{person}{Petra Selmer}, \bibinfo{person}{Oskar van Rest},
  \bibinfo{person}{Hannes Voigt}, \bibinfo{person}{Domagoj Vrgo{\v{c}}},
  \bibinfo{person}{Mingxi Wu}, {and} \bibinfo{person}{Fred Zemke}.}
  \bibinfo{year}{2022}\natexlab{}.
\newblock \showarticletitle{Graph Pattern Matching in {GQL} and {SQL/PGQ}}. In
  \bibinfo{booktitle}{\emph{Proceedings of the 2022 International Conference on
  Management of Data ({SIGMOD} 2022)}}. \bibinfo{publisher}{ACM},
  \bibinfo{pages}{2246--2258}.
\newblock
\href{https://doi.org/10.1145/3514221.3526057}{doi:\nolinkurl{10.1145/3514221.3526057}}


\bibitem[Francis et~al\mbox{.}(2023a)]%
        {francis_gpc_2023}
\bibfield{author}{\bibinfo{person}{Nadime Francis}, \bibinfo{person}{Am{\'e}lie
  Gheerbrant}, \bibinfo{person}{Paolo Guagliardo}, \bibinfo{person}{Leonid
  Libkin}, \bibinfo{person}{Victor Marsault}, \bibinfo{person}{Wim Martens},
  \bibinfo{person}{Filip Murlak}, \bibinfo{person}{Liat Peterfreund},
  \bibinfo{person}{Alexandra Rogova}, {and} \bibinfo{person}{Domagoj
  Vrgo{\v{c}}}.} \bibinfo{year}{2023}\natexlab{a}.
\newblock \showarticletitle{{GPC}: A Pattern Calculus for Property Graphs}. In
  \bibinfo{booktitle}{\emph{Proceedings of the 42nd {ACM} {SIGMOD-SIGACT-SIGAI}
  Symposium on Principles of Database Systems ({PODS} 2023)}}.
  \bibinfo{publisher}{ACM}, \bibinfo{pages}{241--250}.
\newblock
\href{https://doi.org/10.1145/3584372.3588662}{doi:\nolinkurl{10.1145/3584372.3588662}}


\bibitem[Francis et~al\mbox{.}(2023b)]%
        {francis_researchers_2023}
\bibfield{author}{\bibinfo{person}{Nadime Francis}, \bibinfo{person}{Am{\'e}lie
  Gheerbrant}, \bibinfo{person}{Paolo Guagliardo}, \bibinfo{person}{Leonid
  Libkin}, \bibinfo{person}{Victor Marsault}, \bibinfo{person}{Wim Martens},
  \bibinfo{person}{Filip Murlak}, \bibinfo{person}{Liat Peterfreund},
  \bibinfo{person}{Alexandra Rogova}, {and} \bibinfo{person}{Domagoj
  Vrgo{\v{c}}}.} \bibinfo{year}{2023}\natexlab{b}.
\newblock \showarticletitle{A Researcher's Digest of {GQL}}. In
  \bibinfo{booktitle}{\emph{Proceedings of the 26th International Conference on
  Database Theory ({ICDT} 2023)}} \emph{(\bibinfo{series}{LIPIcs},
  Vol.~\bibinfo{volume}{255})}. \bibinfo{publisher}{Schloss Dagstuhl --
  Leibniz-Zentrum f{\"u}r Informatik}, \bibinfo{pages}{1:1--1:22}.
\newblock
\href{https://doi.org/10.4230/LIPIcs.ICDT.2023.1}{doi:\nolinkurl{10.4230/LIPIcs.ICDT.2023.1}}


\bibitem[Gheerbrant et~al\mbox{.}(2025b)]%
        {gheerbrant_gql_2024}
\bibfield{author}{\bibinfo{person}{Am{\'e}lie Gheerbrant},
  \bibinfo{person}{Leonid Libkin}, \bibinfo{person}{Liat Peterfreund}, {and}
  \bibinfo{person}{Alexandra Rogova}.} \bibinfo{year}{2025}\natexlab{b}.
\newblock \showarticletitle{{GQL} and {SQL/PGQ}: Theoretical Models and
  Expressive Power}.
\newblock \bibinfo{journal}{\emph{Proceedings of the {VLDB} Endowment}}
  \bibinfo{volume}{18}, \bibinfo{number}{6} (\bibinfo{year}{2025}),
  \bibinfo{pages}{1798--1810}.
\newblock
\href{https://doi.org/10.14778/3725688.3725707}{doi:\nolinkurl{10.14778/3725688.3725707}}


\bibitem[Gheerbrant et~al\mbox{.}(2025a)]%
        {gheerbrant_dangers_2025}
\bibfield{author}{\bibinfo{person}{Am{\'e}lie Gheerbrant},
  \bibinfo{person}{Leonid Libkin}, {and} \bibinfo{person}{Alexandra Rogova}.}
  \bibinfo{year}{2025}\natexlab{a}.
\newblock \showarticletitle{Dangers of List Processing in Querying Property
  Graphs}.
\newblock \bibinfo{journal}{\emph{Proceedings of the {ACM} on Management of
  Data}} \bibinfo{volume}{3}, \bibinfo{number}{3}, Article
  \bibinfo{articleno}{144} (\bibinfo{year}{2025}),
  \bibinfo{numpages}{144:1--144:25}~pages.
\newblock
\href{https://doi.org/10.1145/3725281}{doi:\nolinkurl{10.1145/3725281}}


\bibitem[Kaminski and Francez(1994)]%
        {kaminski_finite-memory_1994}
\bibfield{author}{\bibinfo{person}{Michael Kaminski} {and}
  \bibinfo{person}{Nissim Francez}.} \bibinfo{year}{1994}\natexlab{}.
\newblock \showarticletitle{Finite-Memory Automata}.
\newblock \bibinfo{journal}{\emph{Theoretical Computer Science}}
  \bibinfo{volume}{134}, \bibinfo{number}{2} (\bibinfo{year}{1994}),
  \bibinfo{pages}{329--363}.
\newblock
\href{https://doi.org/10.1016/0304-3975(94)90242-9}{doi:\nolinkurl{10.1016/0304-3975(94)90242-9}}


\bibitem[Klin et~al\mbox{.}(2021)]%
        {klin_nondeterministic_2021}
\bibfield{author}{\bibinfo{person}{Bartek Klin}, \bibinfo{person}{S{\l}awomir
  Lasota}, {and} \bibinfo{person}{Szymon Toru{\'n}czyk}.}
  \bibinfo{year}{2021}\natexlab{}.
\newblock \showarticletitle{Nondeterministic and Co-Nondeterministic Implies
  Deterministic, for Data Languages}. In \bibinfo{booktitle}{\emph{Proceedings
  of the 24th International Conference on Foundations of Software Science and
  Computation Structures ({FoSSaCS} 2021)}} \emph{(\bibinfo{series}{Lecture
  Notes in Computer Science}, Vol.~\bibinfo{volume}{12650})}.
  \bibinfo{publisher}{Springer}, \bibinfo{pages}{365--384}.
\newblock
\href{https://doi.org/10.1007/978-3-030-71995-1_19}{doi:\nolinkurl{10.1007/978-3-030-71995-1_19}}


\bibitem[Libkin et~al\mbox{.}(2025)]%
        {libkin_querying_2025}
\bibfield{author}{\bibinfo{person}{Leonid Libkin}, \bibinfo{person}{Wim
  Martens}, \bibinfo{person}{Filip Murlak}, \bibinfo{person}{Liat Peterfreund},
  {and} \bibinfo{person}{Domagoj Vrgo{\v{c}}}.}
  \bibinfo{year}{2025}\natexlab{}.
\newblock \showarticletitle{Querying Graph Data: Where We Are and Where to Go}.
  In \bibinfo{booktitle}{\emph{Companion of the 44th {ACM}
  {SIGMOD-SIGACT-SIGAI} Symposium on Principles of Database Systems ({PODS}
  2025)}}. \bibinfo{publisher}{ACM}, \bibinfo{pages}{9--26}.
\newblock
\href{https://doi.org/10.1145/3722234.3725822}{doi:\nolinkurl{10.1145/3722234.3725822}}


\bibitem[Libkin et~al\mbox{.}(2016)]%
        {libkin_querying_2016}
\bibfield{author}{\bibinfo{person}{Leonid Libkin}, \bibinfo{person}{Wim
  Martens}, {and} \bibinfo{person}{Domagoj Vrgo{\v{c}}}.}
  \bibinfo{year}{2016}\natexlab{}.
\newblock \showarticletitle{Querying Graphs with Data}.
\newblock \bibinfo{journal}{\emph{Journal of the {ACM}}} \bibinfo{volume}{63},
  \bibinfo{number}{2} (\bibinfo{year}{2016}), \bibinfo{pages}{14:1--14:53}.
\newblock
\href{https://doi.org/10.1145/2850413}{doi:\nolinkurl{10.1145/2850413}}


\bibitem[Libkin et~al\mbox{.}(2015)]%
        {libkin_regular_2015}
\bibfield{author}{\bibinfo{person}{Leonid Libkin}, \bibinfo{person}{Tony Tan},
  {and} \bibinfo{person}{Domagoj Vrgo{\v{c}}}.}
  \bibinfo{year}{2015}\natexlab{}.
\newblock \showarticletitle{Regular Expressions for Data Words}.
\newblock \bibinfo{journal}{\emph{J. Comput. System Sci.}}
  \bibinfo{volume}{81}, \bibinfo{number}{7} (\bibinfo{year}{2015}),
  \bibinfo{pages}{1278--1297}.
\newblock
\href{https://doi.org/10.1016/j.jcss.2015.03.005}{doi:\nolinkurl{10.1016/j.jcss.2015.03.005}}


\bibitem[Neven et~al\mbox{.}(2004)]%
        {neven_finite_2004}
\bibfield{author}{\bibinfo{person}{Frank Neven}, \bibinfo{person}{Thomas
  Schwentick}, {and} \bibinfo{person}{Victor Vianu}.}
  \bibinfo{year}{2004}\natexlab{}.
\newblock \showarticletitle{Finite State Machines for Strings over Infinite
  Alphabets}.
\newblock \bibinfo{journal}{\emph{{ACM} Transactions on Computational Logic}}
  \bibinfo{volume}{5}, \bibinfo{number}{3} (\bibinfo{year}{2004}),
  \bibinfo{pages}{403--435}.
\newblock
\href{https://doi.org/10.1145/1013560.1013562}{doi:\nolinkurl{10.1145/1013560.1013562}}


\bibitem[Ramsey(1930)]%
        {ramsey_problem_1930}
\bibfield{author}{\bibinfo{person}{Frank~P. Ramsey}.}
  \bibinfo{year}{1930}\natexlab{}.
\newblock \showarticletitle{On a Problem of Formal Logic}.
\newblock \bibinfo{journal}{\emph{Proceedings of the London Mathematical
  Society}} \bibinfo{volume}{s2-30}, \bibinfo{number}{1}
  (\bibinfo{year}{1930}), \bibinfo{pages}{264--286}.
\newblock
\href{https://doi.org/10.1112/plms/s2-30.1.264}{doi:\nolinkurl{10.1112/plms/s2-30.1.264}}


\bibitem[Rotschield and Peterfreund(2026)]%
        {rotschield_inexpressibility_2026}
\bibfield{author}{\bibinfo{person}{Hadar Rotschield} {and}
  \bibinfo{person}{Liat Peterfreund}.} \bibinfo{year}{2026}\natexlab{}.
\newblock \showarticletitle{Database Theory in Action: From Inexpressibility to
  Efficiency in {GQL}'s Order-Constrained Paths}. In
  \bibinfo{booktitle}{\emph{Proceedings of the 29th International Conference on
  Database Theory ({ICDT} 2026)}} \emph{(\bibinfo{series}{LIPIcs},
  Vol.~\bibinfo{volume}{365})}. \bibinfo{publisher}{Schloss Dagstuhl --
  Leibniz-Zentrum f{\"u}r Informatik}, \bibinfo{pages}{26:1--26:5}.
\newblock
\href{https://doi.org/10.4230/LIPIcs.ICDT.2026.26}{doi:\nolinkurl{10.4230/LIPIcs.ICDT.2026.26}}


\bibitem[Sakarovitch(2009)]%
        {sakarovitch_elements_2009}
\bibfield{author}{\bibinfo{person}{Jacques Sakarovitch}.}
  \bibinfo{year}{2009}\natexlab{}.
\newblock \bibinfo{booktitle}{\emph{Elements of Automata Theory}}.
\newblock \bibinfo{publisher}{Cambridge University Press}.
\newblock
\href{https://doi.org/10.1017/CBO9781139195218}{doi:\nolinkurl{10.1017/CBO9781139195218}}


\bibitem[Veanes et~al\mbox{.}(2010)]%
        {veanes_rex_2010}
\bibfield{author}{\bibinfo{person}{Margus Veanes}, \bibinfo{person}{Peli de
  Halleux}, {and} \bibinfo{person}{Nikolai Tillmann}.}
  \bibinfo{year}{2010}\natexlab{}.
\newblock \showarticletitle{Rex: Symbolic Regular Expression Explorer}. In
  \bibinfo{booktitle}{\emph{Proceedings of the Third International Conference
  on Software Testing, Verification and Validation ({ICST} 2010)}}.
  \bibinfo{publisher}{IEEE}, \bibinfo{pages}{498--507}.
\newblock
\href{https://doi.org/10.1109/ICST.2010.15}{doi:\nolinkurl{10.1109/ICST.2010.15}}


\bibitem[Watson(1996)]%
        {watson_implementing_1996}
\bibfield{author}{\bibinfo{person}{Bruce~W. Watson}.}
  \bibinfo{year}{1996}\natexlab{}.
\newblock \showarticletitle{Implementing and Using Finite Automata Toolkits}.
\newblock \bibinfo{journal}{\emph{Natural Language Engineering}}
  \bibinfo{volume}{2}, \bibinfo{number}{4} (\bibinfo{year}{1996}),
  \bibinfo{pages}{295--302}.
\newblock
\href{https://doi.org/10.1017/S135132499700154X}{doi:\nolinkurl{10.1017/S135132499700154X}}


\end{thebibliography}
\end{document}